\documentclass[11pt]{article}
\usepackage[journal=jcap,stage=submission,logging=stdout]{jsty3-author}
\usepackage[section]{placeins}

\title{Generating a synthetic population of gamma-ray pulsar wind nebulae and halos}

\author{a,b,\dagger}{L. M. de S\'a}{lucas.desa@uni-heidelberg.de}{0000-0003-3109-9042}
\author{c,\dagger}{G. Cozzolongo}{giovanni.cozzolongo@fau.de}{0009-0001-3324-0292}
\author{d}{T. Wach}{}{0009-0008-4658-7405}
\author{c}{A. M. W. Mitchell}{}{0000-0003-3631-5648}
\affiliation{a}{Instituto de Astronomia, Geof\'isica e Ci\^encias Atmosf\'ericas, Universidade de S\~ao Paulo, Rua do Mat\~ao 1226, 05508-090 S\~ao Paulo, Brazil}
\affiliation{b}{Universit\"at Heidelberg, Zentrum f\"ur Astronomie (ZAH), Institut f\"ur Theoretische Astrophysik, Albert Ueberle Str. 2, 69120, Heidelberg, Germany}
\affiliation{c}{Erlangen Centre for Astroparticle Physics, Friedrich-Alexander-Universit\"at Erlangen-N\"urnberg, Nikolaus-Fiebiger-Str. 2, 91058 Erlangen, Germany}
\affiliation{d}{Max-Planck-Institut f\"ur Kernphysik, Saupfercheckweg 1, 69117 Heidelberg, Germany}
\note{\dagger}{These authors contributed equally to this work.}

\abstract{Pulsar associations constitute the most numerous class of Galactic TeV sources, with pulsar wind nebulae (PWNe) and pulsar halos playing a crucial role in high-energy astrophysics and being major targets of next-generation Cherenkov observatories.  Their formation and evolution is strongly connected to pulsar birth properties and spin-down mechanisms, and it remains unclear whether halos are a common feature of middle-aged pulsars, or a product of a particular subgroup. In order to provide a fast framework to study signatures of pulsar physics on pulsar association populations, we build a population synthesis pipeline to model pulsar wind nebula and halo evolution starting from a stellar population evolved with the code {\sc COMPAS}. We adopt a dipole spin-down model with exponential field decay for pulsar evolution, and attach it to models for radius and 1--10\,TeV luminosity evolution of pulsar wind nebulae and halos. We treat halos with a one-zone diffusion model for radial expansion, and compute the gamma-ray spectrum with {\sc GAMERA}. We scale the population with the measured Galactic star formation rate and model selection with approximate HAWC and SWGO responses. By comparing population sizes and properties to known sources in the 1--10\,TeV band, we find a preference for birth magnetic field intensities between 10\textsuperscript{12}--10\textsuperscript{15}\,G over lower ranges. This preferred model predicts that SWGO should detect about twice as many pulsar associations as HAWC, or roughly as many, for our most pessimistic model. Our analysis demonstrates the feasibility of studying pulsar associations with techniques from fast population synthesis, which could provide a further means to constrain pulsar physics, and to forecast products of future facilities.}

\let\linenumbers\relax

\begin{document}

\section[Introduction]{Introduction}
\label{sec:intro}

Amongst known sources in the very-high-energy (VHE; $E>100\,\mathrm{GeV}$) gamma-ray sky, pulsar environments are one of the most common physical associations, and exhibit a wide variety of morphological properties \cite{hess2018,Groetsch:2025Xj,2024ApJS..271...25C}. Their central objects, pulsars, are rapidly rotating neutron stars with strong magnetic fields, capable of accelerating particles to high energies. In particular, copious electron-positron pair-production can occur in the pulsar magnetosphere \cite{1971ApJ...164..529S,1975ApJ...196...51R}.\footnote{Henceforth, the term `electron' will be used to refer to both electrons and positrons unless explicitly stated otherwise.} These energetic electrons can produce gamma-ray emissions via inverse Compton scattering of ambient low energy photons from (e.g.) infrared radiation fields or the cosmic microwave background (CMB).

Pulsar environments undergo several evolutionary stages, that can be broadly categorised at the highest energies into pulsar wind nebulae (PWNe) and pulsar halos \cite{2020A&A...636A.113Giacinti}. The PWN acts as an expanding bubble of electrons, where asymmetries to the morphology can arise due to the pulsar natal kick velocity, density gradients in the surrounding medium or interaction with the supernova remnant (SNR) reverse shock \cite{2001ApJ...563..806B,2006ARA&A..44...17G}. Interaction with the SNR reverse shock and mixing with the surrounding material can allow electrons to escape into the interstellar medium (ISM), undergoing diffusive transport. In such environments, the diffusion is slow compared to the ISM average and more typical of that expected of electrons that remain trapped within PWNe \cite{abeysekara0218}. These systems are gamma-ray bright and known as pulsar halos or `TeV halos' referring to the energy band in which they were first identified \cite{2017PhRvD..96j3016Linden,2020A&A...636A.113Giacinti}.

The sample of known or candidate halos has grown modestly since their original discovery around the Geminga and Monogem (PSR B0656+14) pulsars \cite{abeysekara0218}, with the addition of the sources HAWC J0543+233 \cite{halo2017riviere} and HAWC J0635+070 \cite{halo2018brisbois}; and the more recent discoveries of candidate halos around PSR J0359+5414 \cite{halo2023albert}, PSR B1055-52 \cite{2025wach1055} and PSR J0622+3749, associated with LHAASO J0621+3755 \cite{lhaaso2021aharonianJ0621}.  Halo definitions vary between a morphological classification \cite{2017PhRvD..96j3016Linden} and an energetic criterion requiring that the emitting region is no longer dominated by the pulsar \cite{2020A&A...636A.113Giacinti}. Halo interpretations have also been proposed for HESS J1825-137 \citep{aharonian2004vhec.book.....A,aharonian2013SAAS...40....1A} and Vela~X \cite{vela2019fang}. 

The constraints imposed by these detections on the underlying Galactic population of PWNe and halos have been explored in the past with synthetic population models where the evolution of these systems started immediately after core-collapse of the pulsar progenitor, thereon considering the co-evolution of PWNe and SNRs in composite systems \cite{fiori2022,martin2022}.

An alternative approach is to start from the main sequence and account for the effects of massive stellar and binary evolution in setting the pulsar population, as has already been done for isolated radio and gamma-ray pulsar emission with the codes {\sc BSE} \cite{bse2008pulsars}, {\sc COMPAS} \cite{chattopadhyay2020compas,chattopadhyay2021compas, song2025compas} and {\sc SEVN} \cite{sgalletta2023sevn,sautron2026sevn}; and for pulsar evolution in dense environments with {\sc CMC} \cite{ye2019msp} and {\sc NBODY6++GPU} \cite{rah2026nbody6_psr}. Rapid population synthesis codes allow for this to be done for a statistically significant population in a computationally efficient manner, by computing the evolution of each system through analytical formulae and fits to stellar evolution tracks. This approach permits bringing together constraints from the broader stellar population of the Galaxy when normalising the pulsar population, improving both inferences of underlying populations and of predictions for future detections.

In the context of pulsar associations, however, population studies so far have started from pulsar formation, including earlier work by Fiori et al. \cite{fiori2022}, who modelled gamma-ray pulsar wind nebulae populations with one-zone diffusive model accounting for the reverberation phase, and Martin et al. \cite{martin2022}, who extended a similar method to halos as a two-zone diffusive process, with an inner region of suppressed diffusion relative to the ISM. More recently, Turner et al. \cite{turner2025snr_meerkat} used a version of the {\sc PsrPopPy2} code to generate synthetic populations of pulsars in expanding SNRs and compare them to observations by the MeerKAT telescope. PWNe have also been tackled by Shimasue et al. \cite{shimasue2026constrainingpulsarbeamingfraction} in order to constrain a beaming fraction from TeV PWNe selected by the H.E.S.S., HAWC and LHAASO observatories, with a phenomenological model for the integrated PWN gamma-ray flux. PWNe expansion, including the reverberation phase, has been again modelled by De Sarkar et al. \cite{desarkar2026A&A...711A.296D} with the {\sc TIDE+L} framework, which circumvents the computational cost of magnetohydrodynamical simulations by combining a thin-shell approach with a Lagrangian treatment during reverberation, and enabled a population study of PWNe as sources for the future CTAO. 

In this study, we apply the rapid population synthesis code {\sc COMPAS} (Compact Object Mergers: Population Astrophysics and Statistics) \cite{riley2022compas,mandel2025compas} to generate Galactic populations of isolated pulsars starting from zero-age main sequence, based on the pulsar evolution module originally implemented by Chattopadhyay et al. \cite{chattopadhyay2020compas}, under different birth pulsar period and magnetic field distributions. We model the evolution of the associated PWNe and halos with empirical and diffusive models (section~\ref{sec:models}), and to generate synthetic VHE gamma-ray skies with approximate selection effects (section~\ref{sec:selection_effects}). We evaluate the resulting populations against the pulsar association catalogue by Wach et al. \cite{wach2026cat} (section~\ref{sec:results}). We then derive source selection counts for two observatories. The High-Altitude Water Cherenkov (HAWC) observatory in Mexico detects air showers using water Cherenkov detectors \cite{hawc_primary_detector,2020ApJ...905...76A}. The planned Southern Wide-field Gamma-ray Observatory (SWGO) will use the same technique to survey the southern sky \cite{swgocollaboration2025scienceprospectssouthernwidefield}. We find a clear preference from our tests for higher birth magnetic fields, which predicts about twice as many detections from SWGO as from HAWC (section~\ref{sec:discuss}). We summarise our conclusions in section~\ref{sec:conclusions}.

Our population files and population synthesis code will be provided publicly upon publication.

\section{Evolutionary models}
\label{sec:models}

\subsection{Stellar evolution}
\label{subsec:stellar_models}

We generate and evolve a baseline population of pulsar progenitor stars with {\sc COMPAS} (v03.20.02, \cite{riley2022compas,mandel2025compas}). We sample initial masses between $8-150\,\mathrm{M}_\odot$ from the Kroupa (2001) \cite{kroupa2001} initial mass function (IMF), and, since the observed associations in our comparison sample are found around pulsars with characteristic ages $\lesssim1\,\mathrm{Myr}$ \cite{wach2026cat}, we fix the metallicity to solar ($\mathrm{Z}_\odot=0.0142$ \cite{asplund2009sun}).  For stellar evolution, we use the default settings, in which neutron stars can be produced by either electron-capture or core-collapse supernovae.
Electron-capture supernovae follow the implementation from Hurley et al. \cite{hurley2002}, such that stars with initial masses in the range $7.5-8.1\,{\rm M}_\odot$ are affected, with the added condition that they must be stripped \cite{willcox2021ecnse_stripping}. Core-collapse supernovae follow the stochastic supernova remnant mass prescription by Mandel \& M\"uller (2020) \cite{mandelmuller2020}, such that stars with CO core masses between $2\,\mathrm{M}_\odot$ and $7\,\mathrm{M}_\odot$ can produce either neutron stars or black holes. We consider only isolated progenitors and do not model binary interactions or pulsar recycling.

\subsection{Pulsar evolution}
\label{subsec:pulsar_models}

The parameters of the pulsar, PWN and halo models are summarised in table~\ref{tab:input_params}. We assume dipole spin-down with exponential magnetic field decay. The same model is adopted in {\sc COMPAS} \cite{chattopadhyay2021compas}, but we compute pulsar evolution externally in order to track spin and magnetic field evolution on the shorter timescales (down to $\sim1\,\mathrm{kyr}$) relevant for pulsar association evolution. All neutron stars are treated as pulsars upon formation and have their birth period, $P_0$ and surface magnetic field, $B_0$, randomly drawn from a predefined distribution (section~\ref{sec:pop}). We allow, however, for parameter draws that place neutron stars below the death line at birth.

The evolution of the pulsar spin over time $t$ is given by

\begin{equation}
    \label{eq:omega_ev_def}
    \dot{\Omega}(t) = - \frac{8\pi R^6 \sin^2\alpha}{3\mu_0 c^3 I}B(t)^2\Omega(t)^3,
\end{equation}

\noindent where $\Omega=2\pi/P$ is the pulsar angular frequency, $R$ is the pulsar radius, $\alpha$ is the inclination between the rotation and magnetic axes and $I$ is the pulsar moment of inertia. 
We fix $\alpha=45^\circ$, $R=10\,\mathrm{km}$ and $I=10^{45}\,\mathrm{g}\,\mathrm{cm}^{2}$. 

The magnetic field decay is given by 

\begin{equation}
    \label{eq:bfield_ev_def}
    B(t) = (B_0-B_\mathrm{min})e^{-t/\tau_\mathrm{d}}+B_\mathrm{min},
\end{equation}

\noindent down to a minimum $B_\mathrm{min}=10^8\,\mathrm{G}$ \cite{chattopadhyay2020compas}. 
We adopt $\tau_\mathrm{d}=1000\,\mathrm{kyr}$ as a fiducial value.

\subsection{Pulsar wind nebula evolution}
 \label{subsec:pwn_models}

\begin{table*}[t]
\caption{Input parameters of the pulsar, PWN and halo evolution models. ``Sampled'' parameters are drawn once per system from the indicated distribution; all others are fixed. Birth period and magnetic field ranges vary per physics model (table~\ref{tab:models}). $\mathcal{N}(\mu,\sigma)$ defines a normal distribution with mean $\mu$ and width $\sigma$ from which the values are sampled, whilst $\mathcal{U}({\rm min, max})$ defines the bounds of a uniform distribution.  }
\label{tab:input_params}
\centering
\begin{tabular}{llll}
\hline\hline
Parameter & Value / distribution & Type & Component \\
\hline
$P_0$ & uniform, per model (table~\ref{tab:models}) & sampled & pulsar \\
$B_0$ & log-uniform, per model (table~\ref{tab:models}) & sampled & pulsar \\
$\alpha$ & $45^\circ$ & fixed & pulsar \\
$R$ & $10$\,km & fixed & pulsar \\
$I$ & $10^{45}\,\mathrm{g\,cm^2}$ & fixed & pulsar \\
$B_\mathrm{min}$ & $10^{8}$\,G & fixed & pulsar \\
$\tau_\mathrm{d}$ & $1000$\,kyr & fixed & pulsar \\
braking index $n$ & $3$ & fixed & pulsar \\
$a$ (lum.\ slope) & $\mathcal{N}(0.59,\,0.21)$ & sampled & PWN \\
$b$ (lum.\ intercept) & $\mathcal{N}(33.22,\,0.27)$ & sampled & PWN \\
$R_\mathrm{PWN}(3\,\mathrm{kyr})$ & $\mathcal{U}(3,\,12)$\,pc & sampled & PWN \\
$t_\mathrm{rs}$ & $\mathcal{U}(4,\,8)$\,kyr & sampled & PWN \\
$B_\mathrm{ISM}$ & $3\,\mu$G & fixed & PWN/halo \\
$\dot{E}_\mathrm{min}^\mathrm{halo}$ & $10^{34}\,\mathrm{erg\,s^{-1}}$ & fixed & halo \\
$D_0$ & $10^{28}\,\mathrm{cm^2\,s^{-1}}$ & fixed & halo \\
$E_\mathrm{ref}$ & $100$\,TeV & fixed & halo \\
$\delta$ & $0.33$ & fixed & halo \\
$\alpha_1$ & $\mathcal{U}(1,\,2)$ & sampled & halo \\
$\alpha_2$ & $\mathcal{U}(2,\,2.8)$ & sampled & halo \\
$E_\mathrm{b}$ & $0.1$\,TeV & fixed & halo \\
$E_\mathrm{cut}$ & $1$\,PeV & fixed & halo \\
$\eta$ & $0.1$ & fixed & halo \\
$z_0$ (scale height) & $0.05$\,kpc & fixed & population \\
$N_\mathrm{age}$ & $64$ & fixed & population \\
\hline
\end{tabular}
\end{table*}

We model the evolution of PWNe based on the \textit{Varied} model described in the appendix of ref.~\cite{hess2018}, which was validated against the PWNe sample of the H.E.S.S. Galactic Plane Survey \cite{2018hgps}. At any given time, for the PWN luminosity between $1-10\,\mathrm{TeV}$, we adopt their log-linear $L_{1-10\,\mathrm{TeV}}(\dot{E})$ fit

\begin{equation}
    \log \frac{L^\mathrm{PWN}_{1-10\,\mathrm{TeV}}(t)}{\mathrm{erg}\,\mathrm{s}^{-1}}=b + a\log\frac{\dot{E}(t)}{10^{36}\,\mathrm{erg}\,\mathrm{s}^{-1}},
\end{equation}

\noindent with $a=0.59\pm0.21$ and $b=33.22\pm0.27$. To account for the spread, for each PWN we draw a value for $a$ and $b$ from their corresponding normal distribution. 

The PWN radius evolution is given by 

\begin{equation}
\label{eq:pwn_radius_t_case1}
    R_\mathrm{PWN}(t)\propto
     \begin{cases}
       t^{6/5}&t\leq\tau_0\\
       t&\tau_0<t\leq t_\mathrm{rs}\\
       t^{3/10}&t>t_\mathrm{rs}
     \end{cases}
\end{equation}

\noindent if $t_\mathrm{rs}>\tau_0$, otherwise $R_\mathrm{PWN}(t)\propto t^{11/15}$ during times $t_\mathrm{rs}<t\leq \tau_0$, 

\begin{equation}
\label{eq:pwn_radius_t_case2}
    R_\mathrm{PWN}(t)\propto
     \begin{cases}
       t^{6/5}&t\leq t_\mathrm{rs}\\
       t^{11/15}&t_\mathrm{rs}<t\leq \tau_0\\
       t^{3/10}&t>\tau_0,
     \end{cases}
\end{equation}

\noindent 
where $t$ is the time since the birth of the pulsar, $t_\mathrm{rs}$ is the reverse shock interaction timescale and $\tau_0$ is the pulsar spin-down timescale. As in the \textit{Varied} model from ref.~\cite{hess2018}, the radius normalisation is determined by drawing the PWN radius at $t=3\,\mathrm{kyr}$ from a uniform distribution between $3-12\,\mathrm{pc}$; and $t_\mathrm{rs}$ is drawn from a uniform distribution between $4-8\,\mathrm{kyr}$. We take $\tau_0$ directly from our spin-down model.

\subsection{Pulsar halos}
\label{subsec:halo_models}

The energy density in the PWN, $\varepsilon_\mathrm{PWN}$, is evaluated by integrating the pulsar spin-down luminosity over time and dividing by the PWN volume, assuming a homogeneous sphere. We use this estimated energy density to identify the halo stage: a halo is included once $\varepsilon_\mathrm{PWN}<\varepsilon_\mathrm{ISM}=1\,\mathrm{eV\,cm^{-3}}$, provided that $\dot{E}\geq10^{34}\,\mathrm{erg}\,\mathrm{s}^{-1}$. The subscript PWN refers to the volume used for this estimate; the inequality identifies emission in a region no longer dominated by the pulsar. For the halo stage, the lepton injection spectrum, however, remains uncertain. While it may differ from the injection spectrum of younger pulsars found to be associated to PWNe only, in the lack of stronger constraints 
we adopt the exponential cut-off model typical of PWN sources \cite{martin2022,fiori2022},

\begin{equation}
    \label{eq:lepton_inj_spectrum_def}
    \frac{Q(E_\mathrm{e},t)}{\mathrm{TeV^\mathrm{-1}\,\mathrm{s}^{-1}}} = \frac{Q_0(t)}{{\mathrm{TeV^\mathrm{-1}\,\mathrm{s}^{-1}}}}\,\times\exp\left(-\frac{E_\mathrm{e}}{E_\mathrm{cut}}\right)\times\begin{cases}
        (E_\mathrm{e}/E_\mathrm{b})^{-\alpha_1},\,\mathrm{if}\,E_\mathrm{e}\leq E_\mathrm{b}, \\
        (E_\mathrm{e}/E_\mathrm{b})^{-\alpha_2},\,\mathrm{if}\,E_\mathrm{e}>E_\mathrm{b},
    \end{cases}.
\end{equation}

We adopt a value $E_\mathrm{b}=100\,\mathrm{GeV}$ for the break energy and $E_\mathrm{cut}=1\,\mathrm{PeV}$ for the cut-off energy, drawing $\alpha_1$ and $\alpha_2$ independently from uniform distributions over $[1,2]$ and $[2,2.8]$, respectively, once per halo. We define the normalisation $Q_0$ by assuming that, at a time $t$, the pulsar spin-down luminosity, $\dot{E}(t)$, is converted into lepton energy with efficiency $\eta$ (fixed $=0.1$). An example spectrum can be found in appendix~\ref{app:halo_illustration}. The normalisation is

\begin{equation}
    \label{eq:lepton_inj_norm}
    Q_0(t) = \frac{\eta\dot{E}(t)}{\int_{1\,\mathrm{GeV}}^{1\,\mathrm{PeV}} E_\mathrm{e} e^{-E_\mathrm{e}/E_\mathrm{cut}} (E_\mathrm{e}/E_\mathrm{b})^{-\alpha(E_\mathrm{e})}\,\mathrm{d}E_\mathrm{e}},
\end{equation}

\noindent where $\alpha(E_\mathrm{e})$ is either $\alpha_1$ or $\alpha_2$ depending on $E_\mathrm{e}$. 

To compute the gamma-ray luminosity of the halo, we use {\sc GAMERA} \cite{gamera2015ICRC...34..917H,gamera2022ascl.soft03007H} to solve the particle transport equation

\begin{equation}
    \label{eq:transport_eq}
    \frac{\partial N}{\partial t} = Q(E_\mathrm{e},t) - \frac{\partial}{\partial E_\mathrm{e}}(bN) - \frac{N}{t_\mathrm{esc}},
\end{equation}

\noindent with the injection spectrum in eq.~\eqref{eq:lepton_inj_spectrum_def} and the signed energy-change rate $b(E_\mathrm{e},t)=\mathrm{d}E_\mathrm{e}/\mathrm{d}t<0$ from inverse Compton and synchrotron losses. Bohm diffusion is assumed, such that 
$t_\mathrm{esc}(E_\mathrm{e},t) = 3eB_\mathrm{halo}r_\mathrm{D}^2(E_\mathrm{e},t)/(E_\mathrm{e} c)$, using the energy-dependent diffusion radius defined below. Lepton injection starts $1\,\mathrm{kyr}$ after pulsar formation and is followed from that time even if the halo condition is reached later. The halo contribution is included in the population only once that condition is satisfied.
We adopt $B_\mathrm{halo}=B_\mathrm{ISM}=3\,\mu\mathrm{G}$ and the halo luminosity
$L^\mathrm{halo}_{1-10\,\mathrm{TeV}}$, is found by integrating the resulting spectrum in the range $1-10\,\mathrm{TeV}$.

\paragraph{Diffusion} 

Halo evolution has been previously modelled as a two-zone diffusive process, which accounts for the observed presence of an inner region where lepton diffusion appears to be suppressed relative to an outer region, where it occurs as expected for leptons released into the ISM. Here we model the halo as a region of suppressed diffusion, where the diffusion coefficient as function of lepton energy is 
\begin{equation}
    \label{eq:halo_diff_coeff}
    D(E_\mathrm{e}) = D_0\left(E_\mathrm{e}/E_\mathrm{ref}\right)^\delta.
\end{equation}

Following \cite{martin2022}, we set $\delta=0.33$, close to the Kolmogorov index $1/3$; adopt $E_\mathrm{ref}=100\,\mathrm{TeV}$ and normalisation $D_0=10^{28}\,\mathrm{cm}^2\,\mathrm{s}^{-1}$ based on the fit for PSR B0656+14 \cite{abeysekara0218}. We highlight that these parameters can vary from source to source; for Geminga, for example, Martin et al. \cite{martin2022rare} find $D_0=4\times10^{27}\,\mathrm{cm}^{2}\,\mathrm{s}^{-1}$. 
We use the Monogem value as a representative baseline for suppressed diffusion, rather than assuming that all halos have the same measured diffusion coefficient.

The diffusion radius as a function of $t$ and $E_\mathrm{e}$ is then
\begin{equation}
    \label{eq:halo_diff_radius}
r_\mathrm{D}(E_\mathrm{e}, t) = 2\sqrt{D(E_\mathrm{e})t_\mathrm{e}(t)}
\end{equation}
where $t_\mathrm{e}(t)=\min(t,t_\mathrm{cool})$, the cooling time $t_\mathrm{cool}$ being the lifetime of electrons in the ISM after inverse Compton and synchrotron losses. 

Including Klein--Nishina suppression, we approximate the cooling time by \cite{abeysekara0218}

\begin{equation}
    \label{eq:tcool_kn}
    t_\mathrm{cool}(E_\mathrm{e}) = \frac{m_ec^2}{\frac{4}{3}c\sigma_\mathrm{T}\gamma(E_\mathrm{e})} \frac{1}{u_B+\frac{u_\mathrm{CMB}}{(1+4\gamma(E_\mathrm{e})E_0)^{3/2}}},
\end{equation}

\noindent where $\gamma(E_\mathrm{e})=E_\mathrm{e}/(m_e c^2)$ is the electron Lorentz factor, $\sigma_\mathrm{T}$ the Thomson cross-section and $u_B=B_\mathrm{ISM}^2/(2\mu_0)$ the magnetic energy density. We adopt $T_\mathrm{CMB}=2.725\,\mathrm{K}$ \cite{fixsen2009cmb}, giving $u_\mathrm{CMB}=0.2604\,\mathrm{eV\,cm^{-3}}$, and use $E_0=k_\mathrm{B}T_\mathrm{CMB}/(m_e c^2)$ as the characteristic photon-energy scale in this radius prescription. The halo luminosity calculation in {\sc GAMERA} uses the thermal CMB spectrum.

This yields a diffusion radius as a function of time and energy, with distinct cooled and uncooled regimes. An example can be found in appendix~\ref{app:halo_illustration}. To represent the region relevant for TeV emission, we restrict the radius ($R_{\rm halo}$) estimate to electrons with $E_\mathrm{e}\geq1\,\mathrm{TeV}$, excluding the more extended low-energy population, such that

\begin{equation}
    \label{eq:def_halo_radius}
    R_\mathrm{halo}(t) = \begin{cases}
        r_\mathrm{D}(E_\mathrm{max},t),\,\mathrm{if}\,E_\mathrm{max}>1\,\mathrm{TeV}, \\
        r_\mathrm{D}(1\,\mathrm{TeV},t),\,\mathrm{if}\,E_\mathrm{max}\leq1\,\mathrm{TeV}, \\
\end{cases},
\end{equation}

\noindent where $E_\mathrm{max}$ is defined to be the energy at which $r_\mathrm{D}(E_\mathrm{e},t)$ peaks, at time $t$. 

\begin{table*}[t]
\caption{Settings of the five physics models for which we generate pulsar association populations.}
\label{tab:models}
\centering
\begin{tabular}{lccccc}
\hline\hline
Model & $N_\ast$ & $\min(P_0/\mathrm{s})$ & $\max(P_0/\mathrm{s})$ & $\min(B_0/\mathrm{G})$ & $\max(B_0/\mathrm{G})$\\
\hline
Fiducial & $2000$ & $0.01$ & $0.1$ & $10^{10}$ & $10^{13}$ \\
High Field & $2000$ & $0.01$ & $0.1$ & $10^{12}$ & $10^{15}$ \\
Low Field & $2000$ & $0.01$ & $0.1$ & $10^{8}$ & $10^{11}$ \\
Short Period & $2000$ & $0.001$ & $0.01$ & $10^{10}$ & $10^{13}$ \\
Long Period & $2000$ & $0.1$ & $1.0$ & $10^{10}$ & $10^{13}$ \\
\hline
\end{tabular}
\end{table*}

\section{Generating the population}
\label{sec:pop}

\begin{figure}[t]
    \centering
    \includegraphics[width=\linewidth]{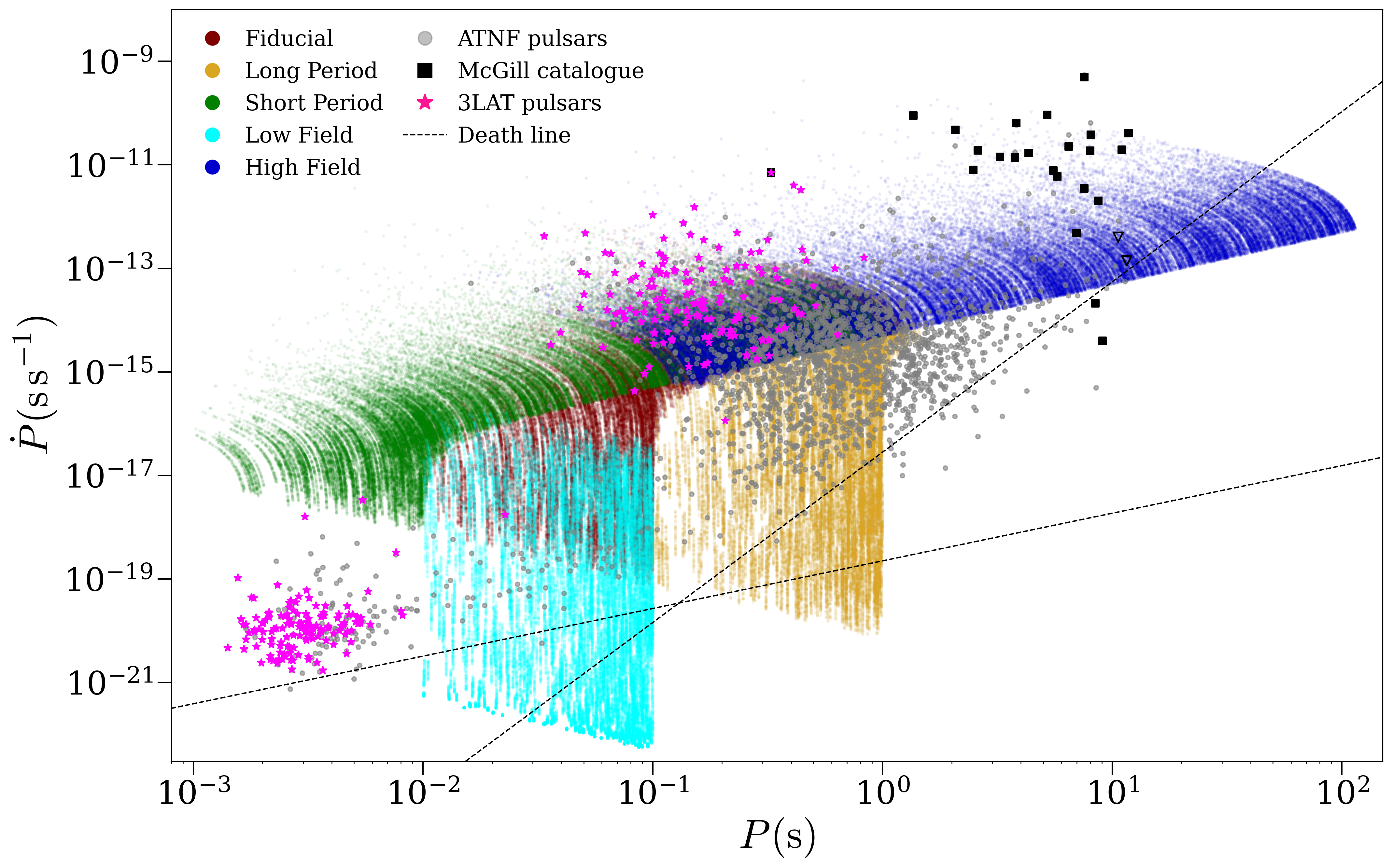}
    \caption{Synthetic pulsar populations on the $P-\dot{P}$ plane for the Fiducial, High Field, Low Field, Short Period and Long Period models. The observed samples are from the ATNF pulsar catalogue \cite{manchester2005atnf}, the McGill Magnetar Catalog \cite{olausen2014magnetars} and the Third Fermi LAT Catalog of Gamma-ray Pulsars (3PC) \cite{smith2023pulsars}. Open downward triangles mark upper limits on $\dot{P}$.}
    \label{fig:ppdot_all_models}
\end{figure}

We generate a single stellar population of $N_\ast=2{,}000$ stars, which produce $N_{\rm PSR}=1{,}236$ pulsars. For each pulsar we sample age $N_{\rm age}=64$ times, such that our final sample corresponds to $N_{\rm age}\times N_{\rm PSR}=79{,}104$ present-day pulsars, out of a total of $N_{\rm age}\times N_\ast=128{,}000$ stars. Ages are assumed to be distributed uniformly between $0$ and $1\,\mathrm{Myr}$, corresponding to a constant formation rate over this interval. All five models use the same stellar population. Relative to Fiducial, Short and Long Period shift the birth-period range, while Low and High Field shift the birth magnetic-field range (table~\ref{tab:models}). The resulting pulsar samples are plotted for each physical model on the $P-\dot{P}$ plane in figure~\ref{fig:ppdot_all_models}. Long Period overlaps the main group of ATNF pulsars at $P\sim0.1$--$1\,\mathrm{s}$. High Field also reaches this period range but lies at higher $\dot{P}$. Every pulsar is assumed to develop a PWN from birth. Halos are assumed to develop only if the condition $\varepsilon_{\rm PWN}<\varepsilon_{\rm ISM}$ is met (section~\ref{subsec:halo_models}).

Pulsars are distributed in the Galactic plane following a Faucher-Gigu{\`e}re \& Kaspi (2006) \cite{faucher2006} distribution implemented with \texttt{gammapy}, and assigned a height above or below the plane from an exponential distribution with scale height $z_0=0.05\,{\rm kpc}$. We do not account for the effect of pulsar natal kicks in their spatial distribution at present. To account for statistical noise in the position draw, we bootstrap 100 realisations of the spatial distribution for each model from table~\ref{tab:models}. To generate the observed population, selection effects, as described in section~\ref{sec:selection_effects}, are applied to each realisation independently. Quoted uncertainties describe the variation across spatial realisations, using either the standard deviation or the 16th--84th percentiles as specified in each figure or table.

\section{Generating the synthetic PWNe and halo gamma-ray sky}
\label{sec:selection_effects}

We use the Third HAWC Catalog (3HWC) \cite{2020ApJ...905...76A} to calibrate the HAWC response and provide observational context. Its entries include unidentified regions and multiple peaks attributed to the same pulsar-associated source, so the catalogue count does not directly measure the number of distinct PWNe selected under our simulated source-association rule. For entries with a converged spectral fit, 3HWC reports the differential flux at $7\,\mathrm{TeV}$ and a signed spectral index $\alpha$. We write the corresponding power-law spectrum as
\begin{equation}
    F(E) = F_0 \left(\frac{E}{E_{\text{ref}}}\right)^{-\Gamma}
\end{equation}
where $F_0$ is the differential flux at $E_{\text{ref}} = 7\,\mathrm{TeV}$ and $\Gamma=-\alpha>0$ is the photon index.

\subsection{Generation of synthetic sky maps}
\label{subsec:generation_skymap}

We generate synthetic sky maps using \texttt{gammapy} version 2.0.1 \cite{gammapy:2023,gammapy201software}. Both surveys use the same all-sky grid in Galactic coordinates, with an Aitoff projection in the World Coordinate System (WCS). Sampling $360^\circ\times180^\circ$ with $3{,}547\times1{,}774$ pixels gives a pixel scale of $0.1015^\circ$. For HAWC, we integrate events in the $2.358-10\,\mathrm{TeV}$ range. The lower bound is the first non-zero value in the digitised HAWC $68\%$ containment curve. For SWGO, we use the $1-10\,\mathrm{TeV}$ range and the angular resolution of the five-year reference array \cite{swgocollaboration2025scienceprospectssouthernwidefield}. Source events are assigned a single energy per component: $7\,\mathrm{TeV}$ for HAWC and the energy node with the largest flux-to-sensitivity ratio for SWGO. We model the point spread function (PSF) as a symmetric 2D Gaussian with energy-dependent width $\sigma(E)=R_{68}(E)/\sqrt{2\ln[1/(1-0.68)]}$, where $R_{68}(E)$ is interpolated at the assigned event energy.

\begin{figure}[t]
    \centering
    \includegraphics[width=\linewidth]{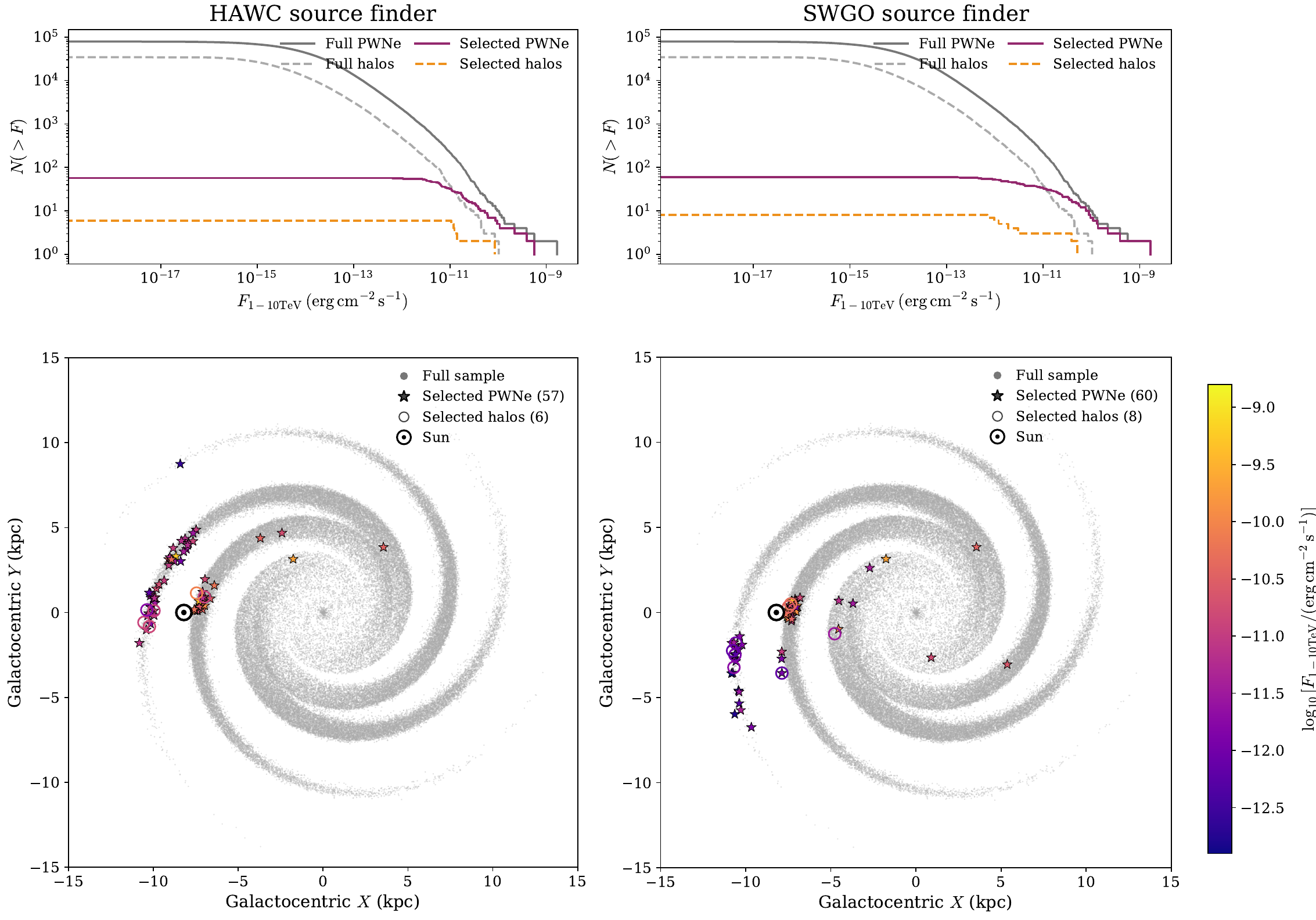}
    \caption{Fiducial population for one spatial realisation, with HAWC (left) and SWGO (right) source-finder selections. Top: cumulative $1$--$10\,\mathrm{TeV}$ flux distributions of the full and selected PWN and halo populations. Bottom: Galactic-plane positions, with selected PWNe shown as stars and halos as circles; colour indicates their flux. Grey points show the full population and the solar symbol marks the Sun. Counts refer to selected components, which need not correspond to distinct pulsars or detection peaks.}
    \label{fig:galaxy}
\end{figure}

We generate the background using an approximate exposure pattern for each observatory. For HAWC, we sample $29{,}200$ random pointing directions at the HAWC location and accept only altitudes above $45^\circ$. For SWGO, we sample $365{,}000$ directions at the assumed site at latitude $-24^\circ$ and accept only altitudes above $60^\circ$. The SWGO analysis mask is restricted to the corresponding declination range, $-54^\circ$ to $+6^\circ$. In both cases, background energies follow $dN/dE\propto E^{-1.7}$ between $1-10\,\mathrm{TeV}$. For each observatory, the exposure model defines an expected background map, while an independent Poisson realisation provides the background events added to the source events. We use a $2^\circ$ Gaussian smoothing scale for both background representations and erode the physical survey mask by the detection aperture before searching for peaks.

We calibrate the source event counts to the public point-source response instead of assuming a constant effective area. For both observatories, we project the integrated $1-10\,\mathrm{TeV}$ source flux assuming a power-law spectrum with photon index $\Gamma=2.5$. For HAWC, we evaluate the flux-to-threshold ratio at $7\,\mathrm{TeV}$ using the nominal five-sigma point-source threshold derived from the public 3HWC likelihood maps \cite{2020ApJ...905...76A}. For SWGO, we apply a geometric exposure penalty, calculated for latitude $-24^\circ$, to the public five-year differential-sensitivity curve at declination $-20^\circ$ and take the largest flux-to-sensitivity ratio over its energy nodes between $1$ and $10\,\mathrm{TeV}$. At each source position, a point source at the nominal threshold is assigned the number of signal events required to reach $\sqrt{\mathrm{TS}}=5$ against the local expected background. We then scale this count by the source flux-to-threshold ratio and correct for the fraction of the Gaussian PSF contained in the detection aperture. The angular extent of each source and the energy-dependent PSF are applied during event generation, so that source extension and blending enter the event map directly.

\subsection{Source search algorithm}
\label{subsec:source_search}

We search for sources on the integrated maps using circular correlation apertures. At each valid pixel, we sum the observed counts and the expected background inside the aperture and compute $\sqrt{\mathrm{TS}}$ from the Poisson likelihood ratio \cite{1979ApJ...228..939C}. For HAWC and SWGO,  we use aperture radii of $0.3^\circ$ and $0.1^\circ$, respectively. For HAWC, the PSF containment radius $R_{68}$ is $0.19^\circ$ at $7\,\mathrm{TeV}$. For SWGO it decreases from $0.33^\circ$ to $0.12^\circ$ between $1$ and $10\,\mathrm{TeV}$. We adopt the aperture used for the SWGO Galactic-plane significance map \cite{swgocollaboration2025scienceprospectssouthernwidefield}. We identify local maxima with an initial separation of one pixel and retain those with $\sqrt{\mathrm{TS}}\geq5$. Following the 3HWC search procedure, we classify a candidate as primary when the significance profile towards every stronger candidate within $5^\circ$ decreases by more than $2\sigma$, and as secondary when the decrease is between $1\sigma$ and $2\sigma$.

For each candidate, we count the post-PSF source events inside the detection aperture, combining the PWN and halo contributions from the same pulsar. We associate the candidate with a pulsar only if it contributes more than half of the source events in that aperture, and assign the component contributing the most events. Candidates containing events from more than one pulsar are marked as confused. Those without a strict majority source, including background-only candidates, are excluded from the observable population. Since a physical source can contribute to several peaks, we distinguish candidate peaks from selected PWN and halo components. Each selected component is counted once, and each pulsar is counted once when reporting physical-source counts, even if both its PWN and halo are selected.

\begin{figure}[t]
    \centering
    \includegraphics[width=\linewidth]{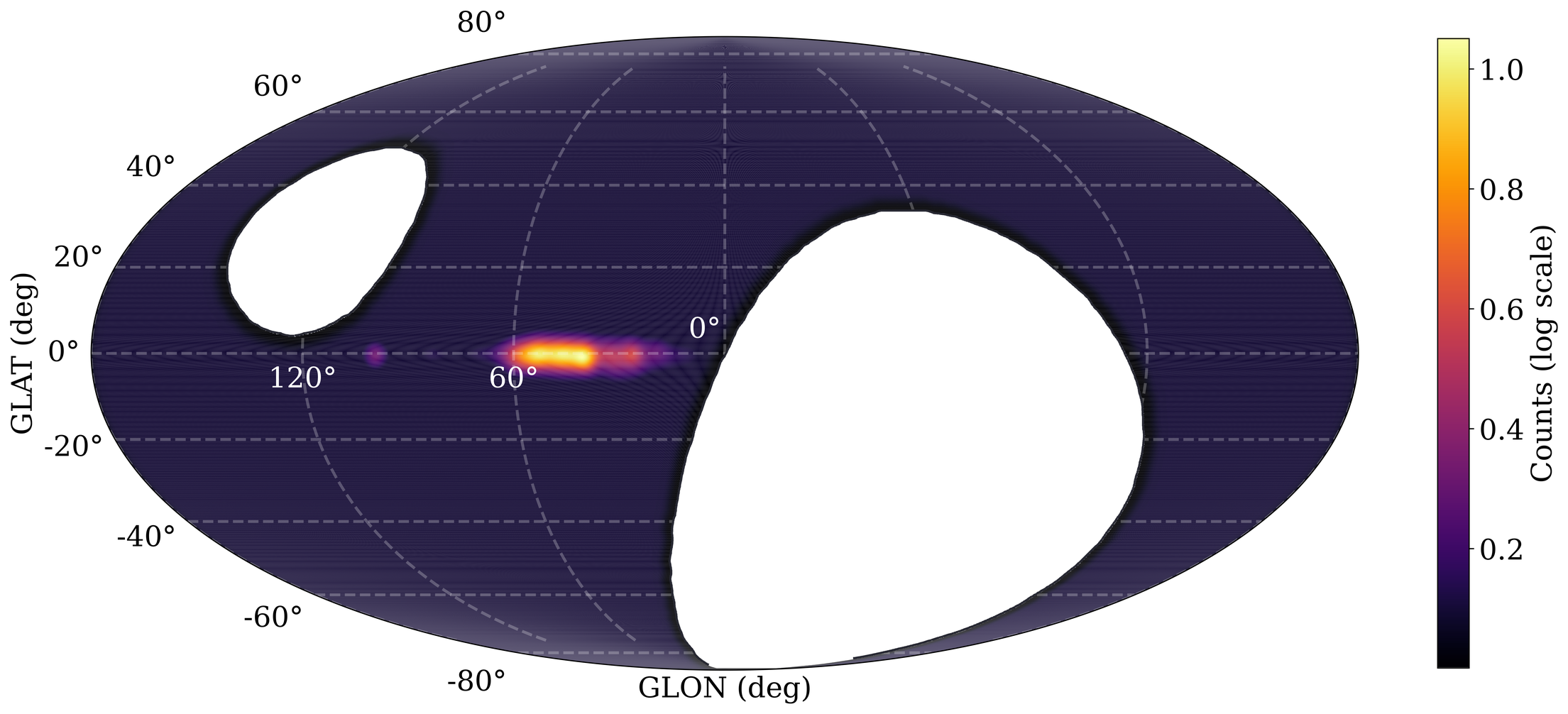}
    \includegraphics[width=\linewidth]{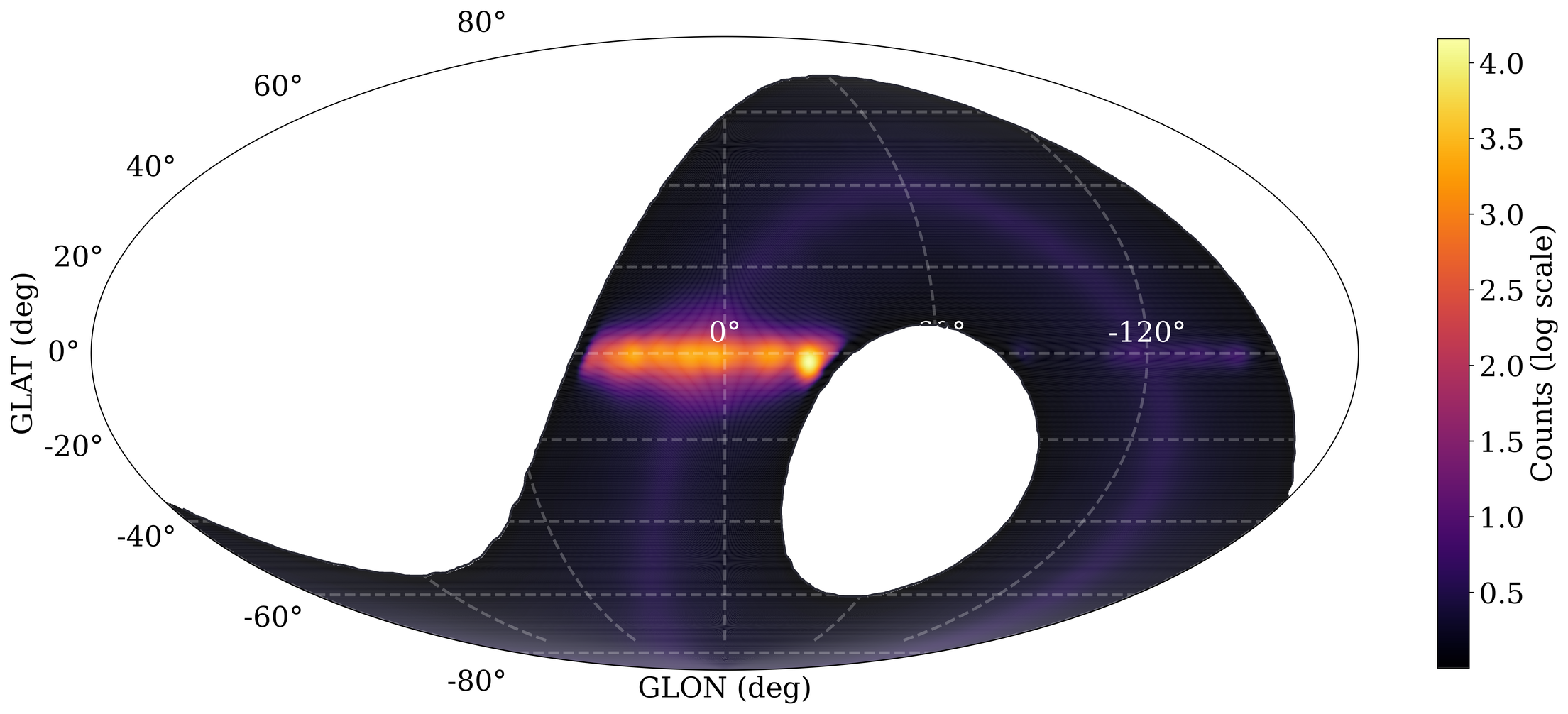}
    \caption{Representative Fiducial source-plus-background sky maps for HAWC (top, $2.358$--$10\,\mathrm{TeV}$) and SWGO (bottom, $1$--$10\,\mathrm{TeV}$). Both use the spatial realisation shown in figure~\ref{fig:galaxy}. Accepted events are smoothed by $2^\circ$ for display; white areas lie outside the survey mask. Colours are logarithmically stretched, with a separate scale for each panel.}
    \label{fig:skymaps}
\end{figure}

Figure~\ref{fig:galaxy} shows the resulting selection for one spatial realisation of the Fiducial model, and figure~\ref{fig:skymaps} shows the corresponding source-plus-background sky map used for the source selection. The observable population is concentrated near the Sun, where sources of a given luminosity have larger fluxes, while the sky coverage of each observatory further restricts the selected population. The cumulative flux distributions show how these selection effects reduce the observable sample relative to the full population.

\section{Preprocessing of the pulsar association catalogue}
\label{sec:association_catalogue}
We identify observed systems by pulsar association in the pulsar environment catalogue of Wach et al. \cite{wach2026cat}, counting each pulsar once. For the luminosity comparison, we first select the $36$ associations with H.E.S.S., MAGIC or VERITAS measurements (called the imaging atmospheric Cherenkov telescope, or ``IACT'', sample hereafter). The catalogue gives luminosities for individual measurements. To compare the IACT sample in a common band, we use the catalogue distances and $L=4\pi d^2 F_{1-10\,\mathrm{TeV}}$. For 22 measurements we take the published $1$--$10\,\mathrm{TeV}$ energy flux, including the fluxes from the H.E.S.S. Galactic Plane Survey \cite{2018hgps}. For the other 19 we integrate the published spectrum over the same band. We add components fitted together for the same pulsar, as for the compact and extended components of HESS J1809$-$193 \cite{hess_j1809_components}. We count alternative fits to the same emission once and use the measurement covering the whole source where a smaller aperture samples only part of it.

We then repeat the comparison for the full sample of $50$ associations (termed the ``Full'' sample hereafter), adding the HAWC and LHAASO measurements. HAWC luminosities are reconstructed in $1$--$10\,\mathrm{TeV}$, excluding non-convergent fits and replacing older alternative fits where a dedicated measurement is available. For LHAASO, we use the catalogue's adapted luminosities for $19$ associations and its original values for the remaining four. These retain their catalogue energy-band definitions and are not a verified conversion to $1$--$10\,\mathrm{TeV}$. Within each instrument we retain the catalogue grouping of source regions by pulsar. When estimates for the same object are available from $n\geq2$ instruments, a new mean $\mu$ and standard deviation $\sigma$ are computed through an inverse-variance weighted mean,  as

\begin{align}
\mu = \frac{
    \sum_{k=1}^n \mu_{k}/\sigma_{k}^2
}{
    \sum_{k=1}^n 1/\sigma_{k}^2
}, & \qquad
\sigma = \left(
    \sum_{k=1}^n \frac{1}{\sigma_{k}^2}
\right)^{-1/2}.
\end{align}

\noindent The combination assumes instrument-specific biases are entirely accounted for in each measurement, so it intrinsically privileges the measurements with the lowest uncertainties, likewise shrinking the combined $\sigma$. Because that assumption does not hold for our cross-instrument sample, we further apply a rescaling $\sigma_{\rm scaled}=\sigma\sqrt{\max(\chi_\nu^2,1)}$, where $\chi_\nu^2$ is the reduced $\chi^2$-statistic of the individual-instrument mean relative to the combined mean.

The Full sample comparison therefore changes the luminosities of some shared sources as well as adding associations; it tests the sensitivity to the observational compilation rather than providing a second homogeneous sample.

We retain published energy-flux errors where available. Otherwise we propagate the reported marginal statistical errors, neglecting unavailable parameter and component covariances. Distances are held fixed. To assess sensitivity to these errors, we draw $1{,}000$ observed samples from Gaussian distributions restricted to positive luminosity, keeping every pulsar in every sample. These intervals do not include distance, calibration, aperture or spectral-model uncertainties. In particular, the published component fraction for MAGIC J1857.2+0263 has no quoted error. The source regions remain heterogeneous, and the full sample includes overlapping halo regions and high-energy measurements whose extrapolation is uncertain. We retain the LMC source N157B in the original observational samples and also check the effect of omitting it.

\section{Results}
\label{sec:results}

After passing our synthetic populations through the selection effects pipeline described in section~\ref{sec:selection_effects}, we compare the synthetic sources observable with HAWC and SWGO and use the Galactic star formation rate to estimate the number of HAWC-selected PWN components (section~\ref{subsec:norm_tests}). We then compare the distributions of selected and observed properties through the Kolmogorov--Smirnov and Kuiper tests (section~\ref{subsec:cdf_tests}), and predict the SWGO counts for each model (section~\ref{subsec:future}).

Our synthetic population distinguishes PWNe and halos, but observations can blend their emission and the classification of individual systems remains uncertain. Wach et al. \cite{wach2026cat} therefore report pulsar associations without separating the two components. We use the simulated PWN selection fraction for the star formation rate scaling, while the distribution comparison includes systems selected through either component. The observed sample is drawn from several instruments and serves as a descriptive reference rather than a matched survey sample.

\subsection{Population normalisation}
\label{subsec:norm_tests}

\begin{table*}[t]
\caption{Number of HAWC-selected PWNe in the synthetic sample, their fraction of the simulated pulsar population, and approximate Galactic counts scaled to a current star formation rate of $1.65\,\mathrm{M}_\odot\,\mathrm{yr}^{-1}$. Values are medians, with the 16th and 84th percentiles across spatial realisations in brackets.}
\label{tab:norm_results}
\centering
\begin{tabular}{lccc}
\hline\hline
Model & $N_{\rm PWN}^{\rm HAWC}$ & $f_{\rm PWN}^{\rm HAWC}\;(10^{-4})$ & $N_{\rm PWN,pred}^{\rm HAWC}$ \\
\hline
Fiducial & $45\,[39,\,52]$ & $5.69\,[4.93,\,6.57]$ & $6.31\,[5.47,\,7.29]$ \\
High Field & $51\,[43,\,57.2]$ & $6.45\,[5.44,\,7.23]$ & $7.15\,[6.03,\,8.01]$ \\
Low Field & $9\,[6,\,13]$ & $1.14\,[0.76,\,1.64]$ & $1.26\,[0.84,\,1.82]$ \\
Short Period & $132\,[124,\,139.2]$ & $16.69\,[15.68,\,17.59]$ & $18.50\,[17.38,\,19.51]$ \\
Long Period & $8\,[5.8,\,11]$ & $1.01\,[0.74,\,1.39]$ & $1.12\,[0.82,\,1.54]$ \\
\hline
\end{tabular}
\end{table*}

\begin{figure}[t]
    \centering
    \includegraphics[width=0.5\linewidth]{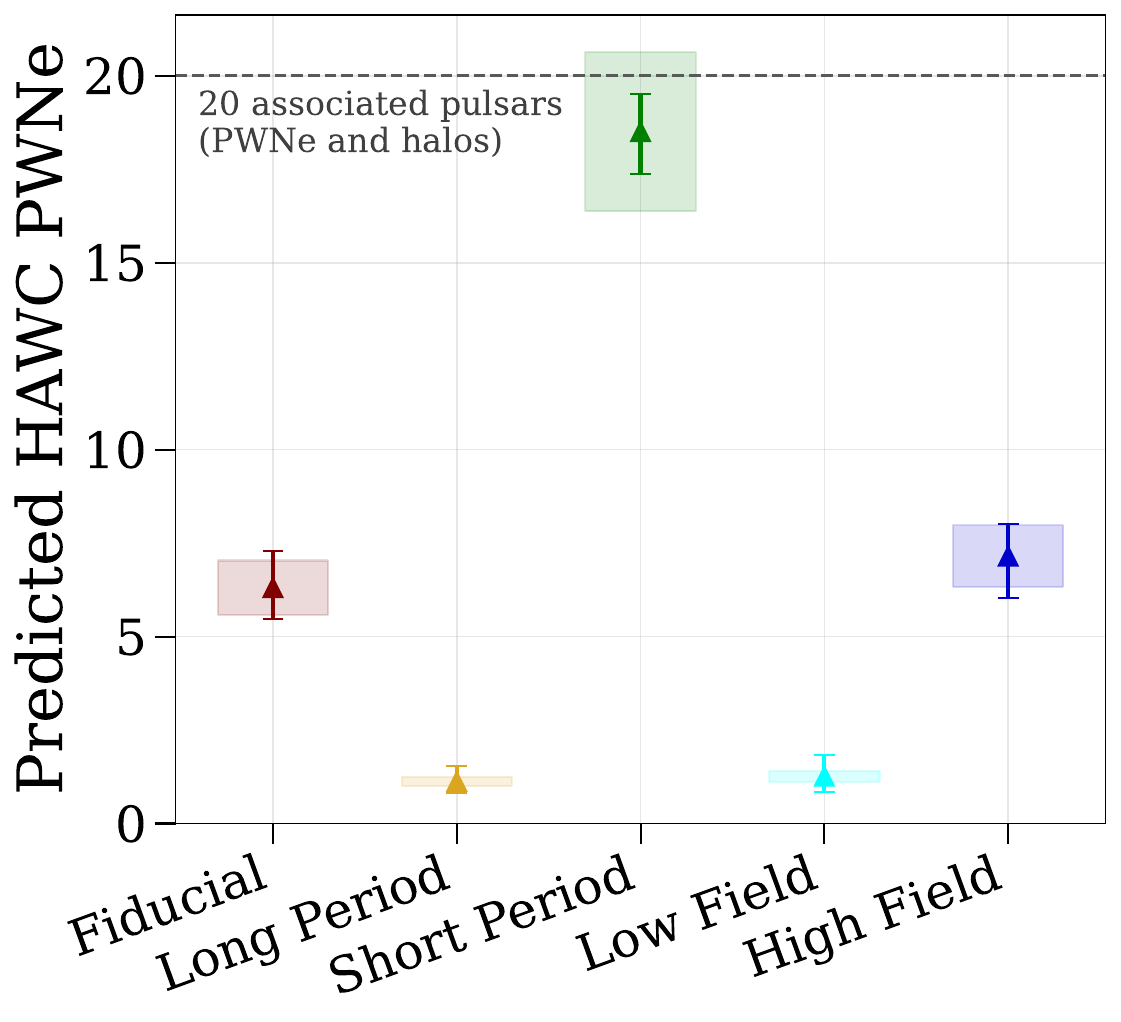}
    \caption{Predicted number of HAWC-selected PWNe, normalised by the Galactic star formation rate of Licquia \& Newman (2015) \cite{licquia_newman2015_galmass}, as in table~\ref{tab:norm_results}. Points and error bars show the median and 16th--84th percentiles across spatial realisations at the central star formation rate. Shaded boxes show the change in the median count over the quoted star formation rate range, $1.46$--$1.84\,\mathrm{M}_\odot\,\mathrm{yr}^{-1}$. The dashed line marks the 20 distinct pulsars associated with 27 HAWC sources in the catalogue of Wach et al. \cite{wach2026cat}. This observed sample includes both PWNe and halos.}
    \label{fig:hawc_sfr_counts}
\end{figure}

For each model and spatial realisation, we define the fraction of HAWC-selected PWNe as $f_{\rm PWN}^{\rm HAWC}=N_{\rm PWN}^{\rm HAWC}/N_{\rm PWN}$, where $N_{\rm PWN}=79{,}104$ is the number of pulsar-age instances and $N_{\rm PWN}^{\rm HAWC}$ is the number selected with HAWC. Sources selected only through their halo emission do not enter this fraction. To scale the sample to the Galaxy, we use the current star formation rate $\dot M_\ast=(1.65\pm0.19)\,\mathrm{M}_\odot\,\mathrm{yr}^{-1}$ of Licquia \& Newman (2015) \cite{licquia_newman2015_galmass}. Assuming this rate is approximately constant over the lifetimes of the massive progenitors, the expected number of selected PWN components is

\begin{equation}
\label{eq:hawc_sfr_count}
N_{\rm PWN,pred}^{\rm HAWC}=f_{\rm PWN}^{\rm HAWC}\,
\frac{N_{\rm PSR,0}}{N_\ast}\,
f_{8-150\,\mathrm{M}_\odot}\,f_{\rm isolated}\,
\frac{\dot M_\ast\,\Delta t}{\langle M_\ast\rangle},
\end{equation}

\noindent where $N_{\rm PSR,0}/N_\ast=1{,}236/2{,}000$ is the pulsar yield among simulated massive progenitors, $f_{8-150\,\mathrm{M}_\odot}=0.00637$ is their number fraction under the Kroupa IMF \cite{kroupa2001}, and $\langle M_\ast\rangle=0.586\,\mathrm{M}_\odot$ is the mean initial mass over $0.08$--$150\,\mathrm{M}_\odot$. We use the sampled age interval $\Delta t=1\,\mathrm{Myr}$ and set $f_{\rm isolated}=1$, treating all progenitors as following the assumed non-interacting evolution. The resulting scale factor from the synthetic sample to the Galaxy is $0.1402$ for the central star formation rate. Table~\ref{tab:norm_results} gives the corresponding counts. Its brackets describe spatial-realisation scatter; the uncertainty on $\dot M_\ast$ adds $11.5\%$ multiplicatively. Figure~\ref{fig:hawc_sfr_counts} shows the same results compared to the HAWC count.

For comparison, a stellar-mass normalisation using $M_\ast=(6.08\pm1.14)\times10^{10}\,\mathrm{M}_\odot$ \cite{licquia_newman2015_galmass}, constant formation over $10\,\mathrm{Gyr}$ and neglecting the mass returned to the ISM by stellar winds and supernovae gives an effective rate of $6.08\,\mathrm{M}_\odot\,\mathrm{yr}^{-1}$. The predicted counts are then $3.68$ times the values in table~\ref{tab:norm_results}; for Fiducial, the median is $23.24$ with a spatial-realisation range of $[20.14,\,26.86]$. The mass uncertainty adds $18.75\%$ multiplicatively. This estimate depends on the assumed formation history and mass return: the measured mass includes surviving stars and remnants, whereas the IMF mean mass describes stars at formation. It therefore does not directly determine the recent pulsar birth rate.

At the central star formation rate, the Short Period model produces the largest selected PWN population and the Low Field and Long Period models the smallest. The differences follow the dipole spin-down evolution: Long Period and Low Field sources have lower initial spin-down luminosities ($\propto B^2P^{-4}$) than Fiducial, despite their longer spin-down timescales ($\propto P^2B^{-2}$). Both the High Field and Short Period models enhance the early spin-down luminosity at the cost of faster spin-down. The two effects largely balance each other in the High Field model and keep its count close to Fiducial, but because the luminosity scales more steeply with period than the spin-down timescale, the Short Period pulsars are much more efficient at producing bright, observable sources than any other model. 

On their own, the rough assumptions made here do not allow us to take these detection count estimates to reliably rule out any of the models. In particular, most massive stars are expected to form in binaries \cite{2012Sci...337..444S,2023ASPC..534..275O}, even if supernova kicks lead to the formation of single neutron stars, which might power associations as isolated sources. Because effects like envelope stripping during mass transfer can increase the formation efficiency of neutron stars relative to black holes \cite{2021A&A...645A...5S,2021A&A...656A..58L}, the lack of binarity could lead to an overall underestimate in the number of pulsars. On the other hand, observed pulsar associations could include a contribution from lower-metallicity progenitors, which we did not account for. Because lower metallicities favour black hole formation, including them could instead decrease the formation efficiency of pulsars in our models. The highly energetic pulsars of the Short Period model, which has the highest predicted HAWC PWN count, occupy a virtually unfilled region of the $P$--$\dot{P}$ plane (figure~\ref{fig:ppdot_all_models}). Considering sources in this region would be some of the brightest existing pulsars, their non-detection itself disfavours the Short Period model.

Furthermore, the 3HWC catalogue counts significant emission peaks, which need not correspond to individual PWNe \cite{2020ApJ...905...76A}. A single extended halo can produce several entries, as observed around Geminga, and unidentified entries are not necessarily PWNe. Including these entries in a PWN count would raise the observed number relative to our PWN-only prediction. The catalogue also searches extended templates, which can recover emission missed by our fixed-aperture search, while our requirement that one pulsar dominate the source events rejects some confused peaks that a blind search can retain. Conversely, nearby sources can merge into one catalogue entry, and weak sources can be missed close to brighter ones. These effects act in opposite directions, so their net effect cannot be determined without applying the same source definition and selection to both samples.

A more accurate evaluation of how well the five models reproduce the evolution of pulsar associations can instead be achieved by comparing the probability distributions of association properties, free from normalisation uncertainties, which we do in section~\ref{subsec:cdf_tests}. 

\subsection{Distribution-level comparison}
\label{subsec:cdf_tests}

The shapes of the cumulative distribution functions (CDFs) are independent of the overall population normalisation and provide a complementary test of the models. We compare the luminosity defined in section~\ref{sec:association_catalogue}, the characteristic age $\tau_{\rm c}=P/(2\dot P)$ and the surface magnetic field $B(t)$ of eq.~\eqref{eq:bfield_ev_def} with the catalogue values \cite{wach2026cat}. Each selected pulsar contributes once to these distributions, even when both its PWN and halo are selected, but synthetic luminosities are always the sum of both the PWN and halo luminosities, when a halo is present. The observed sample combines surveys with different sky coverage and sensitivity, whereas we select the simulated pulsars with HAWC. An observational aperture can also miss extended emission included in the model luminosity. Both effects can shift the observed CDF even for the same underlying population. While radii are included in the catalogue, different definitions and possible non-detection of faint outer regions make the comparison less reliable for ranking our models. We therefore leave it to appendix~\ref{app:radius}, where the limited observed sample and differing morphology assumptions are discussed.

\begin{figure}[t]
    \centering
    \includegraphics[width=\linewidth]{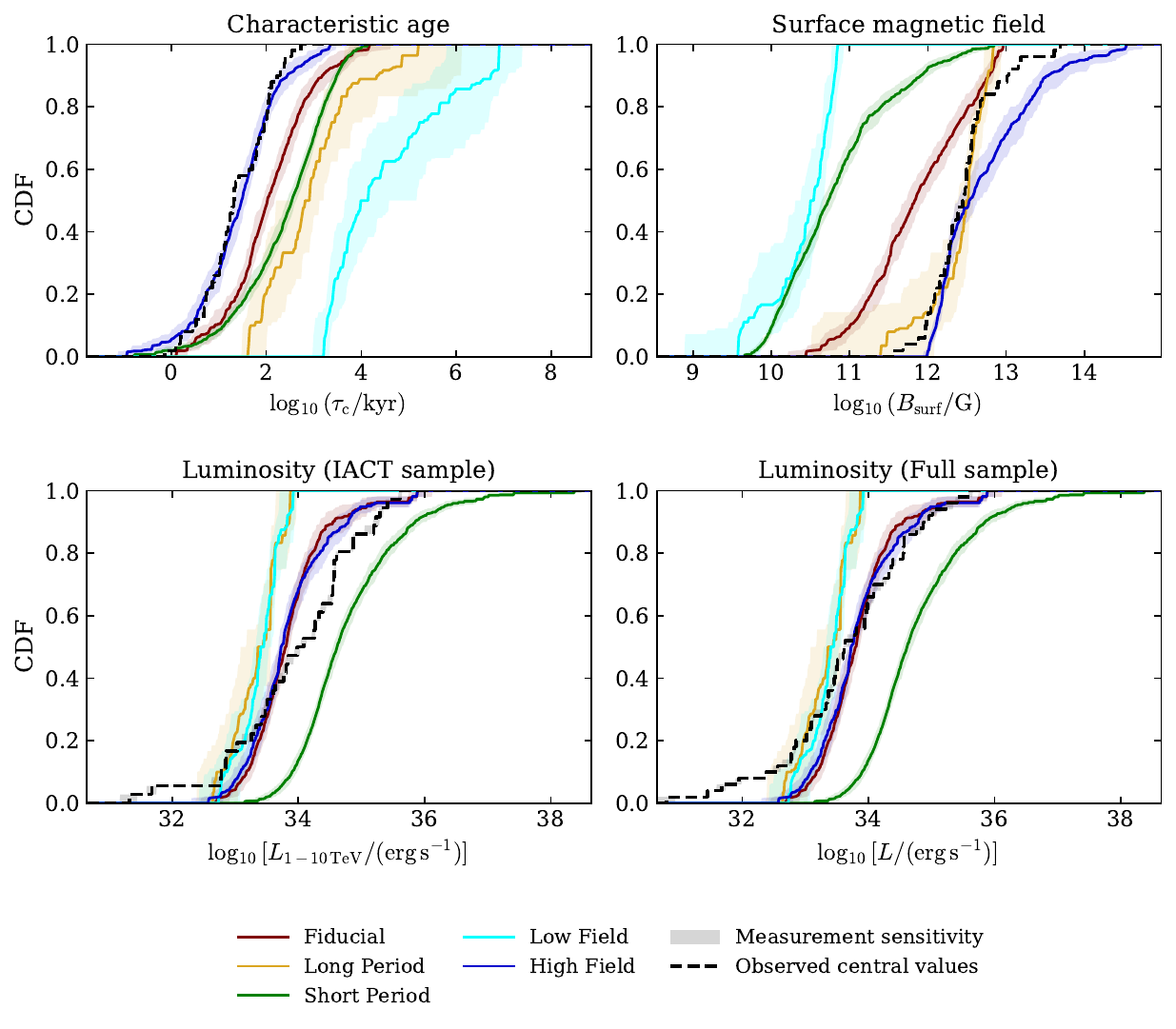}
    \caption{CDFs of characteristic age and surface magnetic field (top), and luminosity for the IACT (36 pulsars) and Full (50 pulsars) samples (bottom). Coloured curves and bands show the median and 16th--84th percentiles across spatial realisations. Each selected pulsar contributes once; simulated luminosity is the sum of its PWN and halo emission in $1$--$10\,\mathrm{TeV}$. Black dashed curves use observed central values, and grey bands show sensitivity to the adopted statistical errors. The IACT luminosities use $1$--$10\,\mathrm{TeV}$; the full sample retains the LHAASO catalogue bands. Neither comparison imposes a common survey selection or spatial aperture.}
    \label{fig:assoc_cdfs}
\end{figure}

We quantify the CDF differences with the Kolmogorov--Smirnov (KS) and Kuiper statistics, which are chosen as complementary tests. The KS statistic is the largest absolute difference between the CDFs, while the Kuiper statistic sums their largest positive and negative differences, so differences on both sides of a crossing contribute to the Kuiper distance. We calculate its two-sample probability from the conditional permutation distribution of the pooled ranks, retaining ties \cite{dimitrova2026kuiper}. Table~\ref{tab:statistics_main} reports the median and 16th--84th percentiles of these distances across $100$ spatial realisations per model, holding the observed central values fixed. We report nominal $p$-values and use the distances to compare models, since the number of selected pulsars differs between them. Figure~\ref{fig:assoc_cdfs} shows the corresponding CDFs, with the luminosity measurement sensitivity displayed separately.

\begin{table*}[t]
    \caption{Descriptive KS and Kuiper statistics for figure~\ref{fig:assoc_cdfs}, using fixed observed central values. Distances are medians with the 16th--84th percentile range across spatial realisations in brackets; probabilities are medians only. Probabilities below $10^{-10}$ are shown as upper bounds. }
    \label{tab:statistics_main}
    \centering
    \begin{tabular}{lcccc}
\hline\hline
Model & $D_{\rm KS}$ & $p_{\rm KS}$ & $V_{\rm Kuiper}$ & $p_{\rm Kuiper}$ \\
\hline
\multicolumn{5}{c}{\textit{Characteristic age, $\tau_{\rm c}$}} \\[2pt]
Fiducial & 0.392 [0.350, 0.435] & $5.00\times10^{-4}$ & 0.398 [0.353, 0.435] & $0.00568$ \\
Long Period & 0.713 [0.580, 0.870] & $6.40\times10^{-4}$ & 0.713 [0.580, 0.870] & $0.00673$ \\
Short Period & 0.547 [0.506, 0.582] & $<10^{-10}$ & 0.566 [0.522, 0.602] & $4.53\times10^{-10}$ \\
Low Field & 1.000 [1.000, 1.000] & $1.59\times10^{-10}$ & 1.000 [1.000, 1.000] & $4.70\times10^{-9}$ \\
High Field & 0.158 [0.118, 0.202] & 0.487 & 0.233 [0.198, 0.287] & $0.438$ \\
\hline
\multicolumn{5}{c}{\textit{Surface magnetic field, $B_{\rm surf}$}} \\[2pt]
Fiducial & 0.512 [0.450, 0.556] & $2.03\times10^{-6}$ & 0.519 [0.466, 0.572] & $1.46\times10^{-5}$ \\
Long Period & 0.306 [0.212, 0.407] & 0.466 & 0.440 [0.343, 0.560] & $0.415$ \\
Short Period & 0.858 [0.836, 0.883] & $<10^{-10}$ & 0.858 [0.836, 0.883] & $<10^{-10}$ \\
Low Field & 1.000 [1.000, 1.000] & $1.59\times10^{-10}$ & 1.000 [1.000, 1.000] & $4.70\times10^{-9}$ \\
High Field & 0.265 [0.203, 0.332] & 0.0407 & 0.306 [0.259, 0.355] & $0.0861$ \\
\hline
\multicolumn{5}{c}{\textit{IACT luminosities (36 pulsars)}} \\[2pt]
Fiducial & 0.290 [0.237, 0.343] & 0.049 & 0.446 [0.388, 0.487] & $0.00329$ \\
Long Period & 0.528 [0.528, 0.616] & 0.0204 & 0.651 [0.583, 0.766] & $0.0279$ \\
Short Period & 0.393 [0.369, 0.419] & $1.67\times10^{-4}$ & 0.393 [0.369, 0.419] & $0.00231$ \\
Low Field & 0.531 [0.528, 0.611] & 0.0102 & 0.667 [0.603, 0.750] & $0.011$ \\
High Field & 0.254 [0.206, 0.303] & 0.0988 & 0.381 [0.328, 0.442] & $0.023$ \\
\hline
\multicolumn{5}{c}{\textit{Full catalogue luminosities (50 pulsars)}} \\[2pt]
Fiducial & 0.216 [0.187, 0.244] & 0.163 & 0.359 [0.305, 0.399] & $0.0193$ \\
Long Period & 0.440 [0.400, 0.498] & 0.0778 & 0.580 [0.520, 0.702] & $0.0645$ \\
Short Period & 0.530 [0.499, 0.555] & $3.56\times10^{-10}$ & 0.530 [0.499, 0.555] & $1.07\times10^{-8}$ \\
Low Field & 0.440 [0.400, 0.480] & 0.0611 & 0.614 [0.548, 0.680] & $0.0219$ \\
High Field & 0.198 [0.155, 0.234] & 0.242 & 0.300 [0.248, 0.350] & $0.101$ \\
\hline
\end{tabular}

\end{table*}

\paragraph{Luminosity.} As luminosity is a direct proxy to detectability, the behaviour of its CDFs in figure~\ref{fig:assoc_cdfs} can be understood along the same lines as the normalisation behaviour in section~\ref{subsec:norm_tests}, for either sample. Relative to Fiducial, High Field varies little, thanks to higher birth spin-down luminosity balancing out shorter spin-down timescales, injecting roughly the same lepton energy into the association. Low Field, by contrast, has sources that are already less luminous at birth, which cannot be compensated for by long spin-down timescales, in terms of the lepton injection. Long Periods overlap with Low Field for the same reason, while Short Periods produce an abundance of highly luminous sources thanks to the uneven period-scaling of spin-down luminosity and timescale.

Both statistics, for the full pulsar sample, show a preference for the High Field and Fiducial models, without a clear preference for either within uncertainties. In contrast, the Short Period population is shifted towards higher luminosities, while Long Period and Low Field produce fainter associations. Similarly to the normalisation (section~\ref{subsec:norm_tests}), this follows the dependence of the initial spin-down luminosity on the birth parameters, $\dot E_0\propto B_0^2P_0^{-4}$, with short birth periods increasing the power available to the association, whereas long periods and low fields reduce it.

The preference for the Fiducial and High Field models largely comes from their proximity to the median and upper ranges of the luminosity distribution. All five models select some associations below $10^{33}\,\mathrm{erg\,s^{-1}}$. The median fraction below this luminosity is $4.4\%$ for Fiducial and $7.5\%$ for High Field, compared with $6/36$ ($16.7\%$) in the IACT sample and $10/50$ ($20\%$) in the Full sample. This deficit concerns the fraction of faint associations that enter the sample. At a given luminosity, flux falls with distance. At a given flux, a more extended source has lower surface brightness and contributes fewer events to a fixed aperture.

When comparing the two observational samples, the IACT and full observational CDFs differ by a KS distance of $0.172$. For Fiducial, the median model--data distance increases from $0.216$ with the full sample to $0.290$ with the IACT sample, whereas for Short Period it decreases from $0.530$ to $0.393$. The fraction of observed associations below $10^{34}\,\mathrm{erg\,s^{-1}}$ falls from $32/50$ in the Full sample to $18/36$ in the IACT sample. This brings the IACT distribution closer to the bright Short Period population. The Fiducial CDF crosses the observed one, so the Kuiper statistic also includes a discrepancy of the opposite sign. Short Period has a smaller Kuiper distance than Fiducial for IACT alone, while Fiducial has the smaller KS distance in both samples. Sampling the adopted statistical errors changes the median KS distances by at most $0.028$, and omitting N157B changes them by less than $0.016$. High Field has the smallest median luminosity distances in both samples, with intervals that overlap those of Fiducial.

\paragraph{Magnetic field.} Figure~\ref{fig:assoc_cdfs} shows a straightforward behaviour between the models:  compared to Fiducial, High and Low Field are shifted up or down, roughly staying within their respective initial field intensity range, but with a cut around $10^{9}\,\mathrm{G}$ where even the shortest-period sources would be too dim to be detected. The Short and Long Periods share the same maximum field as Fiducial, but their minima are below and above Fiducial, respectively, thanks to the effect of period on luminosity.

The High Field model is again favoured (table~\ref{tab:statistics_main}, second block), when comparing magnetic fields, but now shares this position with the Long Period model; they give respective median KS distances of $0.265$ and $0.306$, with significant overlap within uncertainties. The Kuiper distances give the same ordering, with medians of $0.306$ and $0.440$. Their 16th--84th percentile intervals overlap between $0.343$ and $0.355$. The separations are larger for Fiducial, Short Period and Low Field, at $0.512$, $0.858$ and $1.000$, respectively. Long Period and Fiducial use the same range of initial magnetic fields, yet the selected Long Period pulsars have higher fields. The longer initial periods reduce the spin-down luminosity, so the selected sample favours fields near the upper end of this range. In Short Period, rapid rotation allows lower-field pulsars to remain observable, shifting the distribution below the measured fields. The observed field distribution therefore depends on the initial periods as well as on the initial fields.

From figure~\ref{fig:assoc_cdfs}, the common difference between the High Field and all other models is that it is the only one to fill the $\gtrsim10^{13.5}\,{\rm G}$ range, which holds $\sim20\%$ of observations. While High Field model produces no observable sources for $\lesssim10^{12}\,{\rm G}$, where $\sim10\%$ of observations reside, the median of the Long Period model in the region overestimates the fraction of sources by a comparable amount. This suggests that intermediate birth field intensities could better reproduce observed associations, although this could also be compensated for by shorter initial periods.

Appendix~\ref{app:characteristic_field} repeats the comparison using the same orthogonal-dipole field estimate as the catalogue.

\paragraph{Characteristic age.} Because  the characteristic age does not correspond to the real age of the objects, interpreting its CDFs requires care not to treat it as the same time over which luminosity and field are evolving. Since $\tau_{\rm c}\propto P^2/B^2$, the characteristic age should be understood as a proxy for the correlation between period and field intensity in the observed sources. Correspondingly, we first note in figure~\ref{fig:assoc_cdfs} that the Short Period model is the one that most closely keeps to the same $\tau_{\rm c}$ range as Fiducial, with a relative shift to ``older'' objects. Since shorter periods on average decrease the characteristic age, this is attributed to an increased selection of low-field sources permitted by the higher luminosities (see other panels of figure~\ref{fig:assoc_cdfs}). Long Period and Low Field are both naturally shifted to greater characteristic ages, but because the shift to low fields does not impact detectability as strongly as to long periods, the Low Field model can reach greater $\tau_{\rm c}$ while still occupying the same luminosity range as Long Period. Finally, High Field is the only model to shift to lower characteristic ages, nearly entirely overlapping with the observed population. This can be directly attributed to the field intensity coupled once again to steeper scaling of spin-down luminosity to period than fields: while the Short Period model could allow selection of enough low-field sources to overall shift the distribution slightly upwards in $\tau_{\rm c}$, the High Field model cannot analogously select long-period sources, and therefore shifts $\tau_{\rm c}$ down.

\begin{figure}[t]
    \centering
    \includegraphics[width=\linewidth]{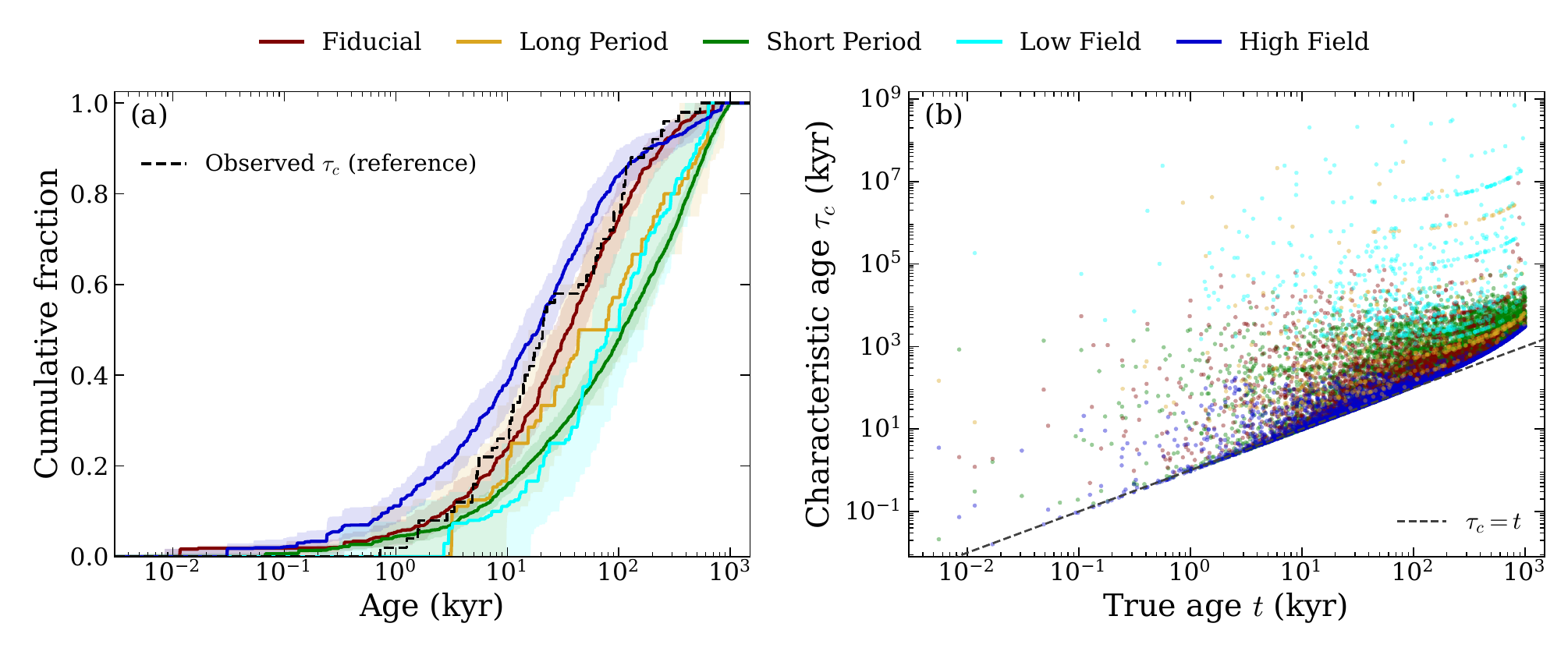}
    \caption{Left: synthetic true pulsar age CDFs (solid lines) compared to observed characteristic age CDF (dashed line), shown only for reference. Right: characteristic vs. true age comparison from synthetic sample.}
    \label{fig:psr_synth_ages}
\end{figure}

The visual evaluation is supported by statistical tests. The High Field model gives a median KS distance of $0.158$, ranging $0.118-0.202$ ($16$th-$84$th percentiles), with a median $p$-value of $0.487$, which is the strongest KS distance obtained by any model over any variables in our batch of tests. The median KS distances for the other models range from $0.392$ to $1.000$. This remains true of the Kuiper statistics, where the $84$th percentile for High Field is $0.287$, and the $16$th percentile of the next preferred model, Fiducial, is $0.353$. Figure~\ref{fig:assoc_cdfs} makes it clear that the robust preference for the High Field model, above uncertainties, is due to an overestimation by at least roughly one order of magnitude by all other models.

We check also the degree of deviation between characteristic age and true age in our synthetic samples in figure~\ref{fig:psr_synth_ages}, where the true age CDFs are also compared to the observed characteristic age CDF for reference. From the right panel of figure~\ref{fig:psr_synth_ages}, the High Field model is overall the one with the least deviation between the two ages, followed by Fiducial, Long Period and Short Period. The Low Field model far exceeds the bulk deviation for all other models, giving characteristic ages up to $\sim10^9\,{\rm kyr}$ for $\sim10^3\,{\rm kyr}$ old sources, which is to be expected since those have the longest average spin-down timescales across birth periods, for which the characteristic age is only a rough upper limit on the true age; the inverse argument applies to the low deviation for High Field. The left panel of figure~\ref{fig:psr_synth_ages} shows that the synthetic true ages are still significantly shifted, even if by construction they are restricted to $\leq 10^3\,{\rm kyr}$.  While we cannot directly compare the synthetic true age to the observed characteristic age, if the High Field model were assumed  to best represent the real population of pulsars with known associations, this would imply characteristic ages only overestimate their age by a factor of a few.

\subsection{Predictions for next-generation experiments}
\label{subsec:future}

We report in table~\ref{tab:source_finder_peaks} the counts of detected PWNe and halos found directly from our synthetic samples, corresponding to the common $79{,}104$ pulsar sample. The HAWC and SWGO selections use different sky coverage and response estimates, selecting a different number of PWN and halo sources for each synthetic population. While the population size is arbitrary, the ratio between SWGO and HAWC counts can be used to predict future SWGO detections, given a model, from an assumed population and normalisation. Since in sections~\ref{subsec:norm_tests} and~\ref{subsec:cdf_tests} we found our models to more reasonably capture relative behaviour than absolute counts, we normalise the combined HAWC PWN and halo counts to 26, the size of a 3HWC reference sample that includes unidentified sources \cite{2020ApJ...905...76A}. For each model we set $k=26/\langle N_{\rm PWN}^{\rm HAWC}+N_{\rm halo}^{\rm HAWC}\rangle$ and apply this factor to every realisation of both surveys. These results are reported in table~\ref{tab:source_finder_peaks_scaled}.

\begin{table*}[t]
\caption{Mean number of PWN and halo components selected by the event-map pipeline over $100$ spatial realisations. Uncertainties are the standard deviations between realisations. A component is counted only when its physical source contributes more than half of the source events in at least one detection aperture. These values refer to the common $79{,}104$ pulsar synthetic sample and are not normalised to the Milky Way population.}
\label{tab:source_finder_peaks}
\centering
\begin{tabular}{lcccc}
\hline\hline
Model & $N_\mathrm{PWN}^\mathrm{HAWC}$ & $N_\mathrm{halo}^\mathrm{HAWC}$ & $N_\mathrm{PWN}^\mathrm{SWGO}$ & $N_\mathrm{halo}^\mathrm{SWGO}$ \\
\hline
Fiducial & $45.4\pm5.9$ & $7.3\pm2.8$ & $63.3\pm7.1$ & $9.4\pm2.9$ \\
High Field & $50.7\pm6.9$ & $3.8\pm1.8$ & $92.2\pm8.0$ & $7.4\pm2.4$ \\
Low Field & $9.2\pm3.1$ & $1.3\pm1.1$ & $25.4\pm4.5$ & $3.4\pm1.9$ \\
Short Period & $132.0\pm8.6$ & $15.3\pm3.5$ & $126.5\pm9.4$ & $16.3\pm3.7$ \\
Long Period & $8.1\pm2.6$ & $0.3\pm0.6$ & $26.6\pm4.8$ & $0.8\pm0.9$ \\
\hline
\end{tabular}
\end{table*}

\begin{table*}[t]
\caption{Mean HAWC and SWGO counts after scaling each realisation by the model-specific factor $k$. The HAWC mean is 26 by construction. The uncertainties are standard deviations at fixed $k$, with the HAWC PWN and halo counts summed within each realisation.}
\label{tab:source_finder_peaks_scaled}
\centering
\begin{tabular}{lcccc}
\hline\hline
Model & $k$ & $N^\mathrm{HAWC}$ & $N_\mathrm{PWN}^\mathrm{SWGO}$ & $N_\mathrm{halo}^\mathrm{SWGO}$ \\
\hline
Fiducial & 0.494 & $26.0\pm3.1$ & $31.2\pm3.5$ & $4.6\pm1.4$ \\
High Field & 0.477 & $26.0\pm3.5$ & $44.0\pm3.8$ & $3.5\pm1.1$ \\
Low Field & 2.474 & $26.0\pm8.5$ & $62.9\pm11.1$ & $8.4\pm4.6$ \\
Short Period & 0.176 & $26.0\pm1.5$ & $22.3\pm1.7$ & $2.9\pm0.7$ \\
Long Period & 3.095 & $26.0\pm8.2$ & $82.3\pm15.0$ & $2.5\pm2.7$ \\
\hline
\end{tabular}
\end{table*}

For the Fiducial model, we find about 45 selected PWNe and seven halos with HAWC, and 63 PWNe and nine halos with SWGO before scaling (table~\ref{tab:source_finder_peaks}). The Short Period model yields the largest selected populations for both observatories, while the Long Period and Low Field models yield the smallest. The ordering of SWGO predictions follows from HAWC counts, explained by the same mechanisms as in section~\ref{subsec:norm_tests}. Short Period gives similar unscaled totals for the two surveys and has the largest HAWC count, so it has the smallest $k$. After scaling, it predicts the fewest SWGO PWNe and the second fewest halos. Its combined SWGO count is close to 26. The other models give about $1.4$--$3.3$ times as many SWGO components as HAWC components.

The reported counts are also affected by crowding in the field of view, since a nearby nebula can extend across several apertures even where its surface brightness is low. In a crowded field, each aperture can also contain photons from several pulsars. In the Fiducial model, about $790$ of $810$ HAWC candidates and $3{,}900$ of $4{,}000$ SWGO candidates contain events from more than one pulsar. No pulsar supplies more than half of the source events in about $690$ HAWC apertures and $3{,}500$ SWGO apertures. Tables~\ref{tab:source_finder_peaks} and~\ref{tab:source_finder_peaks_scaled} count each selected component once, even when it dominates several apertures.

\section{Discussion}
\label{sec:discuss}

We collect in table~\ref{tab:mean_statistics} the mean KS and Kuiper statistics per model over the three tested variables, for the two luminosity comparisons. In every case, High Field is the overall preferred model by a clear margin, followed by Fiducial. Low Field is consistently ranked last. Long Period and Short Period share the intermediate range, without one being clearly preferred over the other for all cases. This is consistent with the individual  evaluations in section~\ref{subsec:cdf_tests}. For the preferred model, High Field, the characteristic age is the variable that most contributes to the low statistical distance on its own. The observed HAWC sample in figure~\ref{fig:hawc_sfr_counts} includes halos, whereas the star formation rate estimates count only PWNe. Fiducial and High Field predict roughly the same number of detections, between the upper and lower extremes of our models. 

\begin{figure}[t]
    \centering
    \includegraphics[width=\linewidth]{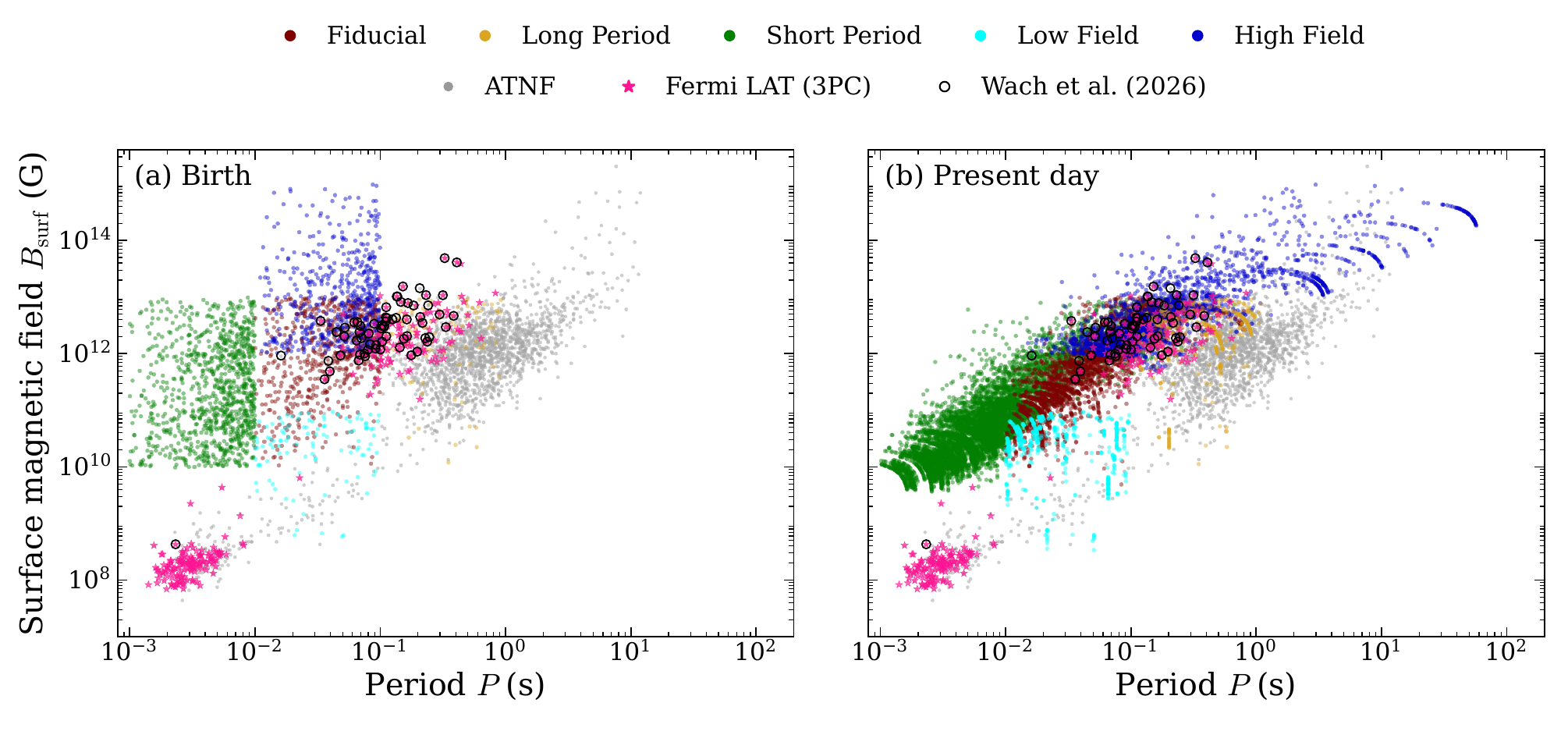}
    \caption{Period and surface magnetic field of pulsars selected through their PWN or halo emission by HAWC, at birth (left) and at the simulated present age (right). All spatial realisations are included, with repeated coordinates plotted once. ATNF \cite{manchester2005atnf}, Fermi LAT (3PC) \cite{smith2023pulsars} and the pulsar environment catalogue of Wach et al. \cite{wach2026cat} are shown at their observed present-day values in both panels. Catalogue fields use the standard orthogonal-dipole estimate, while synthetic fields are the model values for a magnetic inclination of $45^\circ$.}
    \label{fig:period_field}
\end{figure}

A comparison of normalisations is further complicated by the presence of dark sources: the Fourth HAWC Catalog (4HWC \cite{Groetsch:2025Xj}), for example, counts 12 sources with no associated SNR, X-ray binary, or pulsar (ATNF or Fermi), but which could nevertheless have a pulsar whose beam does not intersect our line of sight as their accelerator. Constraints on gamma-ray pulsars with $\dot{E}$ within $10^{35}$--$10^{37}\,{\rm erg}\,{\rm s}^{-1}$ (roughly $\sim80\%$ of the sources included in Wach et al. \cite{wach2026cat}) put their beaming fraction in the $\sim0.5$--$0.67$ range (\cite{johnston2020beamingfraction}; but cf. \cite{shimasue2026constrainingpulsarbeamingfraction}), so up to $50\%$ of pulsar associations could have no observable pulsar. This suggests an intrinsic undercount of detectable PWNe and halos in the observed sample we benchmark our models against, since it does not include dark sources, and our synthetic models do not account for the beaming fraction. Taken together with other caveats raised in section~\ref{subsec:norm_tests}, we do not consider the normalisation test to conclusively support or challenge our CDF-based conclusions, though it highlights needs for further development in population synthesis methods for associations.

As discussed in section~\ref{subsec:cdf_tests}, the preference for the High Field model cannot be solely explained by a better match in terms of magnetic field intensities themselves, since the Long Period model shows that initial period assumptions can also potentially produce a similar match. The Long Period model is an illustrative counter-example to High Field, because while it occupies the same $B_{\rm surf}$ range as the bulk of observations, it produces characteristic ages that are too large, and it consistently produces under-luminous sources, since its initial spin-down luminosities cannot explain the measured association luminosities. 

Our results for birth period and magnetic field variations suggest two fundamental axes for reproducing association properties. First, they are particularly sensitive to the early evolution of the host pulsar, in terms of its birth spin-down luminosity and spin-down timescale. Magnetic field variations change initial spin-down luminosity and timescale in tandem, for a dipole model, while period variations increase luminosity more steeply than timescale. Second, the $B_{\rm surf}\sim10^{11.5}$--$10^{13.5}\,{\rm G}$ of known pulsars with associations cannot easily accommodate millisecond-range initial periods, because the increase in luminosity can select lower-field sources that are not observed.

Figure~\ref{fig:period_field} shows the birth and present-day properties of the selected pulsars alongside the observed catalogues. For High Field, the median birth period and field across spatial realisations are $P_0\simeq40\,\mathrm{ms}$ and $B_0\simeq3.5\times10^{12}\,\mathrm{G}$. These pulsars are presently middle-aged, $\sim10$--$100\,\mathrm{kyr}$, with characteristic ages corresponding to their real ages within a factor of a few, and present-day field intensities that are effectively the same as their birth fields. High birth spin-down luminosities are important for feeding the high-energy lepton injection necessary to power $1$--$10\,{\rm TeV}$ emission, and intense birth magnetic fields can provide this alongside a shorter spin-down timescale that explains why detectable present-day sources do not show the older, weaker fields that might characterise exceptionally bright, originally millisecond sources instead. High-field pulsar evolution might involve significant energy sinks beyond dipole spin-down, such as the torque of particle winds themselves, like in the case of PSR B1931+24 \cite{kramer2006wind}. Wind-driven evolution has been directly connected to nebular emission in the past, for example for  PSR B0540-69 \cite{ge2019wind} and Swift J1834.9-0846 \cite{li2026wind}. A complete characterisation of pulsar association sources would therefore require accounting, at a minimum, for different braking indexes, alongside a finer exploration of the initial parameter space.

\begin{table*}[t]
\caption{KS and Kuiper statistics averaged over characteristic age, surface magnetic field and luminosity within each spatial realisation. Values are the median with offsets to the 16th and 84th percentiles across realisations. The Full and IACT columns use the respective luminosity samples and the same age and field samples. Models are ordered by the median Full-sample KS statistic.}
\label{tab:mean_statistics}
\centering
\begin{tabular}{lcccc}
\hline\hline
 & \multicolumn{2}{c}{Full sample} & \multicolumn{2}{c}{IACT sample} \\
Model & $D_{\rm KS}$ & $V_{\rm Kuiper}$ & $D_{\rm KS}$ & $V_{\rm Kuiper}$ \\
\hline
High Field & $0.210_{-0.024}^{+0.023}$ & $0.283_{-0.033}^{+0.024}$ & $0.232_{-0.036}^{+0.023}$ & $0.315_{-0.033}^{+0.021}$ \\
Fiducial & $0.375_{-0.039}^{+0.030}$ & $0.428_{-0.044}^{+0.027}$ & $0.405_{-0.049}^{+0.030}$ & $0.457_{-0.043}^{+0.029}$ \\
Long Period & $0.493_{-0.056}^{+0.053}$ & $0.587_{-0.057}^{+0.067}$ & $0.529_{-0.058}^{+0.054}$ & $0.614_{-0.061}^{+0.066}$ \\
Short Period & $0.645_{-0.024}^{+0.020}$ & $0.650_{-0.021}^{+0.022}$ & $0.599_{-0.020}^{+0.020}$ & $0.604_{-0.018}^{+0.021}$ \\
Low Field & $0.813_{-0.013}^{+0.013}$ & $0.871_{-0.022}^{+0.022}$ & $0.844_{-0.001}^{+0.027}$ & $0.889_{-0.021}^{+0.028}$ \\
\hline
\end{tabular}

\end{table*}

While our pipeline can robustly demonstrate trends between parameters of pulsar evolution and properties of the observable populations, there remain avenues of improvement before it can reliably predict absolute counts from first principles. The event-map calculation uses public point-source responses and does not constitute a complete instrument likelihood analysis. It relies on exposure-derived background models, symmetric PSFs, fixed circular apertures and a planar WCS approximation. For SWGO, the background, geometric sensitivity scaling and analysis mask use the same assumed site latitude of $-24^\circ$ and a $30^\circ$ zenith limit. We use raw candidate counts only to characterise background structure and source confusion, while the population predictions include strict physical-source majority associations. Instrument-level source-count predictions will require instrument response functions and forward-folded multi-source morphology.

\section{Conclusions}
\label{sec:conclusions}

We have introduced in this paper a full population synthesis pipeline for pulsar wind nebulae and pulsar halos, starting from zero-age Main Sequence stellar populations, up to the inclusion of approximate selection effects for gamma-ray observatories. We model pulsar halo evolution as a single-zone, 1D diffusive process, while pulsar wind nebula evolution follows the empirically-calibrated model from ref.~\cite{hess2018}. We explicitly connect pulsar association properties to pulsar properties, following a dipole spin-down model initialised from assumed birth-period and birth-magnetic-field distributions. We employ the population synthesis code {\sc COMPAS} \cite{riley2022compas} to calculate the number of pulsars per star-forming mass in the Galaxy and scale the number of PWN and halo components selected in simulated HAWC and SWGO surveys. Finally, we compare how the adopted physical assumptions affect these selected populations, and evaluate models against observations using KS and Kuiper tests.

Our results demonstrate that population synthesis methods can yield substantial conclusions about the sources of pulsar association TeV emission, adding to a growing body of works using population synthesis codes to obtain empirical constraints on pulsar physics \cite{chattopadhyay2020compas,chattopadhyay2021compas,song2025compas, sgalletta2023sevn,sautron2026sevn}. Among five different models for pulsar birth periods and magnetic fields, our KS and Kuiper tests show a robust preference for a ``High Field'' model with initial fields sampled from a log-uniform distribution between $10^{12}$--$10^{15}\,{\rm G}$ and initial periods sampled from a log-uniform distribution between $10$--$100\,{\rm ms}$. This preference is strongly tied to the different scalings of birth spin-down luminosity and timescale with period and magnetic field, so that it depends on our choice of a pure dipole spin-down model. Future extensions of our code, which will be made publicly available upon publication, could include freeing the braking index as an input parameter (see \cite{song2025compas}), and our results are encouraging for the prospects of evaluating it at a population level.

Given a range of assumed input models and parameters, population synthesis can bracket expected detections from future facilities. Here, by normalising the count of sources selected in a HAWC mask to the actual count from the Third HAWC Catalog, we predict detections by the future SWGO at 3HWC-like sensitivity. From our preferred ``High Field'' model we found an expected SWGO count of $\sim48$, roughly twice as many as HAWC, and even in the most pessimistic, ``Short Period'' model, $\sim24$, around as many as 3HWC. With purpose-made selection effect models, our framework could be used to forecast expected observations for other future Cherenkov observatories.

A future denser exploration of the pulsar birth parameter space could more precisely constrain the existence of a preferred region for association progenitors. This would be an important step towards determining whether the development of halos, in particular, is a common feature of middle-aged pulsars, or can only be produced by a subset of the population. Besides variations on the braking index mentioned below, and in better accounting for dark sources (section~\ref{sec:discuss}), further improvements in modelling halos could involve a two-zone diffusive model to account for the ISM-like diffusion farther away from the pulsar \cite{martin2022}; for emerging correlations, or lack thereof, between halo dimensions, age and luminosity in current samples \cite{wach2026cat}; and for the effects of binary evolution on progenitors and on Galactic orbits (as done for black holes in, e.g., \cite{wagg2026}).  Likewise, a common survey selection is still needed to turn the comparisons into formal constraints on those assumptions. 

The challenge remains in implementing all such mechanisms while retaining the fast computation that enables population-level studies over dozens of different models. Our work represents the first fast implementation targeted at pulsar associations coupled to stellar populations. With new data from the next generation of observatories, and integration of further pulsar and stellar physics, pulsar associations may be a further window into the zoo of pulsar populations.

\clearpage

\appendix

\begin{figure}[t]
\centering
\begin{subfigure}{.49\textwidth}
  \centering
  \includegraphics[width=\linewidth]{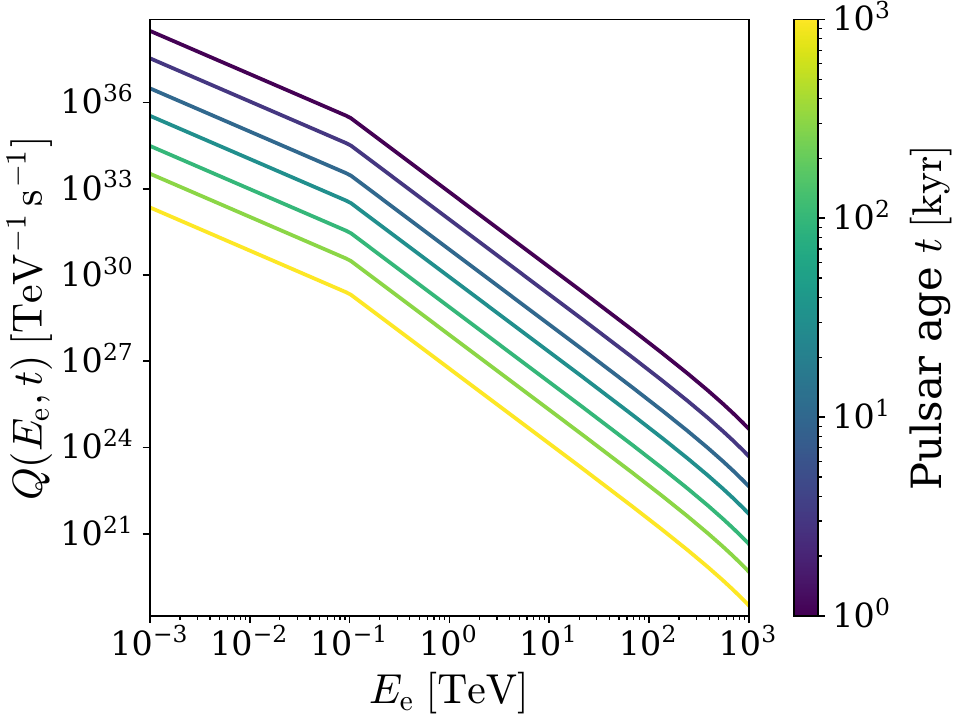}
  \caption{}
  \label{fig:inj_spectrum_example}
\end{subfigure}\hfill
\begin{subfigure}{.49\textwidth}
  \centering
  \includegraphics[width=\linewidth]{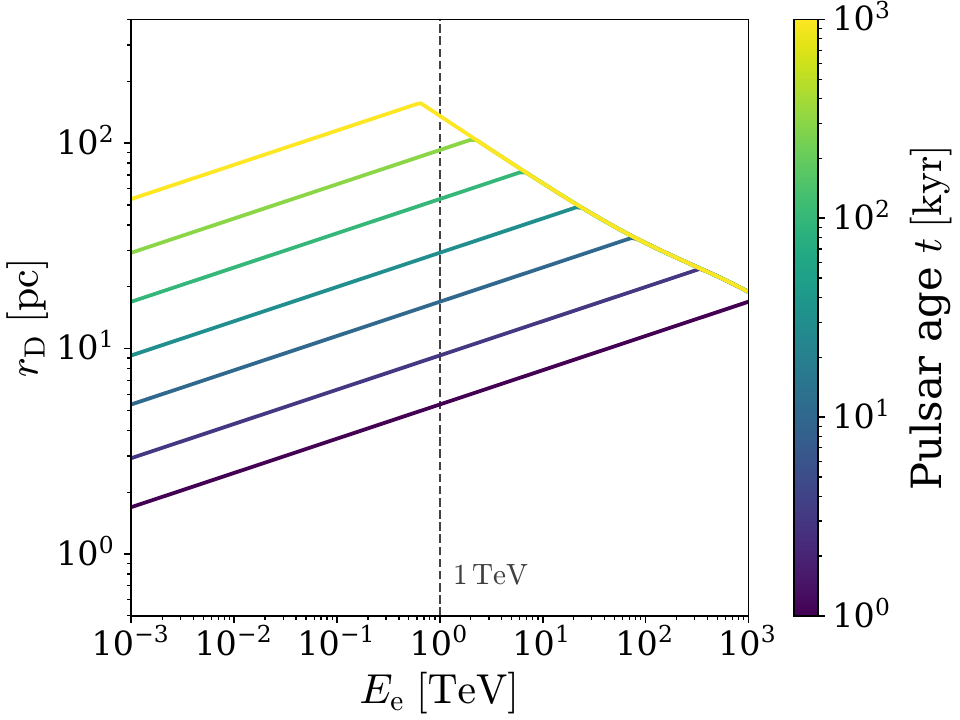}
  \caption{}
  \label{fig:diffusion_radius}
\end{subfigure}
\caption{Left: Instantaneous lepton injection spectra for a pulsar with $P_0=97\,\mathrm{ms}$ and $\dot E_0=2.6\times10^{40}\,\mathrm{erg\,s^{-1}}$, using $\alpha_1=1.5$, $\alpha_2=2.6$ and the decay timescale in table~\ref{tab:input_params}. Right: Diffusion radius as a function of electron energy. Colours indicate pulsar age. In the uncooled regime, $t<t_\mathrm{cool}$ and the radius grows with age; in the cooled regime, $t>t_\mathrm{cool}$ and the curves coincide. The dashed line marks the lower energy of $1\,\mathrm{TeV}$ used to define the halo radius.}
\label{fig:lepton_spectrum}
\end{figure}

\section{Lepton injection and diffusion}
\label{app:halo_illustration}

For better illustrating our assumptions when modelling halos (section~\ref{subsec:halo_models}), we include here, for an illustrative source, the lepton injection spectrum (figure~\ref{fig:inj_spectrum_example}, following eqs.~\ref{eq:lepton_inj_spectrum_def}, \ref{eq:lepton_inj_norm}) and diffusion radius (figure~\ref{fig:diffusion_radius}, following eqs.~\ref{eq:def_halo_radius}, \ref{eq:tcool_kn}), as a function of pulsar age. The halo radius follows the diffusion radius below $1\,{\rm TeV}$, and is fixed to the $1\,{\rm TeV}$ radius above (eq.~\ref{eq:def_halo_radius}).

\section{Comparison of source radii}
\label{app:radius}

The event generator represents each PWN or halo component as a uniform disk of outer radius $R_{\rm disk}$. To compare this size with the one-sigma-equivalent containment radius in Wach et al. \cite{wach2026cat}, we use the small-angle conversion
\begin{equation}
R_{39}=\sqrt{1-\exp(-1/2)}\,R_{\rm disk}\simeq0.6273\,R_{\rm disk}.
\end{equation}
The observed radii already follow this containment convention and are not converted again.

\begin{figure}[t]
    \centering
    \includegraphics[width=\linewidth]{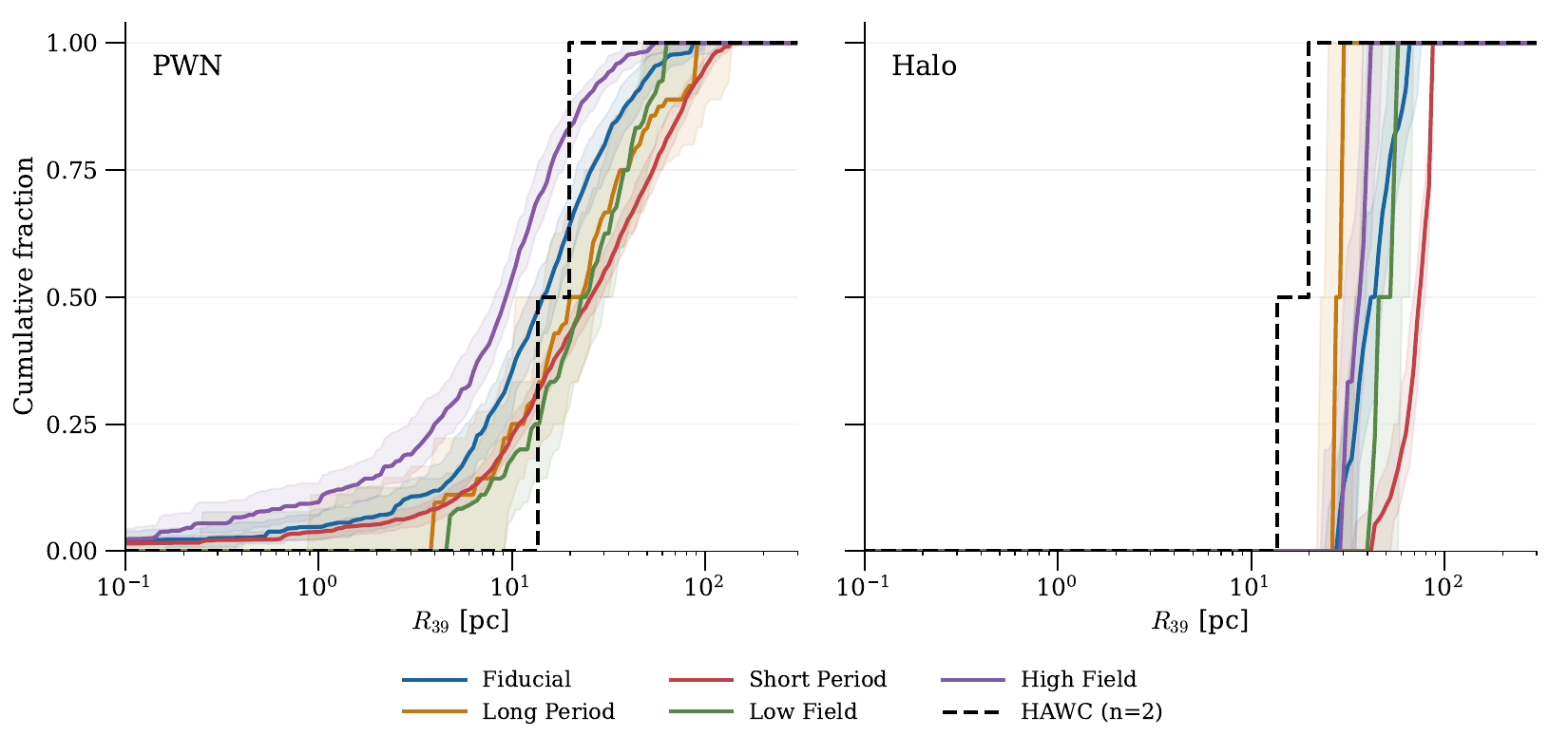}
    \caption{Radius distributions of HAWC-selected PWN (left) and halo (right) components. Solid curves show the median CDF and shaded bands the 16th--84th percentiles across spatial realisations containing at least one selected component. The dashed curve shows the two HAWC extensions retained from Wach et al. \cite{wach2026cat}.}
    \label{fig:radius_comparison}
\end{figure}

We retain HAWC entries described by a Gaussian profile, with positive physical extensions and uncertainties, no reported nonzero eccentricity, and a single extended Gaussian component associated with the pulsar. Entries with no reported eccentricity are provisionally included. This leaves MGRO J1908+06 and HAWC J1928+178, with $R_{39}=19.85\pm0.41\,\mathrm{pc}$ and $13.63\pm3.03\,\mathrm{pc}$, respectively. Point-source templates and fixed sizes are not treated as measured extensions or upper limits. Figure~\ref{fig:radius_comparison} compares these observations with the selected PWN and halo components separately. The small observed sample and the absence of a selection model for measurable extensions limit this comparison. Moreover, the radius conversion does not account for undetected faint emission or the combined profile of overlapping components. We therefore use the radius distributions as a descriptive comparison, rather than a test of the physical models.

\section{Characteristic magnetic-field comparison}
\label{app:characteristic_field}

For comparison with the ATNF estimates, we also calculate $B_{\rm char}\simeq3.2\times10^{19}\sqrt{(P/\mathrm{s})\dot P}\,\mathrm{G}$ with the period $P$ expressed in seconds and $\dot P$ in $\mathrm{s\,s^{-1}}$, assuming a radius of $10\,\mathrm{km}$, a moment of inertia of $10^{45}\,\mathrm{g\,cm^2}$ and an orthogonal magnetic dipole. With the model inclination of $45^\circ$, eq.~\eqref{eq:omega_ev_def} gives $B_{\rm char}=B_{\rm surf}\sin45^\circ\simeq0.71 B_{\rm surf}$ for these same stellar parameters. Table~\ref{tab:statistics_characteristic_field} repeats the magnetic-field comparison with this estimate, counting each selected pulsar once.

\begin{table}[t]
\caption{KS and Kuiper statistics comparing the model characteristic magnetic fields with the observed ATNF estimates. The first row for each model gives the median, and the two rows below give the 16th and 84th percentiles across spatial realisations. Probabilities below $10^{-10}$ are shown as in table~\ref{tab:statistics_main}.}
    \label{tab:statistics_characteristic_field}
    \centering
    \begin{tabular}{lcccc}
\hline\hline
Model & $D_\mathrm{KS}$ & $p_\mathrm{KS}$ & $V_\mathrm{Kuiper}$ & $p_\mathrm{Kuiper}$ \\
\hline

Fiducial & 0.572 & $4.44\times10^{-8}$ & 0.572 & $9.30\times10^{-7}$ \\
 & 0.519 & $5.56\times10^{-10}$ & 0.519 & $1.39\times10^{-8}$ \\
 & 0.625 & $1.25\times10^{-6}$ & 0.625 & $2.31\times10^{-5}$ \\[2pt]
Long Period & 0.303 & 0.422 & 0.409 & $0.553$ \\
 & 0.235 & 0.152 & 0.320 & 0.212 \\
 & 0.440 & 0.812 & 0.520 & 0.852 \\[2pt]
Short Period & 0.891 & $<10^{-10}$ & 0.891 & $<10^{-10}$ \\
 & 0.862 & $<10^{-10}$ & 0.862 & $<10^{-10}$ \\
 & 0.906 & $<10^{-10}$ & 0.906 & $<10^{-10}$ \\[2pt]
Low Field & 1.000 & $1.59\times10^{-10}$ & 1.000 & $4.70\times10^{-9}$ \\
 & 1.000 & $<10^{-10}$ & 1.000 & $<10^{-10}$ \\
 & 1.000 & $7.56\times10^{-9}$ & 1.000 & $2.16\times10^{-7}$ \\[2pt]
High Field & 0.242 & 0.0824 & 0.377 & $0.00704$ \\
 & 0.196 & 0.0232 & 0.326 & $9.19\times10^{-4}$ \\
 & 0.286 & 0.267 & 0.440 & 0.065 \\[2pt]
\hline
\end{tabular}

\end{table}

\begin{acknowledgments}

GC and AM are supported by the German \emph{Deut\-sche For\-schungs\-ge\-mein\-schaft, DFG\/}, project number 452934793. LMS acknowledges support by the Alexander von Humboldt Foundation, and by the Brazilian \emph{Conselho Nacional de Desenvolvimento Cient\'ifico e Tecnol\'ogico (CNPq)}, grant number 140794/2021-2. Part of the simulations were performed thanks to the support of the state of Baden-W\"urttemberg through bwHPC and the DFG through grants INST 35/1597-1 FUGG and INST 35/1503-1 FUGG. This work was facilitated and partially supported by the FAPESP/BAYLAT ``High-energy astrophysics in the multi-messenger era'' workshops. We used the \href{https://www.physics.mcgill.ca/~pulsar/magnetar/main.html}{McGill Online Magnetar Catalog} for figure~\ref{fig:ppdot_all_models}.

This work made use of the following software packages: \texttt{astropy} v6.1.7 \citep{astropy:2013,astropy:2018,astropy:2022}, {\sc Jupyter} \citep{2007CSE.....9c..21P,kluyver2016jupyter}, \texttt{matplotlib} v3.9.4 \citep{Hunter:2007}, \texttt{numpy} v2.2.6 \citep{numpy}, \texttt{pandas} v2.3.3 \citep{mckinney-proc-scipy-2010}, \texttt{python} v3.10.13 \citep{python}, \texttt{scipy} v1.15.3 \citep{2020SciPy-NMeth}, {\sc COMPAS} v03.20.02 \citep{riley2022compas}, {\sc GAMERA} commit 4d47530 \citep{gamera2015ICRC...34..917H,gamera2022ascl.soft03007H}, {\sc Gammapy} v2.0.1 \citep{gammapy:2023}, and \texttt{iminuit} v2.32.0 \citep{iminuit,James:1975dr}.

This research has made use of the Astrophysics Data System, funded by NASA under Cooperative Agreement 80NSSC21M00561.

Some of the results in this paper have been derived using \texttt{healpy} v1.19.0 and the HEALPix package\footnote{http://healpix.sourceforge.net} \citep{Zonca2019, 2005ApJ...622..759G}.

Software citation information aggregated using \texttt{\href{https://www.tomwagg.com/software-citation-station/}{The Software Citation Station}} \citep{software-citation-station-paper,software-citation-station-zenodo}.
\end{acknowledgments}

\bibliographystyle{jsty3-author}
\bibliography{biblio}

@PREAMBLE{"\providecommand{\noopsort}[1]{}"}

@ARTICLE{hurley2002,
       author = {{Hurley}, Jarrod R. and {Tout}, Christopher A. and {Pols}, Onno R.},
        title = "{Evolution of binary stars and the effect of tides on binary populations}",
      journal = {\mnras},
         year = 2002,
        month = feb,
       volume = {329},
       number = {4},
        pages = {897-928},
          doi = {10.1046/j.1365-8711.2002.05038.x},
archivePrefix = {arXiv},
       eprint = {astro-ph/0201220},
 primaryClass = {astro-ph},
       adsurl = {https://ui.adsabs.harvard.edu/abs/2002MNRAS.329..897H}
}

@ARTICLE{riley2022compas,
       author = {{\noopsort{Team COMPAS}}{Team COMPAS: Riley, J.} and {Agrawal}, Poojan and {Barrett}, Jim W. and {Boyett}, Kristan N.~K. and {Broekgaarden}, Floor S. and {Chattopadhyay}, Debatri and {Gaebel}, Sebastian M. and {Gittins}, Fabian and {Hirai}, Ryosuke and {Howitt}, George and {Justham}, Stephen and {Khandelwal}, Lokesh and {Kummer}, Floris and {Lau}, Mike Y.~M. and {Mandel}, Ilya and {de Mink}, Selma E. and {Neijssel}, Coenraad and {Riley}, Tim and {van Son}, Lieke and {Stevenson}, Simon and {Vigna-G{\'o}mez}, Alejandro and {Vinciguerra}, Serena and {Wagg}, Tom and {Willcox}, Reinhold},
        title = "{Rapid Stellar and Binary Population Synthesis with COMPAS}",
      journal = {\apjs},
         year = 2022,
        month = feb,
       volume = {258},
       number = {2},
          eid = {34},
        pages = {34},
          doi = {10.3847/1538-4365/ac416c},
       adsurl = {https://ui.adsabs.harvard.edu/abs/2022ApJS..258...34R}
}

@ARTICLE{mandel2025compas,
       author = {{\noopsort{Team COMPAS}}{Team COMPAS: Mandel, I.} and {Riley}, Jeff and {Boesky}, Adam and {Brcek}, Adam and {Hirai}, Ryosuke and {Kapil}, Veome and {Lau}, Mike Y.~M. and {Merritt}, JD and {Rodr{\'\i}guez-Segovia}, Nicol{\'a}s and {Romero-Shaw}, Isobel and {Song}, Yuzhe and {Stevenson}, Simon and {Vajpeyi}, Avi and {van Son}, L.~A.~C. and {Vigna-G{\'o}mez}, Alejandro and {Willcox}, Reinhold},
        title = "{Rapid Stellar and Binary Population Synthesis with COMPAS: Methods Paper II}",
      journal = {\apjs},
         year = 2025,
        month = sep,
       volume = {280},
       number = {1},
          eid = {43},
        pages = {43},
          doi = {10.3847/1538-4365/adf8d0},
archivePrefix = {arXiv},
       eprint = {2506.02316},
 primaryClass = {astro-ph.SR},
       adsurl = {https://ui.adsabs.harvard.edu/abs/2025ApJS..280...43T}
}

@ARTICLE{willcox2021ecnse_stripping,
       author = {{Willcox}, Reinhold and {Mandel}, Ilya and {Thrane}, Eric and {Deller}, Adam and {Stevenson}, Simon and {Vigna-G{\'o}mez}, Alejandro},
        title = "{Constraints on Weak Supernova Kicks from Observed Pulsar Velocities}",
      journal = {\apjl},
         year = 2021,
        month = oct,
       volume = {920},
       number = {2},
          eid = {L37},
        pages = {L37},
          doi = {10.3847/2041-8213/ac2cc8},
archivePrefix = {arXiv},
       eprint = {2107.04251},
 primaryClass = {astro-ph.HE},
       adsurl = {https://ui.adsabs.harvard.edu/abs/2021ApJ...920L..37W}
}

@ARTICLE{mandelmuller2020,
       author = {{Mandel}, Ilya and {M{\"u}ller}, Bernhard},
        title = "{Simple recipes for compact remnant masses and natal kicks}",
      journal = {\mnras},
         year = 2020,
        month = dec,
       volume = {499},
       number = {3},
        pages = {3214-3221},
          doi = {10.1093/mnras/staa3043},
archivePrefix = {arXiv},
       eprint = {2006.08360},
 primaryClass = {astro-ph.HE},
       adsurl = {https://ui.adsabs.harvard.edu/abs/2020MNRAS.499.3214M}
}

@ARTICLE{kroupa2001,
       author = {{Kroupa}, Pavel},
        title = "{On the variation of the initial mass function}",
      journal = {\mnras},
         year = 2001,
        month = apr,
       volume = {322},
       number = {2},
        pages = {231-246},
          doi = {10.1046/j.1365-8711.2001.04022.x},
archivePrefix = {arXiv},
       eprint = {astro-ph/0009005},
 primaryClass = {astro-ph},
       adsurl = {https://ui.adsabs.harvard.edu/abs/2001MNRAS.322..231K}
}

@ARTICLE{hess2018,
       author = {{H.~E.~S.~S. Collaboration} and {Abdalla}, H. and {Abramowski}, A. and {Aharonian}, F. and {Ait Benkhali}, F. and {Akhperjanian}, A.~G. and {Andersson}, T. and {Ang{\"u}ner}, E.~O. and {Arrieta}, M. and {Aubert}, P. and {Backes}, M. and {Balzer}, A. and {Barnard}, M. and {Becherini}, Y. and {Becker Tjus}, J. and {Berge}, D. and {Bernhard}, S. and {Bernl{\"o}hr}, K. and {Blackwell}, R. and {B{\"o}ttcher}, M. and {Boisson}, C. and {Bolmont}, J. and {Bordas}, P. and {Bregeon}, J. and {Brun}, F. and {Brun}, P. and {Bryan}, M. and {Bulik}, T. and {Capasso}, M. and {Carr}, J. and {Carrigan}, S. and {Casanova}, S. and {Cerruti}, M. and {Chakraborty}, N. and {Chalme-Calvet}, R. and {Chaves}, R.~C.~G. and {Chen}, A. and {Chevalier}, J. and {Chr{\'e}tien}, M. and {Colafrancesco}, S. and {Cologna}, G. and {Condon}, B. and {Conrad}, J. and {Couturier}, C. and {Cui}, Y. and {Davids}, I.~D. and {Degrange}, B. and {Deil}, C. and {Devin}, J. and {deWilt}, P. and {Dirson}, L. and {Djannati-Ata{\"\i}}, A. and {Domainko}, W. and {Donath}, A. and {Drury}, L.~O. 'C. and {Dubus}, G. and {Dutson}, K. and {Dyks}, J. and {Edwards}, T. and {Egberts}, K. and {Eger}, P. and {Ernenwein}, J. -P. and {Eschbach}, S. and {Farnier}, C. and {Fegan}, S. and {Fernandes}, M.~V. and {Fiasson}, A. and {Fontaine}, G. and {F{\"o}rster}, A. and {Funk}, S. and {F{\"u}{\ss}ling}, M. and {Gabici}, S. and {Gajdus}, M. and {Gallant}, Y.~A. and {Garrigoux}, T. and {Giavitto}, G. and {Giebels}, B. and {Glicenstein}, J.~F. and {Gottschall}, D. and {Goyal}, A. and {Grondin}, M. -H. and {Hadasch}, D. and {Hahn}, J. and {Haupt}, M. and {Hawkes}, J. and {Heinzelmann}, G. and {Henri}, G. and {Hermann}, G. and {Hervet}, O. and {Hillert}, A. and {Hinton}, J.~A. and {Hofmann}, W. and {Hoischen}, C. and {Holler}, M. and {Horns}, D. and {Ivascenko}, A. and {Jacholkowska}, A. and {Jamrozy}, M. and {Janiak}, M. and {Jankowsky}, D. and {Jankowsky}, F. and {Jingo}, M. and {Jogler}, T. and {Jouvin}, L. and {Jung-Richardt}, I. and {Kastendieck}, M.~A. and {Katarzy{\'n}ski}, K. and {Katz}, U. and {Kerszberg}, D. and {Kh{\'e}lifi}, B. and {Kieffer}, M. and {King}, J. and {Klepser}, S. and {Klochkov}, D. and {Klu{\'z}niak}, W. and {Kolitzus}, D. and {Komin}, Nu. and {Kosack}, K. and {Krakau}, S. and {Kraus}, M. and {Krayzel}, F. and {Kr{\"u}ger}, P.~P. and {Laffon}, H. and {Lamanna}, G. and {Lau}, J. and {Lees}, J. -P. and {Lefaucheur}, J. and {Lefranc}, V. and {Lemi{\`e}re}, A. and {Lemoine-Goumard}, M. and {Lenain}, J. -P. and {Leser}, E. and {Lohse}, T. and {Lorentz}, M. and {Liu}, R. and {L{\'o}pez-Coto}, R. and {Lypova}, I. and {Marandon}, V. and {Marcowith}, A. and {Mariaud}, C. and {Marx}, R. and {Maurin}, G. and {Maxted}, N. and {Mayer}, M. and {Meintjes}, P.~J. and {Meyer}, M. and {Mitchell}, A.~M.~W. and {Moderski}, R. and {Mohamed}, M. and {Mohrmann}, L. and {Mor{\r{a}}}, K. and {Moulin}, E. and {Murach}, T. and {de Naurois}, M. and {Niederwanger}, F. and {Niemiec}, J. and {Oakes}, L. and {O'Brien}, P. and {Odaka}, H. and {{\"O}ttl}, S. and {Ohm}, S. and {de O{\~n}a Wilhelmi}, E. and {Ostrowski}, M. and {Oya}, I. and {Padovani}, M. and {Panter}, M. and {Parsons}, R.~D. and {Paz Arribas}, M. and {Pekeur}, N.~W. and {Pelletier}, G. and {Perennes}, C. and {Petrucci}, P. -O. and {Peyaud}, B. and {Pita}, S. and {Poon}, H. and {Prokhorov}, D. and {Prokoph}, H. and {P{\"u}hlhofer}, G. and {Punch}, M. and {Quirrenbach}, A. and {Raab}, S. and {Reimer}, A. and {Reimer}, O. and {Renaud}, M. and {de los Reyes}, R. and {Rieger}, F. and {Romoli}, C. and {Rosier-Lees}, S. and {Rowell}, G. and {Rudak}, B. and {Rulten}, C.~B. and {Sahakian}, V. and {Salek}, D. and {Sanchez}, D.~A. and {Santangelo}, A. and {Sasaki}, M. and {Schlickeiser}, R. and {Sch{\"u}ssler}, F. and {Schulz}, A. and {Schwanke}, U.},
        title = "{The population of TeV pulsar wind nebulae in the H.E.S.S. Galactic Plane Survey}",
      journal = {\aap},
         year = 2018,
        month = apr,
       volume = {612},
          eid = {A2},
        pages = {A2},
          doi = {10.1051/0004-6361/201629377},
archivePrefix = {arXiv},
       eprint = {1702.08280},
 primaryClass = {astro-ph.HE},
       adsurl = {https://ui.adsabs.harvard.edu/abs/2018A&A...612A...2H}
}

@ARTICLE{2018hgps,
       author = {{H.~E.~S.~S. Collaboration} and {Abdalla}, H. and {Abramowski}, A. and {Aharonian}, F. and {Ait Benkhali}, F. and {Ang{\"u}ner}, E.~O. and {Arakawa}, M. and {Arrieta}, M. and {Aubert}, P. and {Backes}, M. and {Balzer}, A. and {Barnard}, M. and {Becherini}, Y. and {Becker Tjus}, J. and {Berge}, D. and {Bernhard}, S. and {Bernl{\"o}hr}, K. and {Blackwell}, R. and {B{\"o}ttcher}, M. and {Boisson}, C. and {Bolmont}, J. and {Bonnefoy}, S. and {Bordas}, P. and {Bregeon}, J. and {Brun}, F. and {Brun}, P. and {Bryan}, M. and {B{\"u}chele}, M. and {Bulik}, T. and {Capasso}, M. and {Carrigan}, S. and {Caroff}, S. and {Carosi}, A. and {Casanova}, S. and {Cerruti}, M. and {Chakraborty}, N. and {Chaves}, R.~C.~G. and {Chen}, A. and {Chevalier}, J. and {Colafrancesco}, S. and {Condon}, B. and {Conrad}, J. and {Davids}, I.~D. and {Decock}, J. and {Deil}, C. and {Devin}, J. and {deWilt}, P. and {Dirson}, L. and {Djannati-Ata{\"\i}}, A. and {Domainko}, W. and {Donath}, A. and {Drury}, L.~O. 'C. and {Dutson}, K. and {Dyks}, J. and {Edwards}, T. and {Egberts}, K. and {Eger}, P. and {Emery}, G. and {Ernenwein}, J.-P. and {Eschbach}, S. and {Farnier}, C. and {Fegan}, S. and {Fernandes}, M.~V. and {Fiasson}, A. and {Fontaine}, G. and {F{\"o}rster}, A. and {Funk}, S. and {F{\"u}{\ss}ling}, M. and {Gabici}, S. and {Gallant}, Y.~A. and {Garrigoux}, T. and {Gast}, H. and {Gat{\'e}}, F. and {Giavitto}, G. and {Giebels}, B. and {Glawion}, D. and {Glicenstein}, J.~F. and {Gottschall}, D. and {Grondin}, M.-H. and {Hahn}, J. and {Haupt}, M. and {Hawkes}, J. and {Heinzelmann}, G. and {Henri}, G. and {Hermann}, G. and {Hinton}, J.~A. and {Hofmann}, W. and {Hoischen}, C. and {Holch}, T.~L. and {Holler}, M. and {Horns}, D. and {Ivascenko}, A. and {Iwasaki}, H. and {Jacholkowska}, A. and {Jamrozy}, M. and {Jankowsky}, D. and {Jankowsky}, F. and {Jingo}, M. and {Jouvin}, L. and {Jung-Richardt}, I. and {Kastendieck}, M.~A. and {Katarzy{\'n}ski}, K. and {Katsuragawa}, M. and {Katz}, U. and {Kerszberg}, D. and {Khangulyan}, D. and {Kh{\'e}lifi}, B. and {King}, J. and {Klepser}, S. and {Klochkov}, D. and {Klu{\'z}niak}, W. and {Komin}, Nu. and {Kosack}, K. and {Krakau}, S. and {Kraus}, M. and {Kr{\"u}ger}, P.~P. and {Laffon}, H. and {Lamanna}, G. and {Lau}, J. and {Lees}, J.-P. and {Lefaucheur}, J. and {Lemi{\`e}re}, A. and {Lemoine-Goumard}, M. and {Lenain}, J.-P. and {Leser}, E. and {Lohse}, T. and {Lorentz}, M. and {Liu}, R. and {L{\'o}pez-Coto}, R. and {Lypova}, I. and {Marandon}, V. and {Malyshev}, D. and {Marcowith}, A. and {Mariaud}, C. and {Marx}, R. and {Maurin}, G. and {Maxted}, N. and {Mayer}, M. and {Meintjes}, P.~J. and {Meyer}, M. and {Mitchell}, A.~M.~W. and {Moderski}, R. and {Mohamed}, M. and {Mohrmann}, L. and {Mor{\r{a}}}, K. and {Moulin}, E. and {Murach}, T. and {Nakashima}, S. and {de Naurois}, M. and {Ndiyavala}, H. and {Niederwanger}, F. and {Niemiec}, J. and {Oakes}, L. and {O'Brien}, P. and {Odaka}, H. and {Ohm}, S. and {Ostrowski}, M. and {Oya}, I. and {Padovani}, M. and {Panter}, M. and {Parsons}, R.~D. and {Paz Arribas}, M. and {Pekeur}, N.~W. and {Pelletier}, G. and {Perennes}, C. and {Petrucci}, P.-O. and {Peyaud}, B. and {Piel}, Q. and {Pita}, S. and {Poireau}, V. and {Poon}, H. and {Prokhorov}, D. and {Prokoph}, H. and {P{\"u}hlhofer}, G. and {Punch}, M. and {Quirrenbach}, A. and {Raab}, S. and {Rauth}, R. and {Reimer}, A. and {Reimer}, O. and {Renaud}, M. and {de los Reyes}, R. and {Rieger}, F. and {Rinchiuso}, L. and {Romoli}, C. and {Rowell}, G. and {Rudak}, B. and {Rulten}, C.~B. and {Safi-Harb}, S. and {Sahakian}, V. and {Saito}, S. and {Sanchez}, D.~A. and {Santangelo}, A. and {Sasaki}, M. and {Schandri}, M. and {Schlickeiser}, R. and {Sch{\"u}ssler}, F. and {Schulz}, A. and {Schwanke}, U. and {Schwemmer}, S.},
        title = "{The H.E.S.S. Galactic plane survey}",
      journal = {\aap},
         year = 2018,
        month = apr,
       volume = {612},
          eid = {A1},
        pages = {A1},
          doi = {10.1051/0004-6361/201732098},
archivePrefix = {arXiv},
       eprint = {1804.02432},
 primaryClass = {astro-ph.HE},
       adsurl = {https://ui.adsabs.harvard.edu/abs/2018A&A...612A...1H}
}

@ARTICLE{fiori2022,
       author = {{Fiori}, M. and {Olmi}, B. and {Amato}, E. and {Bandiera}, R. and {Bucciantini}, N. and {Zampieri}, L. and {Burtovoi}, A.},
        title = "{Modelling the {\ensuremath{\gamma}}-ray pulsar wind nebulae population in our galaxy}",
      journal = {\mnras},
         year = 2022,
        month = mar,
       volume = {511},
       number = {1},
        pages = {1439-1453},
          doi = {10.1093/mnras/stac019},
archivePrefix = {arXiv},
       eprint = {2201.02221},
 primaryClass = {astro-ph.HE},
       adsurl = {https://ui.adsabs.harvard.edu/abs/2022MNRAS.511.1439F}
}

@ARTICLE{martin2022rare,
       author = {{Martin}, Pierrick and {Marcowith}, Alexandre and {Tibaldo}, Luigi},
        title = "{Are pulsar halos rare?. Modeling the halos around PSRs J0633+1746 and B0656+14 in the light of Fermi-LAT, HAWC, and AMS-02 observations and extrapolating to other nearby pulsars}",
      journal = {\aap},
         year = 2022,
        month = sep,
       volume = {665},
          eid = {A132},
        pages = {A132},
          doi = {10.1051/0004-6361/202243481},
archivePrefix = {arXiv},
       eprint = {2206.11803},
 primaryClass = {astro-ph.HE},
       adsurl = {https://ui.adsabs.harvard.edu/abs/2022A&A...665A.132M}
}

@ARTICLE{martin2022,
       author = {{Martin}, Pierrick and {Tibaldo}, Luigi and {Marcowith}, Alexandre and {Abdollahi}, Soheila},
        title = "{Population synthesis of pulsar wind nebulae and pulsar halos in the Milky Way. Predicted contributions to the very-high-energy sky}",
      journal = {\aap},
         year = 2022,
        month = oct,
       volume = {666},
          eid = {A7},
        pages = {A7},
          doi = {10.1051/0004-6361/202244002},
archivePrefix = {arXiv},
       eprint = {2207.11178},
 primaryClass = {astro-ph.HE},
       adsurl = {https://ui.adsabs.harvard.edu/abs/2022A&A...666A...7M}
}

@ARTICLE{faucher2006,
       author = {{Faucher-Gigu{\`e}re}, Claude-Andr{\'e} and {Kaspi}, Victoria M.},
        title = "{Birth and Evolution of Isolated Radio Pulsars}",
      journal = {\apj},
         year = 2006,
        month = may,
       volume = {643},
       number = {1},
        pages = {332-355},
          doi = {10.1086/501516},
archivePrefix = {arXiv},
       eprint = {astro-ph/0512585},
 primaryClass = {astro-ph},
       adsurl = {https://ui.adsabs.harvard.edu/abs/2006ApJ...643..332F}
}

@ARTICLE{2020ApJ...905...76A,
       author = {{Albert}, A. and {Alfaro}, R. and {Alvarez}, C. and {Camacho}, J.~R. Angeles and {Arteaga-Vel{\'a}zquez}, J.~C. and {Arunbabu}, K.~P. and {Avila Rojas}, D. and {Ayala Solares}, H.~A. and {Baghmanyan}, V. and {Belmont-Moreno}, E. and {BenZvi}, S.~Y. and {Brisbois}, C. and {Caballero-Mora}, K.~S. and {Capistr{\'a}n}, T. and {Carrami{\~n}ana}, A. and {Casanova}, S. and {Cotti}, U. and {Couti{\~n}o de Le{\'o}n}, S. and {De la Fuente}, E. and {Diaz Hernandez}, R. and {Diaz-Cruz}, L. and {Dingus}, B.~L. and {DuVernois}, M.~A. and {Durocher}, M. and {D{\'\i}az-V{\'e}lez}, J.~C. and {Ellsworth}, R.~W. and {Engel}, K. and {Espinoza}, C. and {Fan}, K.~L. and {Fang}, K. and {Alonso}, M. Fern{\'a}ndez and {Fleischhack}, H. and {Fraija}, N. and {Galv{\'a}n-G{\'a}mez}, A. and {Garcia}, D. and {Garc{\'\i}a-Gonz{\'a}lez}, J.~A. and {Garfias}, F. and {Giacinti}, G. and {Gonz{\'a}lez}, M.~M. and {Goodman}, J.~A. and {Harding}, J.~P. and {Hernandez}, S. and {Hinton}, J. and {Hona}, B. and {Huang}, D. and {Hueyotl-Zahuantitla}, F. and {H{\"u}ntemeyer}, P. and {Iriarte}, A. and {Jardin-Blicq}, A. and {Joshi}, V. and {Kieda}, D. and {Lara}, A. and {Lee}, W.~H. and {Le{\'o}n Vargas}, H. and {Linnemann}, J.~T. and {Longinotti}, A.~L. and {Luis-Raya}, G. and {Lundeen}, J. and {L{\'o}pez-Coto}, R. and {Malone}, K. and {Marandon}, V. and {Martinez}, O. and {Martinez-Castellanos}, I. and {Mart{\'\i}nez-Castro}, J. and {Matthews}, J.~A. and {Miranda-Romagnoli}, P. and {Morales-Soto}, J.~A. and {Moreno}, E. and {Mostaf{\'a}}, M. and {Nayerhoda}, A. and {Nellen}, L. and {Newbold}, M. and {Nisa}, M.~U. and {Noriega-Papaqui}, R. and {Olivera-Nieto}, L. and {Omodei}, N. and {Peisker}, A. and {P{\'e}rez Araujo}, Y. and {P{\'e}rez-P{\'e}rez}, E.~G. and {Ren}, Z. and {Rho}, C.~D. and {Rivi{\`e}re}, C. and {Rosa-Gonz{\'a}lez}, D. and {Ruiz-Velasco}, E. and {Salazar}, H. and {Salesa Greus}, F. and {Sandoval}, A. and {Schneider}, M. and {Schoorlemmer}, H. and {Serna}, F. and {Sinnis}, G. and {Smith}, A.~J. and {Springer}, R.~W. and {Surajbali}, P. and {Tollefson}, K. and {Torres}, I. and {Torres-Escobedo}, R. and {Ukwatta}, T.~N. and {Ure{\~n}a-Mena}, F. and {Weisgarber}, T. and {Werner}, F. and {Willox}, E. and {Zepeda}, A. and {Zhou}, H. and {de Le{\'o}n}, C. and {{\'A}lvarez}, J.~D. and {HAWC Collaboration}},
        title = "{3HWC: The Third HAWC Catalog of Very-high-energy Gamma-Ray Sources}",
      journal = {\apj},
         year = 2020,
        month = dec,
       volume = {905},
       number = {1},
          eid = {76},
        pages = {76},
          doi = {10.3847/1538-4357/abc2d8},
archivePrefix = {arXiv},
       eprint = {2007.08582},
 primaryClass = {astro-ph.HE},
       adsurl = {https://ui.adsabs.harvard.edu/abs/2020ApJ...905...76A}
}

@ARTICLE{abeysekara0218,
       author = {{Abeysekara}, A.~U. and {Albert}, A. and {Alfaro}, R. and {Alvarez}, C. and {{\'A}lvarez}, J.~D. and {Arceo}, R. and {Arteaga-Vel{\'a}zquez}, J.~C. and {Avila Rojas}, D. and {Ayala Solares}, H.~A. and {Barber}, A.~S. and {Bautista-Elivar}, N. and {Becerril}, A. and {Belmont-Moreno}, E. and {BenZvi}, S.~Y. and {Berley}, D. and {Bernal}, A. and {Braun}, J. and {Brisbois}, C. and {Caballero-Mora}, K.~S. and {Capistr{\'a}n}, T. and {Carrami{\~n}ana}, A. and {Casanova}, S. and {Castillo}, M. and {Cotti}, U. and {Cotzomi}, J. and {Couti{\~n}o de Le{\'o}n}, S. and {De Le{\'o}n}, C. and {De la Fuente}, E. and {Dingus}, B.~L. and {DuVernois}, M.~A. and {D{\'\i}az-V{\'e}lez}, J.~C. and {Ellsworth}, R.~W. and {Engel}, K. and {Enr{\'\i}quez-Rivera}, O. and {Fiorino}, D.~W. and {Fraija}, N. and {Garc{\'\i}a-Gonz{\'a}lez}, J.~A. and {Garfias}, F. and {Gerhardt}, M. and {Gonz{\'a}lez Mu{\~n}oz}, A. and {Gonz{\'a}lez}, M.~M. and {Goodman}, J.~A. and {Hampel-Arias}, Z. and {Harding}, J.~P. and {Hern{\'a}ndez}, S. and {Hern{\'a}ndez-Almada}, A. and {Hinton}, J. and {Hona}, B. and {Hui}, C.~M. and {H{\"u}ntemeyer}, P. and {Iriarte}, A. and {Jardin-Blicq}, A. and {Joshi}, V. and {Kaufmann}, S. and {Kieda}, D. and {Lara}, A. and {Lauer}, R.~J. and {Lee}, W.~H. and {Lennarz}, D. and {Vargas}, H. Le{\'o}n and {Linnemann}, J.~T. and {Longinotti}, A.~L. and {Luis Raya}, G. and {Luna-Garc{\'\i}a}, R. and {L{\'o}pez-Coto}, R. and {Malone}, K. and {Marinelli}, S.~S. and {Martinez}, O. and {Martinez-Castellanos}, I. and {Mart{\'\i}nez-Castro}, J. and {Mart{\'\i}nez-Huerta}, H. and {Matthews}, J.~A. and {Miranda-Romagnoli}, P. and {Moreno}, E. and {Mostaf{\'a}}, M. and {Nellen}, L. and {Newbold}, M. and {Nisa}, M.~U. and {Noriega-Papaqui}, R. and {Pelayo}, R. and {Pretz}, J. and {P{\'e}rez-P{\'e}rez}, E.~G. and {Ren}, Z. and {Rho}, C.~D. and {Rivi{\`e}re}, C. and {Rosa-Gonz{\'a}lez}, D. and {Rosenberg}, M. and {Ruiz-Velasco}, E. and {Salazar}, H. and {Salesa Greus}, F. and {Sandoval}, A. and {Schneider}, M. and {Schoorlemmer}, H. and {Sinnis}, G. and {Smith}, A.~J. and {Springer}, R.~W. and {Surajbali}, P. and {Taboada}, I. and {Tibolla}, O. and {Tollefson}, K. and {Torres}, I. and {Ukwatta}, T.~N. and {Vianello}, G. and {Weisgarber}, T. and {Westerhoff}, S. and {Wisher}, I.~G. and {Wood}, J. and {Yapici}, T. and {Yodh}, G. and {Younk}, P.~W. and {Zepeda}, A. and {Zhou}, H. and {Guo}, F. and {Hahn}, J. and {Li}, H. and {Zhang}, H.},
        title = "{Extended gamma-ray sources around pulsars constrain the origin of the positron flux at Earth}",
      journal = {Science},
         year = 2017,
        month = nov,
       volume = {358},
       number = {6365},
        pages = {911-914},
          doi = {10.1126/science.aan4880},
archivePrefix = {arXiv},
       eprint = {1711.06223},
 primaryClass = {astro-ph.HE},
       adsurl = {https://ui.adsabs.harvard.edu/abs/2017Sci...358..911A}
}

@misc{swgocollaboration2025scienceprospectssouthernwidefield,
      title={Science Prospects for the Southern Wide-field Gamma-ray Observatory: {SWGO}}, 
      author={{SWGO Collaboration} and P. Abreu and R. Alfaro and A. Alfonso and M. Andrade and E. O. Ang{\"u}ner and E. A. Anita-Rangel and O. Aquines-Guti{\'e}rrez and C. Arcaro and R. Arceo and J. C. Arteaga-Vel{\'a}zquez and P. Assis and H. A. Ayala Solares and A. Bakalova and E. M. Bandeira and P. Bangale and U. Barres de Almeida and P. Batista and I. Batkovi{\'c} and J. Bazo and E. Belmont and J. Bennemann and S. Y. BenZvi and A. Bernal and W. Bian and C. Bigongiari and E. Bottacini and R. Branada and P. Brogueira and A. M. Brown and T. Bulik and K. S. Caballero-Mora and P. Camarri and W. Cao and Z. Cao and Z. Cao and T. Capistr{\'a}n and M. Cardillo and C. Casentini and C. Castromonte and P. M. Chadwick and J. Chanam{\'e} and J. Chang and S. Chen and A. Chiavassa and L. Chytka and R. Colalillo and R. Concei{\c{c}}{\~a}o and G. Consolati and R. Cordero and P. J. Costa and R. Covarelli and X. Cui and X. Cui and A. De Angelis and E. de Gouveia Dal Pino and R. de Menezes and P. Desiati and N. Di Lalla and F. Di Pierro and G. Di Sciascio and J. C. D{\'\i}az V{\'e}lez and C. Dib and B. Dingus and J. Djuvsland and C. Dobrigkeit and L. M. Domingues Mendes and T. Dorigo and M. Doro and A. C. dos Reis and M. Du Vernois and D. Elsaesser and K. Engel and T. Ergin and M. Errando and K. Fang and A. Fazzi and C. Feng and M. Feroci and C. N. Ferreira and N. Fraija and S. Fraija and A. Franceschini and G. F. Franco and S. Funk and R. Galleguillos and B. Gao and C. Gao and A. M. Garcia Reyes and S. Garcia and F. Garfias and G. Giacinti and L. Gibilisco and B. Giovanni and J. Glombitza and H. Goksu and G. Gong and B. S. Gonz{\'a}lez and M. M. Gonz{\'a}lez and J. Goodman and V. M. Grieco and M. Gu and F. Guarino and G. P. Guedes and J. Gyeong and F. Haist and G. Han and P. Hansen and J. P. Harding and S. Hernandez Cadena and I. Herzog and J. Hinton and W. Hofmann and C. Hou and Hou C. and K. Hu and D. Huang and P. Huentemeyer and A. Iriarte and J. Isakovi{\'c} and A. Jardin-Blicq and L. I. Junoy and J. Jury{\v{s}}ek and S. Kaci and B. Khelifi and D. Kieda and F. La Monaca and G. La Mura and R. G. Lang and J. S. Lapington and R. Laspiur and L. Lavitola and J. Lee and F. Leitl and M. Lemoine-Goumard and L. Lessio and T. Lewis and C. Li and J. Li and K. Li and T. Li and B. Liberti and S. Lin and R. A. Lineros and D. Liu and J. Liu and R. Liu and F. Longo and Y. Luo and J. Lv and E. Macerata and G. Magugliani and K. Malone and A. Mancilla and D. Mandat and M. Manganaro and M. Mariani and A. Mariazzi and M. Mariotti and T. Marrodan and H. Mart{\'\i}nez-Huerta and I. Martins and S. Medina and D. Melo and L. F. Mendes and E. Meza and R. Micali and D. Miceli and S. Miozzi and L. S. Miranda and P. E. Mir{\'o}n Enriquez and A. Mitchell and A. Molinario and A. Montero and O. G. Morales-Olivares and A. Morselli and E. Mossini and M. Mostaf{\'a} and F. Muleri and F. Nardi and A. P. Nayak and A. Negro and L. Nellen and M. Nisa and V. Novotny and L. Olivera-Nieto and N. Omodei and E. Orlando and S. Ortolani and M. Osorio-Archila and T. Ota and L. Otiniano and Z. Ou and A. Paoloni and I. M. Pepe and R. Perca and M. Peresano and Y. P{\'e}rez Araujo and T. Petrosillo-Lago and G. Piano and D. Piccolo and A. Pichel and M. Pimenta and M. Pirke and A. Porcelli and T. Porter and E. Prandini and A. Pratts and R. Pretsch and A. Qi and J. Qin and S. Rain{\`o} and L. Recabarren and M. Regeard and A. Reisenegger and Q. Remy and H. X. Ren and F. Rescic and B. Reville and M. Reyes and C. D. Rho and M. Riquelme and J. I. Rivadeneira and G. Rodriguez Fernandez and B. Rossi and A. C. Rovero and A. Ruina and E. Ruiz-Velasco and G. Salazar and C. Salotto and F. Sanchez and A. Sandoval and F. Sansone and M. Santander and R. Santonico and G. L. P. Santos and A. Santos-Guevara and D. Sartirana and M. Schneider and M. Schneider and H. Schoorlemmer and F. G. Schr{\"o}der and F. Schussler and H. Schutte and J. Serna-Franco and M. Shoaib and A. Smith and A. J. Smith and Y. Son and O. Soto and S. T. Spencer and R. W. Springer and J. Stewart and L. A. Stuani and H. Sun and M. Tambone and R. Tang and Z. Tang and S. Tapia and M. Tavani and R. Terrier and T. Terzi{\'c} and K. Tollefson and B. Tom{\'e} and I. Torres and R. Torres-Escobedo and G. C. Trinchero and R. Turner and P. Ulloa and L. Valore and C. van Eldik and J. Vega and I. D. Vergara Quispe and A. Viana and J. V{\'\i}cha and C. F. Vigorito and V. Vittorini and B. Wang and L. Wang and X. Wang and X. Wang and X. Wang and Z. Wang and Z. Wang and M. Waqas and I. J. Watson and F. Werner and R. White and C. Wiebusch and F. Wohlleben and S. Xi and G. Xiao and H. Xiao and H. Xiao and L. Yang and R. Yang and Z. Yang and Z. Yang and R. Yanyachi and Z. Yao and D. Zavrtanik and H. Zhang and H. Zhang and J. Zhang and J. Zhang and S. Zhang and S. Zhang and X. Zhang and Y. Zhang and Y. Zhang and Y. Zhang and J. Zhao and L. Zhao and H. Zhou and C. Zhu and H. Zhu and H. Zhu and P. Zhu and X. Zuo and P. Zyla},
      year={2025},
      eprint={2506.01786},
      archivePrefix={arXiv},
      primaryClass={astro-ph.HE},
      url={https://arxiv.org/abs/2506.01786}, 
}

@ARTICLE{1979ApJ...228..939C,
       author = {{Cash}, W.},
        title = {Parameter estimation in astronomy through application of the likelihood ratio},
      journal = {The Astrophysical Journal},
         year = 1979,
        month = mar,
       volume = {228},
        pages = {939--947},
          doi = {10.1086/156922},
       adsurl = {https://ui.adsabs.harvard.edu/abs/1979ApJ...228..939C}
}

@ARTICLE{2020A&A...636A.113Giacinti,
       author = {{Giacinti}, G. and {Mitchell}, A.~M.~W. and {L{\'o}pez-Coto}, R. and {Joshi}, V. and {Parsons}, R.~D. and {Hinton}, J.~A.},
        title = "{Halo fraction in TeV-bright pulsar wind nebulae}",
      journal = {\aap},
         year = 2020,
        month = apr,
       volume = {636},
          eid = {A113},
        pages = {A113},
          doi = {10.1051/0004-6361/201936505},
archivePrefix = {arXiv},
       eprint = {1907.12121},
 primaryClass = {astro-ph.HE},
       adsurl = {https://ui.adsabs.harvard.edu/abs/2020A&A...636A.113G}
}

@ARTICLE{2017PhRvD..96j3016Linden,
       author = {{Linden}, Tim and {Auchettl}, Katie and {Bramante}, Joseph and {Cholis}, Ilias and {Fang}, Ke and {Hooper}, Dan and {Karwal}, Tanvi and {Li}, Shirley Weishi},
        title = "{Using HAWC to discover invisible pulsars}",
      journal = {\prd},
         year = 2017,
        month = nov,
       volume = {96},
       number = {10},
          eid = {103016},
        pages = {103016},
          doi = {10.1103/PhysRevD.96.103016},
archivePrefix = {arXiv},
       eprint = {1703.09704},
 primaryClass = {astro-ph.HE},
       adsurl = {https://ui.adsabs.harvard.edu/abs/2017PhRvD..96j3016L}
}

@ARTICLE{halo2017riviere,
       author = {{Riviere}, Colas and {Fleischhack}, Henrike and {Sandoval}, Andres},
        title = "{HAWC detection of TeV emission near PSR B0540+23}",
      journal = {The Astronomer's Telegram},
         year = 2017,
        month = nov,
       volume = {10941},
        pages = {1},
          url = {https://www.astronomerstelegram.org/?read=10941},
       adsurl = {https://ui.adsabs.harvard.edu/abs/2017ATel10941....1R}
}

@ARTICLE{halo2018brisbois,
       author = {{Brisbois}, Chad and {Riviere}, Colas and {Fleischhack}, Henrike and {Smith}, Andrew},
        title = "{HAWC detection of TeV source HAWC J0635+070}",
      journal = {The Astronomer's Telegram},
         year = 2018,
        month = sep,
       volume = {12013},
        pages = {1},
          url = {https://www.astronomerstelegram.org/?read=12013},
       adsurl = {https://ui.adsabs.harvard.edu/abs/2018ATel12013....1B}
}

@ARTICLE{halo2023albert,
       author = {{Albert}, A. and {Alfaro}, R. and {Arteaga-Vel{\'a}zquez}, J.~C. and {Ayala Solares}, H.~A. and {Belmont-Moreno}, E. and {Capistr{\'a}n}, T. and {Carrami{\~n}ana}, A. and {Casanova}, S. and {Cotzomi}, J. and {Couti{\~n}o De Le{\'o}n}, S. and {De la Fuente}, E. and {de Le{\'o}n}, C. and {Diaz Hernandez}, R. and {DuVernois}, M.~A. and {D{\'\i}az-V{\'e}lez}, J.~C. and {Espinoza}, C. and {Fan}, K.~L. and {Fraija}, N. and {Fang}, K. and {Garc{\'\i}a-Gonz{\'a}lez}, J.~A. and {Garfias}, F. and {Jardin-Blicq}, A. and {Gonz{\'a}lez}, M.~M. and {Goodman}, J.~A. and {Harding}, J.~P. and {Hernandez}, S. and {Huang}, D. and {Hueyotl-Zahuantitla}, F. and {H{\"u}ntemeyer}, P. and {Iriarte}, A. and {Joshi}, V. and {Lara}, A. and {Lee}, J. and {Le{\'o}n Vargas}, H. and {Linnemann}, J.~T. and {Longinotti}, A.~L. and {Luis-Raya}, G. and {Malone}, K. and {Martinez}, O. and {Mart{\'\i}nez-Castro}, J. and {Matthews}, J.~A. and {Morales-Soto}, J.~A. and {Moreno}, E. and {Mostaf{\'a}}, M. and {Nayerhoda}, A. and {Nellen}, L. and {Newbold}, M. and {Nisa}, M.~U. and {P{\'e}rez Araujo}, Y. and {Son}, Y. and {P{\'e}rez-P{\'e}rez}, E.~G. and {Rho}, C.~D. and {Rosa-Gonz{\'a}lez}, D. and {Sandoval}, A. and {Schneider}, M. and {Serna-Franco}, J. and {Smith}, A.~J. and {Springer}, R.~W. and {Tollefson}, K. and {Torres}, I. and {Torres-Escobedo}, R. and {Wang}, X. and {Whitaker}, K. and {Willox}, E. and {Zhou}, H. and {HAWC Collaboration}},
        title = "{HAWC Detection of a TeV Halo Candidate Surrounding a Radio-quiet Pulsar}",
      journal = {\apjl},
         year = 2023,
        month = feb,
       volume = {944},
       number = {2},
          eid = {L29},
        pages = {L29},
          doi = {10.3847/2041-8213/acb5ee},
archivePrefix = {arXiv},
       eprint = {2301.04646},
 primaryClass = {astro-ph.HE},
       adsurl = {https://ui.adsabs.harvard.edu/abs/2023ApJ...944L..29A}
}

@inproceedings{2025wach1055,
       author = {{Wach}, Tina and {Mitchell}, Alison M.~W.},
        title = "{TeV Emission from PSR B1055-52 with HESS: Evidence for a Pulsar Halo}",
    booktitle = {PoS(ICRC2025)},
    pages = {874},
    doi = {10.22323/1.501.0874},
      eprint = {2510.02802},
    year = 2025
}

@ARTICLE{wach2026cat,
       author = {{Wach}, Tina and {Linden}, Tim and {Mitchell}, Alison M.~W. and {Spencer}, Samuel T.},
        title = "{A catalogue of TeV pulsar environments}",
      journal = {\aap},
         year = 2026,
        month = aug,
       volume = {712},
          eid = {A60},
        pages = {A60},
          doi = {10.1051/0004-6361/202659403},
archivePrefix = {arXiv},
       eprint = {2606.17690},
 primaryClass = {astro-ph.HE},
       adsurl = {https://scixplorer.org/abs/2026A&A...712A..60W}
}

@ARTICLE{lhaaso2021aharonianJ0621,
       author = {{Aharonian}, F. and {An}, Q. and {Axikegu} and {Bai}, L.~X. and {Bai}, Y.~X. and {Bao}, Y.~W. and {Bastieri}, D. and {Bi}, X.~J. and {Bi}, Y.~J. and {Cai}, H. and {Cai}, J.~T. and {Cao}, Z. and {Cao}, Z. and {Chang}, J. and {Chang}, J.~F. and {Chang}, X.~C. and {Chen}, B.~M. and {Chen}, J. and {Chen}, L. and {Chen}, L. and {Chen}, L. and {Chen}, M.~J. and {Chen}, M.~L. and {Chen}, Q.~H. and {Chen}, S.~H. and {Chen}, S.~Z. and {Chen}, T.~L. and {Chen}, X.~L. and {Chen}, Y. and {Cheng}, N. and {Cheng}, Y.~D. and {Cui}, S.~W. and {Cui}, X.~H. and {Cui}, Y.~D. and {Dai}, B.~Z. and {Dai}, H.~L. and {Dai}, Z.~G. and {Danzengluobu} and {Della Volpe}, D. and {D'Ettorre Piazzoli}, B. and {Dong}, X.~J. and {Fan}, J.~H. and {Fan}, Y.~Z. and {Fan}, Z.~X. and {Fang}, J. and {Fang}, K. and {Feng}, C.~F. and {Feng}, L. and {Feng}, S.~H. and {Feng}, Y.~L. and {Gao}, B. and {Gao}, C.~D. and {Gao}, Q. and {Gao}, W. and {Ge}, M.~M. and {Geng}, L.~S. and {Gong}, G.~H. and {Gou}, Q.~B. and {Gu}, M.~H. and {Guo}, J.~G. and {Guo}, X.~L. and {Guo}, Y.~Q. and {Guo}, Y.~Y. and {Han}, Y.~A. and {He}, H.~H. and {He}, H.~N. and {He}, J.~C. and {He}, S.~L. and {He}, X.~B. and {He}, Y. and {Heller}, M. and {Hor}, Y.~K. and {Hou}, C. and {Hou}, X. and {Hu}, H.~B. and {Hu}, S. and {Hu}, S.~C. and {Hu}, X.~J. and {Huang}, D.~H. and {Huang}, Q.~L. and {Huang}, W.~H. and {Huang}, X.~T. and {Huang}, Z.~C. and {Ji}, F. and {Ji}, X.~L. and {Jia}, H.~Y. and {Jiang}, K. and {Jiang}, Z.~J. and {Jin}, C. and {Kuleshov}, D. and {Levochkin}, K. and {Li}, B.~B. and {Li}, C. and {Li}, C. and {Li}, F. and {Li}, H.~B. and {Li}, H.~C. and {Li}, H.~Y. and {Li}, J. and {Li}, K. and {Li}, W.~L. and {Li}, X. and {Li}, X. and {Li}, X.~R. and {Li}, Y. and {Li}, Y.~Z. and {Li}, Z. and {Li}, Z. and {Liang}, E.~W. and {Liang}, Y.~F. and {Lin}, S.~J. and {Liu}, B. and {Liu}, C. and {Liu}, D. and {Liu}, H. and {Liu}, H.~D. and {Liu}, J. and {Liu}, J.~L. and {Liu}, J.~S. and {Liu}, J.~Y. and {Liu}, M.~Y. and {Liu}, R.~Y. and {Liu}, S.~M. and {Liu}, W. and {Liu}, Y.~N. and {Liu}, Z.~X. and {Long}, W.~J. and {Lu}, R. and {Lv}, H.~K. and {Ma}, B.~Q. and {Ma}, L.~L. and {Ma}, X.~H. and {Mao}, J.~R. and {Masood}, A. and {Mitthumsiri}, W. and {Montaruli}, T. and {Nan}, Y.~C. and {Pang}, B.~Y. and {Pattarakijwanich}, P. and {Pei}, Z.~Y. and {Qi}, M.~Y. and {Ruffolo}, D. and {Rulev}, V. and {S{\'a}iz}, A. and {Shao}, L. and {Shchegolev}, O. and {Sheng}, X.~D. and {Shi}, J.~R. and {Song}, H.~C. and {Stenkin}, Yu. V. and {Stepanov}, V. and {Sun}, Q.~N. and {Sun}, X.~N. and {Sun}, Z.~B. and {Tam}, P.~H.~T. and {Tang}, Z.~B. and {Tian}, W.~W. and {Wang}, B.~D. and {Wang}, C. and {Wang}, H. and {Wang}, H.~G. and {Wang}, J.~C. and {Wang}, J.~S. and {Wang}, L.~P. and {Wang}, L.~Y. and {Wang}, R.~N. and {Wang}, W. and {Wang}, W. and {Wang}, X.~G. and {Wang}, X.~J. and {Wang}, X.~Y. and {Wang}, Y.~D. and {Wang}, Y.~J. and {Wang}, Y.~P. and {Wang}, Z. and {Wang}, Z. and {Wang}, Z.~H. and {Wang}, Z.~X. and {Wei}, D.~M. and {Wei}, J.~J. and {Wei}, Y.~J. and {Wen}, T. and {Wu}, C.~Y. and {Wu}, H.~R. and {Wu}, S. and {Wu}, W.~X. and {Wu}, X.~F. and {Xi}, S.~Q. and {Xia}, J. and {Xia}, J.~J. and {Xiang}, G.~M. and {Xiao}, G. and {Xiao}, H.~B. and {Xin}, G.~G. and {Xin}, Y.~L. and {Xing}, Y. and {Xu}, D.~L. and {Xu}, R.~X. and {Xue}, L. and {Yan}, D.~H. and {Yang}, C.~W.},
        title = "{Extended Very-High-Energy Gamma-Ray Emission Surrounding PSR J 0622 +3749 Observed by LHAASO-KM2A}",
      journal = {\prl},
         year = 2021,
        month = jun,
       volume = {126},
       number = {24},
          eid = {241103},
        pages = {241103},
          doi = {10.1103/PhysRevLett.126.241103},
archivePrefix = {arXiv},
       eprint = {2106.09396},
 primaryClass = {astro-ph.HE},
       adsurl = {https://ui.adsabs.harvard.edu/abs/2021PhRvL.126x1103A}
}

@ARTICLE{vela2019fang,
       author = {{Fang}, Kun and {Bi}, Xiao-Jun and {Yin}, Peng-Fei},
        title = "{Possible origin of the slow-diffusion region around Geminga}",
      journal = {\mnras},
         year = 2019,
        month = sep,
       volume = {488},
       number = {3},
        pages = {4074-4080},
          doi = {10.1093/mnras/stz1974},
archivePrefix = {arXiv},
       eprint = {1903.06421},
 primaryClass = {astro-ph.HE},
       adsurl = {https://ui.adsabs.harvard.edu/abs/2019MNRAS.488.4074F}
}

@ARTICLE{asplund2009sun,
       author = {{Asplund}, Martin and {Grevesse}, Nicolas and {Sauval}, A. Jacques and {Scott}, Pat},
        title = "{The Chemical Composition of the Sun}",
      journal = {\araa},
         year = 2009,
        month = sep,
       volume = {47},
       number = {1},
        pages = {481-522},
          doi = {10.1146/annurev.astro.46.060407.145222},
archivePrefix = {arXiv},
       eprint = {0909.0948},
 primaryClass = {astro-ph.SR},
       adsurl = {https://ui.adsabs.harvard.edu/abs/2009ARA&A..47..481A}
}

@ARTICLE{licquia_newman2015_galmass,
       author = {{Licquia}, Timothy C. and {Newman}, Jeffrey A.},
        title = "{Improved Estimates of the Milky Way's Stellar Mass and Star Formation Rate from Hierarchical Bayesian Meta-Analysis}",
      journal = {\apj},
         year = 2015,
        month = jun,
       volume = {806},
       number = {1},
          eid = {96},
        pages = {96},
          doi = {10.1088/0004-637X/806/1/96},
archivePrefix = {arXiv},
       eprint = {1407.1078},
 primaryClass = {astro-ph.GA},
       adsurl = {https://ui.adsabs.harvard.edu/abs/2015ApJ...806...96L}
}

@misc{gammapy201software,
  author       = {{Gammapy team}},
  title        = {{Gammapy}: Python toolbox for gamma-ray astronomy},
  year         = {2025},
  month        = dec,
  howpublished = {Software, version 2.0.1},
  doi          = {10.5281/zenodo.4701488},
  url          = {https://github.com/gammapy/gammapy/releases/tag/v2.0.1},
  note         = {Released 16 December 2025. Zenodo concept DOI covering all versions}
}

@ARTICLE{manchester2005atnf,
  author = {{Manchester}, R. N. and {Hobbs}, G. B. and {Teoh}, A. and {Hobbs}, M.},
  title = {The Australia Telescope National Facility Pulsar Catalogue},
  journal = {The Astronomical Journal},
  year = {2005},
  volume = {129},
  pages = {1993--2006},
  doi = {10.1086/428488},
  archivePrefix = {arXiv},
  eprint = {astro-ph/0412641}
}

@ARTICLE{olausen2014magnetars,
  author = {{Olausen}, S. A. and {Kaspi}, V. M.},
  title = {The {McGill} Magnetar Catalog},
  journal = {The Astrophysical Journal Supplement Series},
  year = {2014},
  volume = {212},
  number = {1},
  pages = {6},
  doi = {10.1088/0067-0049/212/1/6}
}

@ARTICLE{smith2023pulsars,
  author = {{Smith}, David A. and others},
  title = {The Third {Fermi} Large Area Telescope Catalog of Gamma-ray Pulsars},
  journal = {The Astrophysical Journal},
  year = {2023},
  volume = {958},
  number = {2},
  pages = {191},
  doi = {10.3847/1538-4357/acee67},
  archivePrefix = {arXiv},
  eprint = {2307.11132}
}

@ARTICLE{fixsen2009cmb,
  author = {{Fixsen}, D. J.},
  title = {The Temperature of the Cosmic Microwave Background},
  journal = {The Astrophysical Journal},
  year = {2009},
  volume = {707},
  pages = {916--920},
  doi = {10.1088/0004-637X/707/2/916}
}

@article{dimitrova2026kuiper,
  author = {Dimitrova, D. S. and Jia, Y. and Kaishev, V. K.},
  title = {Efficient exact calculation of {p}-values of the two-sample {Kolmogorov--Smirnov} and {Kuiper} tests},
  journal = {Journal of Statistical Computation and Simulation},
  year = {2026},
  pages = {1--19},
  doi = {10.1080/00949655.2026.2721410}
}

@article{hawc_primary_detector,
  author = {Abeysekara, A. U. and Albert, A. and Alfaro, R. and others},
  title = {The {High-Altitude Water Cherenkov (HAWC)} Observatory in {M{\'e}xico}: The Primary Detector},
  journal = {Nucl. Instrum. Meth. A},
  year = {2023},
  volume = {1052},
  pages = {168253},
  doi = {10.1016/j.nima.2023.168253}
}

@article{hess_j1809_components,
  author = {{H.E.S.S. Collaboration}},
  title = {{HESS J1809$-$193}: A halo of escaped electrons around a pulsar wind nebula?},
  journal = {\aap},
  year = {2023},
  volume = {672},
  pages = {A103},
  doi = {10.1051/0004-6361/202245459}
}

@BOOK{aharonian2004vhec.book.....A,
       author = {{Aharonian}, Felix A.},
        title = "{Very high energy cosmic gamma radiation : a crucial window on the extreme Universe}",
    publisher = {World Scientific},
      address = {Singapore},
         year = 2004,
         isbn = {978-981-02-4573-3},
          doi = {10.1142/4657},
       adsurl = {https://scixplorer.org/abs/2004vhec.book.....A}
}

@ARTICLE{aharonian2013SAAS...40....1A,
       author = {{Aharonian}, Felix},
        title = "{Gamma Rays at Very High Energies}",
      journal = {Saas-Fee Advanced Course},
         year = 2013,
        month = jan,
       volume = {40},
        pages = {1},
          doi = {10.1007/978-3-642-36134-0_1},
       adsurl = {https://scixplorer.org/abs/2013SAAS...40....1A}
}

@misc{shimasue2026constrainingpulsarbeamingfraction,
      title={Constraining the Pulsar Beaming Fraction with TeV-Selected Galactic Pulsar Wind Nebulae and unidentified TeV Sources}, 
      author={Takumi Shimasue and Shota Kisaka and Aya Bamba and Shinpei Shibata},
      year={2026},
      eprint={2604.16187},
      archivePrefix={arXiv},
      primaryClass={astro-ph.HE},
      url={https://arxiv.org/abs/2604.16187}, 
}

@ARTICLE{kramer2006wind,
       author = {{Kramer}, M. and {Lyne}, A.~G. and {O'Brien}, J.~T. and {Jordan}, C.~A. and {Lorimer}, D.~R.},
        title = "{A Periodically Active Pulsar Giving Insight into Magnetospheric Physics}",
      journal = {Science},
         year = 2006,
        month = apr,
       volume = {312},
       number = {5773},
        pages = {549-551},
          doi = {10.1126/science.1124060},
archivePrefix = {arXiv},
       eprint = {astro-ph/0604605},
 primaryClass = {astro-ph},
       adsurl = {https://scixplorer.org/abs/2006Sci...312..549K}
}

@ARTICLE{ge2019wind,
       author = {{Ge}, M.~Y. and {Lu}, F.~J. and {Yan}, L.~L. and {Weng}, S.~S. and {Zhang}, S.~N. and {Wang}, Q.~D. and {Wang}, L.~J. and {Li}, Z.~J. and {Zhang}, W.},
        title = "{The brightening of the pulsar wind nebula of PSR B0540-69 after its spin-down-rate transition}",
      journal = {Nature Astronomy},
         year = 2019,
        month = aug,
       volume = {3},
        pages = {1122-1127},
          doi = {10.1038/s41550-019-0853-5},
archivePrefix = {arXiv},
       eprint = {1909.04364},
 primaryClass = {astro-ph.HE},
       adsurl = {https://scixplorer.org/abs/2019NatAs...3.1122G}
}

@ARTICLE{li2026wind,
       author = {{Li}, B.~P. and {Gao}, Z.~F. and {Ma}, W.~Q. and {Zhang}, W.~F. and {Cheng}, Q.},
        title = "{Studies on the Spin and Magnetic Inclination Evolution of Magnetars Swift J1834.9$-$0846 under Wind Braking}",
      journal = {\apj},
         year = 2026,
        month = mar,
       volume = {999},
       number = {2},
          eid = {262},
        pages = {262},
          doi = {10.3847/1538-4357/ae3bcf},
archivePrefix = {arXiv},
       eprint = {2602.06615},
 primaryClass = {astro-ph.HE},
       adsurl = {https://scixplorer.org/abs/2026ApJ...999..262L}
}

@ARTICLE{johnston2020beamingfraction,
       author = {{Johnston}, Simon and {Smith}, D.~A. and {Karastergiou}, A. and {Kramer}, M.},
        title = "{The Galactic population and properties of young, highly energetic pulsars}",
      journal = {\mnras},
         year = 2020,
        month = sep,
       volume = {497},
       number = {2},
        pages = {1957-1965},
          doi = {10.1093/mnras/staa2110},
archivePrefix = {arXiv},
       eprint = {2007.08681},
 primaryClass = {astro-ph.HE},
       adsurl = {https://scixplorer.org/abs/2020MNRAS.497.1957J}
}

@article{Groetsch:2025Xj,
  author = "Groetsch, Samuel",
  title = "{The Fourth HAWC Catalog of Very-High-Energy Gamma-Ray Sources}",
  doi = "10.22323/1.501.0665",
  journal = "PoS",
  year = 2025,
  volume = "ICRC2025",
  pages = "665"
}

@ARTICLE{song2025compas,
       author = {{Song}, Yuzhe and {Stevenson}, Simon and {Chattopadhyay}, Debatri and {Tan}, Joshua and {Paglione}, Timothy A.~D.},
        title = "{Binary population synthesis of the Galactic canonical pulsar population}",
      journal = {\pasa},
         year = 2025,
        month = sep,
       volume = {42},
          eid = {e131},
        pages = {e131},
          doi = {10.1017/pasa.2025.10092},
archivePrefix = {arXiv},
       eprint = {2406.11428},
 primaryClass = {astro-ph.HE},
       adsurl = {https://scixplorer.org/abs/2025PASA...42..131S}
}

@ARTICLE{chattopadhyay2021compas,
       author = {{Chattopadhyay}, Debatri and {Stevenson}, Simon and {Hurley}, Jarrod R. and {Bailes}, Matthew and {Broekgaarden}, Floor},
        title = "{Modelling neutron star-black hole binaries: future pulsar surveys and gravitational wave detectors}",
      journal = {\mnras},
         year = 2021,
        month = jul,
       volume = {504},
       number = {3},
        pages = {3682-3710},
          doi = {10.1093/mnras/stab973},
archivePrefix = {arXiv},
       eprint = {2011.13503},
 primaryClass = {astro-ph.HE},
       adsurl = {https://scixplorer.org/abs/2021MNRAS.504.3682C}
}

@ARTICLE{chattopadhyay2020compas,
       author = {{Chattopadhyay}, Debatri and {Stevenson}, Simon and {Hurley}, Jarrod R. and {Rossi}, Luca J. and {Flynn}, Chris},
        title = "{Modelling double neutron stars: radio and gravitational waves}",
      journal = {\mnras},
         year = 2020,
        month = may,
       volume = {494},
       number = {2},
        pages = {1587-1610},
          doi = {10.1093/mnras/staa756},
archivePrefix = {arXiv},
       eprint = {1912.02415},
 primaryClass = {astro-ph.HE},
       adsurl = {https://scixplorer.org/abs/2020MNRAS.494.1587C}
}

@ARTICLE{sgalletta2023sevn,
       author = {{Sgalletta}, Cecilia and {Iorio}, Giuliano and {Mapelli}, Michela and {Artale}, M. Celeste and {Boco}, Lumen and {Chattopadhyay}, Debatri and {Lapi}, Andrea and {Possenti}, Andrea and {Rinaldi}, Stefano and {Spera}, Mario},
        title = "{Binary neutron star populations in the Milky Way}",
      journal = {\mnras},
         year = 2023,
        month = dec,
       volume = {526},
       number = {2},
        pages = {2210-2229},
          doi = {10.1093/mnras/stad2768},
archivePrefix = {arXiv},
       eprint = {2305.04955},
 primaryClass = {astro-ph.HE},
       adsurl = {https://scixplorer.org/abs/2023MNRAS.526.2210S}
}

@ARTICLE{sautron2026sevn,
       author = {{Sautron}, Matt{\'e}o and {P{\'e}tri}, J{\'e}r{\^o}me and {Mitra}, Dipanjan and {Dupuy-Junet}, Ad{\'e}lie and {Pietrin}, Marie-Elo{\"\i}se},
        title = "{Born to be recycled: A comprehensive population synthesis of the Galactic millisecond pulsars}",
      journal = {\aap},
         year = 2026,
        month = mar,
       volume = {707},
          eid = {A257},
        pages = {A257},
          doi = {10.1051/0004-6361/202557739},
archivePrefix = {arXiv},
       eprint = {2510.15661},
 primaryClass = {astro-ph.HE},
       adsurl = {https://scixplorer.org/abs/2026A&A...707A.257S}
}

@ARTICLE{wagg2026,
       author = {{Wagg}, Tom and {Breivik}, Katelyn and {Price-Whelan}, Adrian M. and {Renzo}, Mathieu and {Dalcanton}, Julianne J. and {Abrams}, Natasha S.},
        title = "{Charting the Galactic Underworld I: Comprehensive simulations of the kinematics, rates, and demographics of Milky Way black holes}",
         year = 2026,
        month = jul,
          doi = {10.48550/arXiv.2607.22814},
archivePrefix = {arXiv},
       eprint = {2607.22814},
 primaryClass = {astro-ph.GA},
       adsurl = {https://scixplorer.org/abs/2026arXiv260722814W}
}

@ARTICLE{bse2008pulsars,
       author = {{Kiel}, Paul D. and {Hurley}, Jarrod R. and {Bailes}, Matthew and {Murray}, James R.},
        title = "{Populating the Galaxy with pulsars - I. Stellar and binary evolution}",
      journal = {\mnras},
         year = 2008,
        month = jul,
       volume = {388},
       number = {1},
        pages = {393-415},
          doi = {10.1111/j.1365-2966.2008.13402.x},
archivePrefix = {arXiv},
       eprint = {0805.0059},
 primaryClass = {astro-ph},
       adsurl = {https://scixplorer.org/abs/2008MNRAS.388..393K}
}

@ARTICLE{ye2019msp,
       author = {{Ye}, Claire S. and {Kremer}, Kyle and {Chatterjee}, Sourav and {Rodriguez}, Carl L. and {Rasio}, Frederic A.},
        title = "{Millisecond Pulsars and Black Holes in Globular Clusters}",
      journal = {\apj},
         year = 2019,
        month = jun,
       volume = {877},
       number = {2},
          eid = {122},
        pages = {122},
          doi = {10.3847/1538-4357/ab1b21},
archivePrefix = {arXiv},
       eprint = {1902.05963},
 primaryClass = {astro-ph.HE},
       adsurl = {https://scixplorer.org/abs/2019ApJ...877..122Y}
}

@ARTICLE{rah2026nbody6_psr,
       author = {{Rah}, M. and {Spurzem}, R. and {Flammini Dotti}, F. and {Mickaelian}, A.},
        title = "{Pulsars and Millisecond Pulsars III: Tracing Compact Object Dynamics in Globular Clusters with NBODY6++GPU}",
      journal = {Communications of the Byurakan Astrophysical Observatory},
         year = 2025,
        month = dec,
       volume = {72},
       number = {2},
        pages = {279-293},
          doi = {10.52526/25792776-25.72.2-279},
archivePrefix = {arXiv},
       eprint = {2602.13688},
 primaryClass = {astro-ph.HE},
       adsurl = {https://scixplorer.org/abs/2025CoBAO..72..279R}
}

@ARTICLE{desarkar2026A&A...711A.296D,
       author = {{De Sarkar}, A. and {Torres}, D.~F. and {Olmi}, B. and {Bucciantini}, N. and {Meyer}, D.~M.-A.},
        title = "{Population synthesis of Galactic middle-aged pulsar wind nebulae: I. Detection prospects for current and future instruments}",
      journal = {\aap},
         year = 2026,
        month = jul,
       volume = {711},
          eid = {A296},
        pages = {A296},
          doi = {10.1051/0004-6361/202558761},
archivePrefix = {arXiv},
       eprint = {2605.15359},
 primaryClass = {astro-ph.HE},
       adsurl = {https://scixplorer.org/abs/2026A&A...711A.296D}
}

@ARTICLE{turner2025snr_meerkat,
       author = {{Turner}, J.~D. and {Stappers}, B.~W. and {Barr}, E. and {Burgay}, M. and {Bernadich}, M. Colom i. and {Graber}, V. and {Keith}, M.~J. and {Kramer}, M. and {Levin}, L. and {Men}, Y.~P. and et al.},
        title = "{TRAPUM search for pulsars in supernova remnants and pulsar wind nebulae -- II. Survey analysis and population study}",
      journal = {\mnras},
         year = 2025,
        month = nov,
       volume = {544},
       number = {1},
        pages = {1160-1185},
          doi = {10.1093/mnras/staf1813},
archivePrefix = {arXiv},
       eprint = {2510.16618},
 primaryClass = {astro-ph.HE},
       adsurl = {https://scixplorer.org/abs/2025MNRAS.544.1160T}
}

@article{astropy:2013,
  adsurl        = {http://adsabs.harvard.edu/abs/2013A\%26A...558A..33A},
  archiveprefix = {arXiv},
  author        = {{Astropy Collaboration} and {Robitaille}, T.~P. and {Tollerud}, E.~J. and {Greenfield}, P. and {Droettboom}, M. and {Bray}, E. and {Aldcroft}, T. and {Davis}, M. and {Ginsburg}, A. and {Price-Whelan}, A.~M. and {Kerzendorf}, W.~E. and {Conley}, A. and {Crighton}, N. and {Barbary}, K. and {Muna}, D. and {Ferguson}, H. and {Grollier}, F. and {Parikh}, M.~M. and {Nair}, P.~H. and {Unther}, H.~M. and {Deil}, C. and {Woillez}, J. and {Conseil}, S. and {Kramer}, R. and {Turner}, J.~E.~H. and {Singer}, L. and {Fox}, R. and {Weaver}, B.~A. and {Zabalza}, V. and {Edwards}, Z.~I. and {Azalee Bostroem}, K. and {Burke}, D.~J. and {Casey}, A.~R. and {Crawford}, S.~M. and {Dencheva}, N. and {Ely}, J. and {Jenness}, T. and {Labrie}, K. and {Lim}, P.~L. and {Pierfederici}, F. and {Pontzen}, A. and {Ptak}, A. and {Refsdal}, B. and {Servillat}, M. and {Streicher}, O.},
  doi           = {10.1051/0004-6361/201322068},
  eid           = {A33},
  eprint        = {1307.6212},
  journal       = {\aap},
  month         = oct,
  pages         = {A33},
  primaryclass  = {astro-ph.IM},
  title         = {{Astropy: A community Python package for astronomy}},
  volume        = 558,
  year          = 2013
}

@article{astropy:2018,
  author        = {{Astropy Collaboration} and {Price-Whelan}, A.~M. and {Sip{\H{o}}cz}, B.~M. and {G{\"u}nther}, H.~M. and {Lim}, P.~L. and {Crawford}, S.~M. and {Conseil}, S. and {Shupe}, D.~L. and {Craig}, M.~W. and {Dencheva}, N. and {Ginsburg}, A. and {Vand erPlas}, J.~T. and {Bradley}, L.~D. and {P{\'e}rez-Su{\'a}rez}, D. and {de Val-Borro}, M. and {Aldcroft}, T.~L. and {Cruz}, K.~L. and {Robitaille}, T.~P. and {Tollerud}, E.~J. and {Ardelean}, C. and {Babej}, T. and {Bach}, Y.~P. and {Bachetti}, M. and {Bakanov}, A.~V. and {Bamford}, S.~P. and {Barentsen}, G. and {Barmby}, P. and {Baumbach}, A. and {Berry}, K.~L. and {Biscani}, F. and {Boquien}, M. and {Bostroem}, K.~A. and {Bouma}, L.~G. and {Brammer}, G.~B. and {Bray}, E.~M. and {Breytenbach}, H. and {Buddelmeijer}, H. and {Burke}, D.~J. and {Calderone}, G. and {Cano Rodr{\'\i}guez}, J.~L. and {Cara}, M. and {Cardoso}, J.~V.~M. and {Cheedella}, S. and {Copin}, Y. and {Corrales}, L. and {Crichton}, D. and {D'Avella}, D. and {Deil}, C. and {Depagne}, {\'E}. and {Dietrich}, J.~P. and {Donath}, A. and {Droettboom}, M. and {Earl}, N. and {Erben}, T. and {Fabbro}, S. and {Ferreira}, L.~A. and {Finethy}, T. and {Fox}, R.~T. and {Garrison}, L.~H. and {Gibbons}, S.~L.~J. and {Goldstein}, D.~A. and {Gommers}, R. and {Greco}, J.~P. and {Greenfield}, P. and {Groener}, A.~M. and {Grollier}, F. and {Hagen}, A. and {Hirst}, P. and {Homeier}, D. and {Horton}, A.~J. and {Hosseinzadeh}, G. and {Hu}, L. and {Hunkeler}, J.~S. and {Ivezi{\'c}}, {\v{Z}}. and {Jain}, A. and {Jenness}, T. and {Kanarek}, G. and {Kendrew}, S. and {Kern}, N.~S. and {Kerzendorf}, W.~E. and {Khvalko}, A. and {King}, J. and {Kirkby}, D. and {Kulkarni}, A.~M. and {Kumar}, A. and {Lee}, A. and {Lenz}, D. and {Littlefair}, S.~P. and {Ma}, Z. and {Macleod}, D.~M. and {Mastropietro}, M. and {McCully}, C. and {Montagnac}, S. and {Morris}, B.~M. and {Mueller}, M. and {Mumford}, S.~J. and {Muna}, D. and {Murphy}, N.~A. and {Nelson}, S. and {Nguyen}, G.~H. and {Ninan}, J.~P. and {N{\"o}the}, M. and {Ogaz}, S. and {Oh}, S. and {Parejko}, J.~K. and {Parley}, N. and {Pascual}, S. and {Patil}, R. and {Patil}, A.~A. and {Plunkett}, A.~L. and {Prochaska}, J.~X. and {Rastogi}, T. and {Reddy Janga}, V. and {Sabater}, J. and {Sakurikar}, P. and {Seifert}, M. and {Sherbert}, L.~E. and {Sherwood-Taylor}, H. and {Shih}, A.~Y. and {Sick}, J. and {Silbiger}, M.~T. and {Singanamalla}, S. and {Singer}, L.~P. and {Sladen}, P.~H. and {Sooley}, K.~A. and {Sornarajah}, S. and {Streicher}, O. and {Teuben}, P. and {Thomas}, S.~W. and {Tremblay}, G.~R. and {Turner}, J.~E.~H. and {Terr{\'o}n}, V. and {van Kerkwijk}, M.~H. and {de la Vega}, A. and {Watkins}, L.~L. and {Weaver}, B.~A. and {Whitmore}, J.~B. and {Woillez}, J. and {Zabalza}, V. and {Astropy Contributors}},
  title         = "{The Astropy Project: Building an Open-science Project and Status of the v2.0 Core Package}",
  journal       = {\aj},
  year          = 2018,
  month         = sep,
  volume        = {156},
  number        = {3},
  eid           = {123},
  pages         = {123},
  doi           = {10.3847/1538-3881/aabc4f},
  archiveprefix = {arXiv},
  eprint        = {1801.02634},
  primaryclass  = {astro-ph.IM},
  adsurl        = {https://ui.adsabs.harvard.edu/abs/2018AJ....156..123A}
}

@article{astropy:2022,
  author        = {{Astropy Collaboration} and {Price-Whelan}, Adrian M. and {Lim}, Pey Lian and {Earl}, Nicholas and {Starkman}, Nathaniel and {Bradley}, Larry and {Shupe}, David L. and {Patil}, Aarya A. and {Corrales}, Lia and {Brasseur}, C.~E. and {N{"o}the}, Maximilian and {Donath}, Axel and {Tollerud}, Erik and {Morris}, Brett M. and {Ginsburg}, Adam and {Vaher}, Eero and {Weaver}, Benjamin A. and {Tocknell}, James and {Jamieson}, William and {van Kerkwijk}, Marten H. and {Robitaille}, Thomas P. and {Merry}, Bruce and {Bachetti}, Matteo and {G{"u}nther}, H. Moritz and {Aldcroft}, Thomas L. and {Alvarado-Montes}, Jaime A. and {Archibald}, Anne M. and {B{'o}di}, Attila and {Bapat}, Shreyas and {Barentsen}, Geert and {Baz{'a}n}, Juanjo and {Biswas}, Manish and {Boquien}, M{'e}d{'e}ric and {Burke}, D.~J. and {Cara}, Daria and {Cara}, Mihai and {Conroy}, Kyle E. and {Conseil}, Simon and {Craig}, Matthew W. and {Cross}, Robert M. and {Cruz}, Kelle L. and {D'Eugenio}, Francesco and {Dencheva}, Nadia and {Devillepoix}, Hadrien A.~R. and {Dietrich}, J{"o}rg P. and {Eigenbrot}, Arthur Davis and {Erben}, Thomas and {Ferreira}, Leonardo and {Foreman-Mackey}, Daniel and {Fox}, Ryan and {Freij}, Nabil and {Garg}, Suyog and {Geda}, Robel and {Glattly}, Lauren and {Gondhalekar}, Yash and {Gordon}, Karl D. and {Grant}, David and {Greenfield}, Perry and {Groener}, Austen M. and {Guest}, Steve and {Gurovich}, Sebastian and {Handberg}, Rasmus and {Hart}, Akeem and {Hatfield-Dodds}, Zac and {Homeier}, Derek and {Hosseinzadeh}, Griffin and {Jenness}, Tim and {Jones}, Craig K. and {Joseph}, Prajwel and {Kalmbach}, J. Bryce and {Karamehmetoglu}, Emir and {Ka{l}uszy{'n}ski}, Miko{l}aj and {Kelley}, Michael S.~P. and {Kern}, Nicholas and {Kerzendorf}, Wolfgang E. and {Koch}, Eric W. and {Kulumani}, Shankar and {Lee}, Antony and {Ly}, Chun and {Ma}, Zhiyuan and {MacBride}, Conor and {Maljaars}, Jakob M. and {Muna}, Demitri and {Murphy}, N.~A. and {Norman}, Henrik and {O'Steen}, Richard and {Oman}, Kyle A. and {Pacifici}, Camilla and {Pascual}, Sergio and {Pascual-Granado}, J. and {Patil}, Rohit R. and {Perren}, Gabriel I. and {Pickering}, Timothy E. and {Rastogi}, Tanuj and {Roulston}, Benjamin R. and {Ryan}, Daniel F. and {Rykoff}, Eli S. and {Sabater}, Jose and {Sakurikar}, Parikshit and {Salgado}, Jes{'u}s and {Sanghi}, Aniket and {Saunders}, Nicholas and {Savchenko}, Volodymyr and {Schwardt}, Ludwig and {Seifert-Eckert}, Michael and {Shih}, Albert Y. and {Jain}, Anany Shrey and {Shukla}, Gyanendra and {Sick}, Jonathan and {Simpson}, Chris and {Singanamalla}, Sudheesh and {Singer}, Leo P. and {Singhal}, Jaladh and {Sinha}, Manodeep and {Sip{H{o}}cz}, Brigitta M. and {Spitler}, Lee R. and {Stansby}, David and {Streicher}, Ole and {{{S}}umak}, Jani and {Swinbank}, John D. and {Taranu}, Dan S. and {Tewary}, Nikita and {Tremblay}, Grant R. and {Val-Borro}, Miguel de and {Van Kooten}, Samuel J. and {Vasovi{'c}}, Zlatan and {Verma}, Shresth and {de Miranda Cardoso}, Jos{'e} Vin{'i}cius and {Williams}, Peter K.~G. and {Wilson}, Tom J. and {Winkel}, Benjamin and {Wood-Vasey}, W.~M. and {Xue}, Rui and {Yoachim}, Peter and {Zhang}, Chen and {Zonca}, Andrea and {Astropy Project Contributors}},
  title         = "{The Astropy Project: Sustaining and Growing a Community-oriented Open-source Project and the Latest Major Release (v5.0) of the Core Package}",
  journal       = {\apj},
  year          = 2022,
  month         = aug,
  volume        = {935},
  number        = {2},
  eid           = {167},
  pages         = {167},
  doi           = {10.3847/1538-4357/ac7c74},
  archiveprefix = {arXiv},
  eprint        = {2206.14220},
  primaryclass  = {astro-ph.IM},
  adsurl        = {https://ui.adsabs.harvard.edu/abs/2022ApJ...935..167A}
}

@article{2007CSE.....9c..21P,
  author        = {{Perez}, Fernando and {Granger}, Brian E.},
  title         = "{IPython: A System for Interactive Scientific Computing}",
  journal       = {Computing in Science and Engineering},
  year          = "2007",
  month         = "Jan",
  volume        = {9},
  number        = {3},
  pages         = {21--29},
  doi           = {10.1109/MCSE.2007.53},
  adsurl        = {https://ui.adsabs.harvard.edu/abs/2007CSE.....9c..21P}
}

@conference{kluyver2016jupyter,
  title         = {Jupyter Notebooks -- a publishing format for reproducible computational workflows},
  author        = {Thomas Kluyver and Benjamin Ragan-Kelley and Fernando P{\'e}rez and Brian Granger and Matthias Bussonnier and Jonathan Frederic and Kyle Kelley and Jessica Hamrick and Jason Grout and Sylvain Corlay and Paul Ivanov and Dami{\'a}n Avila and Safia Abdalla and Carol Willing},
  booktitle     = {Positioning and Power in Academic Publishing: Players, Agents and Agendas},
  editor        = {F. Loizides and B. Schmidt},
  organization  = {IOS Press},
  pages         = {87--90},
  year          = {2016}
}

@article{Hunter:2007,
  author        = {Hunter, J. D.},
  title         = {Matplotlib: A 2D graphics environment},
  journal       = {Computing in Science \& Engineering},
  volume        = {9},
  number        = {3},
  pages         = {90--95},
  publisher     = {IEEE COMPUTER SOC},
  doi           = {10.1109/MCSE.2007.55},
  year          = 2007
}

@article{numpy,
  title         = {Array programming with {NumPy}},
  author        = {Charles R. Harris and K. Jarrod Millman and St{\'{e}}fan J. van der Walt and Ralf Gommers and Pauli Virtanen and David Cournapeau and Eric Wieser and Julian Taylor and Sebastian Berg and Nathaniel J. Smith and Robert Kern and Matti Picus and Stephan Hoyer and Marten H. van Kerkwijk and Matthew Brett and Allan Haldane and Jaime Fern{\'{a}}ndez del R{\'{i}}o and Mark Wiebe and Pearu Peterson and Pierre G{\'{e}}rard-Marchant and Kevin Sheppard and Tyler Reddy and Warren Weckesser and Hameer Abbasi and Christoph Gohlke and Travis E. Oliphant},
  year          = {2020},
  month         = sep,
  journal       = {Nature},
  volume        = {585},
  number        = {7825},
  pages         = {357--362},
  doi           = {10.1038/s41586-020-2649-2},
  publisher     = {Springer Science and Business Media {LLC}},
  url           = {https://doi.org/10.1038/s41586-020-2649-2}
}

@inproceedings{mckinney-proc-scipy-2010,
  author        = {{W}es {M}c{K}inney},
  title         = {{D}ata {S}tructures for {S}tatistical {C}omputing in {P}ython},
  booktitle     = {{P}roceedings of the 9th {P}ython in {S}cience {C}onference},
  pages         = {56--61},
  year          = {2010},
  editor        = {{S}t\'efan van der {W}alt and {J}arrod {M}illman},
  doi           = {10.25080/Majora-92bf1922-00a}
}

@book{python,
  author        = {Van Rossum, Guido and Drake, Fred L.},
  title         = {Python 3 Reference Manual},
  year          = {2009},
  isbn          = {1441412697},
  publisher     = {CreateSpace},
  address       = {Scotts Valley, CA}
}

@article{2020SciPy-NMeth,
  author        = {Virtanen, Pauli and Gommers, Ralf and Oliphant, Travis E. and Haberland, Matt and Reddy, Tyler and Cournapeau, David and Burovski, Evgeni and Peterson, Pearu and Weckesser, Warren and Bright, Jonathan and {van der Walt}, St{\'e}fan J. and Brett, Matthew and Wilson, Joshua and Millman, K. Jarrod and Mayorov, Nikolay and Nelson, Andrew R. J. and Jones, Eric and Kern, Robert and Larson, Eric and Carey, C J and Polat, {\.I}lhan and Feng, Yu and Moore, Eric W. and {VanderPlas}, Jake and Laxalde, Denis and Perktold, Josef and Cimrman, Robert and Henriksen, Ian and Quintero, E. A. and Harris, Charles R. and Archibald, Anne M. and Ribeiro, Ant{\^o}nio H. and Pedregosa, Fabian and {van Mulbregt}, Paul and {SciPy 1.0 Contributors}},
  title         = {{{SciPy} 1.0: Fundamental Algorithms for Scientific Computing in Python}},
  journal       = {Nature Methods},
  year          = {2020},
  volume        = {17},
  pages         = {261--272},
  adsurl        = {https://rdcu.be/b08Wh},
  doi           = {10.1038/s41592-019-0686-2}
}

@PREAMBLE{{\providecommand{\noopsort}[1]{}}}

@article{gammapy:2023,
  author        = {{Donath}, Axel and {Terrier}, R\'egis and {Remy}, Quentin and {Sinha}, Atreyee and {Nigro}, Cosimo and {Pintore}, Fabio and {Kh\'elifi}, Bruno and {Olivera-Nieto}, Laura and {Ruiz}, Jose Enrique and {Br\"ugge}, Kai and {Linhoff}, Maximilian and {Contreras}, Jose Luis and {Acero}, Fabio and {Aguasca-Cabot}, Arnau and {Berge}, David and {Bhattacharjee}, Pooja and {Buchner}, Johannes and {Boisson}, Catherine and {Carreto Fidalgo}, David and {Chen}, Andrew and {de Bony de Lavergne}, Mathieu and {de Miranda Cardoso}, Jos\'e Vinicius and {Deil}, Christoph and {F\"u\ss{}ling}, Matthias and {Funk}, Stefan and {Giunti}, Luca and {Hinton}, Jim and {Jouvin}, L\'ea and {King}, Johannes and {Lefaucheur}, Julien and {Lemoine-Goumard}, Marianne and {Lenain}, Jean-Philippe and {L\'opez-Coto}, Rub\'en and {Mohrmann}, Lars and {Morcuende}, Daniel and {Panny}, Sebastian and {Regeard}, Maxime and {Saha}, Lab and {Siejkowski}, Hubert and {Siemiginowska}, Aneta and {Sip"ocz}, Brigitta M. and {Unbehaun}, Tim and {van Eldik}, Christopher and {Vuillaume}, Thomas and {Zanin}, Roberta},
  title         = {Gammapy: A Python package for gamma-ray astronomy},
  doi           = "10.1051/0004-6361/202346488",
  url           = "https://doi.org/10.1051/0004-6361/202346488",
  journal       = {A\&A},
  year          = 2023,
  volume        = 678,
  pages         = "A157"
}

@article{Zonca2019,
  doi           = {10.21105/joss.01298},
  url           = {https://doi.org/10.21105/joss.01298},
  year          = {2019},
  month         = mar,
  publisher     = {The Open Journal},
  volume        = {4},
  number        = {35},
  pages         = {1298},
  author        = {Andrea Zonca and Leo Singer and Daniel Lenz and Martin Reinecke and Cyrille Rosset and Eric Hivon and Krzysztof Gorski},
  title         = {healpy: equal area pixelization and spherical harmonics transforms for data on the sphere in Python},
  journal       = {Journal of Open Source Software}
}

@article{2005ApJ...622..759G,
  author        = {{G{\'o}rski}, K.~M. and {Hivon}, E. and {Banday}, A.~J. and {Wandelt}, B.~D. and {Hansen}, F.~K. and {Reinecke}, M. and {Bartelmann}, M.},
  title         = "{HEALPix: A Framework for High-Resolution Discretization and Fast Analysis of Data Distributed on the Sphere}",
  journal       = {\apj},
  eprint        = {arXiv:astro-ph/0409513},
  year          = 2005,
  month         = apr,
  volume        = 622,
  pages         = {759--771},
  doi           = {10.1086/427976},
  adsurl        = {http://adsabs.harvard.edu/abs/2005ApJ...622..759G}
}

@misc{iminuit,
  author        = {Hans Dembinski and Piti Ongmongkolkul et al.},
  title         = {scikit-hep/iminuit},
  doi           = {10.5281/zenodo.3949207},
  publisher     = {Zenodo},
  year          = {2020},
  month         = {Dec},
  url           = {https://doi.org/10.5281/zenodo.3949207}
}

@article{James:1975dr,
  author        = "James, F. and Roos, M.",
  title         = "{Minuit: A System for Function Minimization and Analysis of the Parameter Errors and Correlations}",
  reportnumber  = "CERN-DD-75-20",
  doi           = "10.1016/0010-4655(75)90039-9",
  journal       = "Comput. Phys. Commun.",
  volume        = "10",
  pages         = "343--367",
  year          = "1975"
}

@article{software-citation-station-paper,
  author        = {{Wagg}, Tom and {Broekgaarden}, Floor S.},
  title         = "{Streamlining and standardizing software citations with The Software Citation Station}",
  year          = 2024,
  month         = jun,
  archiveprefix = {arXiv},
  eprint        = {2406.04405},
  primaryclass  = {astro-ph.IM},
  adsurl        = {https://ui.adsabs.harvard.edu/abs/2024arXiv240604405W}
}

@misc{software-citation-station-zenodo,
  author       = {Tom Wagg and
                  Floor Broekgaarden and
                  Phil Van-Lane and
                  Kai Wu and
                  Kayhan G{\"u}ltekin},
  title        = {TomWagg/software-citation-station: v1.4},
  month        = nov,
  year         = 2025,
  publisher    = {Zenodo},
  version      = {v1.4},
  doi          = {10.5281/zenodo.17654855},
  url          = {https://doi.org/10.5281/zenodo.17654855},
  swhid        = {swh:1:dir:9a009430037c791424a572f542e9a5d5c1fb44ff
                   ;origin=https://doi.org/10.5281/zenodo.13225526;vi
                   sit=swh:1:snp:ef11f058d718d691f0661c9445c2251328cb
                   ac95;anchor=swh:1:rel:84cde4e532032537b7f014c4467c
                   102430a53fa2;path=TomWagg-software-citation-
                   station-61a588a
                  },
}

@INPROCEEDINGS{gamera2015ICRC...34..917H,
       author = {{Hahn}, J.},
        title = "{GAMERA - a new modeling package for non-thermal spectral modeling}",
    booktitle = {34th International Cosmic Ray Conference (ICRC2015)},
         year = 2015,
       series = {International Cosmic Ray Conference},
       volume = {34},
        month = jul,
          eid = {917},
        pages = {917},
          doi = {10.22323/1.236.0917},
       adsurl = {https://scixplorer.org/abs/2015ICRC...34..917H}
}

@misc{gamera2022ascl.soft03007H,
       author = {{Hahn}, Joachim and {Romoli}, Carlo and {Breuhaus}, Mischa},
        title = "{GAMERA: Source modeling in gamma astronomy}",
 howpublished = {Astrophysics Source Code Library, record ascl:2203.007},
         year = 2022,
        month = mar,
          eid = {ascl:2203.007},
archivePrefix = {ascl},
       eprint = {2203.007},
       adsurl = {https://scixplorer.org/abs/2022ascl.soft03007H}
}

@ARTICLE{2024ApJS..271...25C,
       author = {{Cao}, Zhen and {Aharonian}, F. and {An}, Q. and {Axikegu} and {Bai}, Y.~X. and {Bao}, Y.~W. and {Bastieri}, D. and {Bi}, X.~J. and {Bi}, Y.~J. and {Cai}, J.~T. and others},
        title = "{The First LHAASO Catalog of Gamma-Ray Sources}",
      journal = {\apjs},
         year = 2024,
        month = mar,
       volume = {271},
       number = {1},
          eid = {25},
        pages = {25},
          doi = {10.3847/1538-4365/acfd29},
archivePrefix = {arXiv},
       eprint = {2305.17030},
 primaryClass = {astro-ph.HE},
       adsurl = {https://ui.adsabs.harvard.edu/abs/2024ApJS..271...25C}
}

@ARTICLE{1971ApJ...164..529S,
       author = {{Sturrock}, P.~A.},
        title = "{A Model of Pulsars}",
      journal = {\apj},
         year = 1971,
        month = mar,
       volume = {164},
        pages = {529},
          doi = {10.1086/150865},
       adsurl = {https://ui.adsabs.harvard.edu/abs/1971ApJ...164..529S}
}

@ARTICLE{1975ApJ...196...51R,
       author = {{Ruderman}, M.~A. and {Sutherland}, P.~G.},
        title = "{Theory of pulsars: polar gaps, sparks, and coherent microwave radiation.}",
      journal = {\apj},
         year = 1975,
        month = feb,
       volume = {196},
        pages = {51--72},
          doi = {10.1086/153393},
       adsurl = {https://ui.adsabs.harvard.edu/abs/1975ApJ...196...51R}
}

@ARTICLE{2001ApJ...563..806B,
       author = {{Blondin}, John M. and {Chevalier}, Roger A. and {Frierson}, Dargan M.},
        title = "{Pulsar Wind Nebulae in Evolved Supernova Remnants}",
      journal = {\apj},
         year = 2001,
        month = dec,
       volume = {563},
       number = {2},
        pages = {806--815},
          doi = {10.1086/324042},
archivePrefix = {arXiv},
       eprint = {astro-ph/0107076},
 primaryClass = {astro-ph},
       adsurl = {https://ui.adsabs.harvard.edu/abs/2001ApJ...563..806B}
}

@ARTICLE{2006ARA&A..44...17G,
       author = {{Gaensler}, Bryan M. and {Slane}, Patrick O.},
        title = "{The Evolution and Structure of Pulsar Wind Nebulae}",
      journal = {\araa},
         year = 2006,
        month = sep,
       volume = {44},
       number = {1},
        pages = {17--47},
          doi = {10.1146/annurev.astro.44.051905.092528},
archivePrefix = {arXiv},
       eprint = {astro-ph/0601081},
 primaryClass = {astro-ph},
       adsurl = {https://ui.adsabs.harvard.edu/abs/2006ARA&A..44...17G}
}

@ARTICLE{2021A&A...645A...5S,
       author = {{Schneider}, F.~R.~N. and {Podsiadlowski}, Ph. and {M{\"u}ller}, B.},
        title = "{Pre-supernova evolution, compact-object masses, and explosion properties of stripped binary stars}",
      journal = {\aap},
         year = 2021,
        month = jan,
       volume = {645},
          eid = {A5},
        pages = {A5},
          doi = {10.1051/0004-6361/202039219},
archivePrefix = {arXiv},
       eprint = {2008.08599},
 primaryClass = {astro-ph.SR},
       adsurl = {https://ui.adsabs.harvard.edu/abs/2021A&A...645A...5S}
}

@ARTICLE{2021A&A...656A..58L,
       author = {{Laplace}, E. and {Justham}, S. and {Renzo}, M. and {G{\"o}tberg}, Y. and {Farmer}, R. and {Vartanyan}, D. and {de Mink}, S.~E.},
        title = "{Different to the core: The pre-supernova structures of massive single and binary-stripped stars}",
      journal = {\aap},
         year = 2021,
        month = dec,
       volume = {656},
          eid = {A58},
        pages = {A58},
          doi = {10.1051/0004-6361/202140506},
archivePrefix = {arXiv},
       eprint = {2102.05036},
 primaryClass = {astro-ph.SR},
       adsurl = {https://ui.adsabs.harvard.edu/abs/2021A&A...656A..58L}
}

@ARTICLE{2012Sci...337..444S,
       author = {{Sana}, H. and {de Mink}, S.~E. and {de Koter}, A. and {Langer}, N. and {Evans}, C.~J. and {Gieles}, M. and {Gosset}, E. and {Izzard}, R.~G. and {Le Bouquin}, J.-B. and {Schneider}, F.~R.~N.},
        title = "{Binary Interaction Dominates the Evolution of Massive Stars}",
      journal = {Science},
         year = 2012,
        month = jul,
       volume = {337},
       number = {6093},
        pages = {444},
          doi = {10.1126/science.1223344},
archivePrefix = {arXiv},
       eprint = {1207.6397},
 primaryClass = {astro-ph.SR},
       adsurl = {https://ui.adsabs.harvard.edu/abs/2012Sci...337..444S}
}

@INPROCEEDINGS{2023ASPC..534..275O,
       author = {{Offner}, S.~S.~R. and {Moe}, M. and {Kratter}, K.~M. and {Sadavoy}, S.~I. and {Jensen}, E.~L.~N. and {Tobin}, J.~J.},
        title = "{The Origin and Evolution of Multiple Star Systems}",
    booktitle = {Protostars and Planets VII},
         year = 2023,
       editor = {{Inutsuka}, S. and {Aikawa}, Y. and {Muto}, T. and {Tomida}, K. and {Tamura}, M.},
       series = {Astronomical Society of the Pacific Conference Series},
       volume = {534},
        month = jul,
    publisher = {ASP},
        pages = {275},
archivePrefix = {arXiv},
       eprint = {2203.10066},
 primaryClass = {astro-ph.SR},
       adsurl = {https://ui.adsabs.harvard.edu/abs/2023ASPC..534..275O}
}

\end{document}